\documentclass{SciPost}

\hypersetup{
    colorlinks,
    linkcolor={red!50!black},
    citecolor={blue!50!black},
    urlcolor={blue!80!black}
}

\usepackage[bitstream-charter]{mathdesign}
\usepackage{heppennames2}
\usepackage{xcolor}
\usepackage{booktabs}   
\usepackage{amsmath}
\usepackage{float}
\definecolor{cat1}{RGB}{87,144,252} 
\definecolor{cat2}{RGB}{248,156,32} 
\definecolor{cat3}{RGB}{228,37,54} 
\definecolor{cat4}{RGB}{150,74,139} 
\definecolor{cat6}{RGB}{122,33,221} 
\DeclareSymbolFont{usualmathcal}{OMS}{cmsy}{m}{n}
\DeclareSymbolFontAlphabet{\mathcal}{usualmathcal}

\fancypagestyle{SPstyle}{
\fancyhf{}
\lhead{\colorbox{scipostblue}{\bf \color{white} ~SciPost Physics Community Reports }}
\rhead{{\bf \color{scipostdeepblue} ~Submission }}

\fancyfoot[C]{\textbf{\thepage}}
}

\fancypagestyle{Arxiv}{
\fancyhf{}
\lhead{}
\rhead{}

\fancyfoot[C]{\textbf{\thepage}}
}

\begin{document}
\newcommand{\ttbar}{\ensuremath{t\bar{t}}\xspace}

\makeatletter
\@ifundefined{PV}{\newcommand{\PV}{\ensuremath{V}}}{\renewcommand{\PV}{\ensuremath{V}}}
\makeatother

\newcommand{\HH}{\ensuremath{{\PH\PH}}\xspace}
\newcommand{\HHH}{\ensuremath{{\PH\PH\PH}}\xspace}
\newcommand{\ggHH}{\ensuremath{{\Pg\Pg\PH\PH}}\xspace}
\newcommand{\qqHH}{\ensuremath{{\PQq\PQq\PH\PH}}\xspace}
\newcommand{\VBFHH}{\qqHH}
\newcommand{\singleH}{single-\PH}
\newcommand{\ttHH}{\ensuremath{\ttbar\PH\PH}\xspace}

\newcommand{\bbbar}{\ensuremath{\PQb\PQb}\xspace}


\newcommand{\bbgg}{\ensuremath{\bbbar\gamma\gamma}\xspace}
\newcommand{\bb}{\ensuremath{\bbbar}\xspace}
\newcommand{\bbbb}{\ensuremath{\bbbar\bbbar}\xspace}
\newcommand{\bbtt}{\ensuremath{\bbbar\PGt\PGt}\xspace}
\newcommand{\bbZZ}{\ensuremath{\bbbar\PZ\PZ}\xspace}
\newcommand{\bbWW}{\ensuremath{\bbbar\PW\PW}\xspace}
\newcommand{\WWgg}{\ensuremath{\PW\PW\gamma\gamma}\xspace}
\newcommand{\ggtt}{\ensuremath{\PGt\PGt\gamma\gamma}\xspace}
\newcommand{\bbZZfourl}{\ensuremath{\bbbar\PZ\PZ(4\ell)}\xspace}

\newcommand{\HVV}{\ensuremath{\PH\to\PV\PV}\xspace}


\newcommand{\HHbbgg}{\ensuremath{\bbbar\gamma\gamma}\xspace}
\newcommand{\HHbbtt}{\ensuremath{\bbbar\PGt\PGt}\xspace}
\newcommand{\HHbbWW}{\ensuremath{\bbbar\PW\PW}\xspace}
\newcommand{\HHbbZZ}{\ensuremath{\bbbar\PZ\PZ}\xspace}
\newcommand{\HHbbll}{\ensuremath{\bbbar\ell\ell+E_{\mathrm{T}}^{\text{miss}}}\xspace}
\newcommand{\HHbbZZllll}{\ensuremath{\bbbar\PZ\PZ\to 4l}\xspace}
\newcommand{\HHbbbb}{\ensuremath{\bbbar\bbbar}\xspace}
\newcommand{\HHLeptons}{\ensuremath{\text{Multileptons}}\xspace}

\newcommand{\SH}{\ensuremath{\mbox{single } {\PH}}\xspace}
\newcommand{\ggH}{\ensuremath{\Pg\Pg\PH}\xspace}
\newcommand{\VH}{\ensuremath{\PV\PH}\xspace}
\newcommand{\ZH}{\ensuremath{\PZ\PH}\xspace}
\newcommand{\WH}{\ensuremath{\PW\PH}\xspace}
\newcommand{\VBFH}{\ensuremath{\mathrm{VBF}\ \PH}\xspace}
\newcommand{\qqH}{\VBFH}
\newcommand{\ttH}{\ensuremath{\ttbar\PH}\xspace}
\newcommand{\tHq}{\ensuremath{\PQt\PH\PQq}\xspace}

\newcommand{\Hgg}{\ensuremath{\PH\to\gamma\gamma}\xspace}
\newcommand{\Hbb}{\ensuremath{\PH\to \bbbar}\xspace}
\newcommand{\HZZllll}{\ensuremath{\PH\to \PZ\PZ \to 4l}\xspace}
\newcommand{\HZg}{\ensuremath{\PH\to \PZ\gamma}\xspace}
\newcommand{\HWW}{\ensuremath{\PH\to \PW \PW}\xspace}
\newcommand{\Hmm}{\ensuremath{\PH\to \mu \mu}\xspace}
\newcommand{\Htt}{\ensuremath{\PH\to \tau \tau}\xspace}
\newcommand{\Hinv}{\ensuremath{\PH\to}\xspace invisible \xspace}
\newcommand{\ttHgg}{\ensuremath{\ttH(\PGg\PGg)}\xspace}
\newcommand{\ttHbb}{\ensuremath{\ttH(\bbbar)}\xspace}
\newcommand{\VHgg}{\ensuremath{\VH(\PGg\PGg)}\xspace}
\newcommand{\qqHgg}{\ensuremath{\qqH(\PGg\PGg)}\xspace}
\newcommand{\ggHgg}{\ensuremath{\ggH(\PGg\PGg)}\xspace}
\newcommand{\tHqgg}{\ensuremath{\PQt\PH(\PGg\PGg)\PQq}\xspace}

\newcommand{\eeee}{\ensuremath{\Pe\Pe\Pe\Pe }\xspace}
\newcommand{\eemm}{\ensuremath{\Pe\Pe\mu \mu }\xspace}
\newcommand{\mmmm}{\ensuremath{\mu \mu \mu \mu }\xspace}
\newcommand{\Zee}{\ensuremath{\PZ \to \Pe\Pe }\xspace}
\newcommand{\Zmumu}{\ensuremath{\PZ \to \PGm\PGm}\xspace}
\newcommand{\Zll}{\ensuremath{\PZ \to ll}\xspace}
\newcommand{\PHiggs}{\ensuremath{\PH}}
\newcommand{\muth}{\ensuremath{\PGt_\PGm\PGt_{{\text h}}}\xspace}
\newcommand{\elemu}{\ensuremath{\PGt_\Pe\PGt_\PGm}\xspace}
\newcommand{\eleth}{\ensuremath{\PGt_\Pe\PGt_{{\text h}}}\xspace}
\newcommand{\thth}{\ensuremath{\PGt_{{\text h}}\PGt_{{\text h}}}\xspace}
\newcommand{\tauhad}{\ensuremath{\PGt_{{\text h}}}\xspace}

\newcommand{\mH}{\ensuremath{m_{\PH}}\xspace}
\newcommand{\mHH}{\ensuremath{m_{\PH\PH}}\xspace}
\newcommand{\mreg}{\ensuremath{m_\mathrm{reg}}\xspace}
\newcommand{\Dbb}{\ensuremath{D_{\bbbar}}\xspace}
\newcommand{\PTH}{\ensuremath{p_{\mathrm{T}}^{\PH}}\xspace}
\newcommand{\PTV}{\ensuremath{p_{\mathrm{T}}^{\PV}}\xspace}

\newcommand{\sigmaHH}{\ensuremath{\sigma_{\PH\PH}}\xspace}
\newcommand{\sigmaggHH}{\ensuremath{\sigma_{\ggHH}}\xspace}
\newcommand{\sigmaqqHH}{\ensuremath{\sigma_{\qqHH}}\xspace}
\newcommand{\sigmaVBFHH}{\sigmaqqHH}
\providecommand*\sigmaGGF{\ensuremath{\sigma_{\Pg\Pg\text{F}}_{\PH\PH}}\xspace}
\providecommand*\GGF{\ensuremath{\Pg\Pg\text{F}}\xspace}
\providecommand*\VBF{\ensuremath{\text{VBF}}\xspace}
\newcommand{\BR}{\ensuremath{\mathcal{B}(\HH\to\bbgg)}}
\providecommand*\lambdahhh{\ensuremath{\lambda_{\PH\PH\PH}}\xspace} 
\providecommand*\klambda{\ensuremath{\kappa_\lambda}\xspace} 
\providecommand*\klthree{\color{cat6}\ensuremath{\kappa_{\lambda 3}}\color{black}\xspace} 
\providecommand*\klfour{\color{cat4}\ensuremath{\kappa_{\lambda 4}}\color{black}\xspace} 
\providecommand*\ktop{\ensuremath{\kappa_{\PQt}}\xspace} 
\newcommand{\kt}{\ktop}
\newcommand{\kb}{\ensuremath{\kappa_\PQb}\xspace}
\newcommand{\kc}{\ensuremath{\kappa_\PQc}\xspace}
\newcommand{\ktau}{\ensuremath{\kappa_\PGt}\xspace}
\newcommand{\kmu}{\ensuremath{\kappa_\PGm}\xspace}
\providecommand*\kF{\ensuremath{\kappa_{F}}\xspace} 
\providecommand*\CV{\ensuremath{\kappa_\text{V}}\xspace} 
\newcommand{\kappav}{\ensuremath{\kappa_\PV}\xspace}
\newcommand{\kV}{\kappav}
\newcommand{\kW}{\ensuremath{\kappa_\PW}\xspace}
\newcommand{\kZ}{\ensuremath{\kappa_\PZ}\xspace}
\providecommand*\CVV{\ensuremath{\kappa_\text{2V}}\xspace} 
\newcommand{\kappavv}{\ensuremath{\kappa_{2\PV}}\xspace}
\newcommand{\kVV}{\ensuremath{\kappa_{2\PV}}\xspace}
\newcommand{\ktwoV}{\ensuremath{\kVV}\xspace}
\newcommand{\kvv}{\ensuremath{\kVV}\xspace}
\providecommand*\cg{\ensuremath{\text{c}_\text{g}}\xspace} 
\providecommand*\cgg{\ensuremath{\text{c}_{2\text{g}}}\xspace} 
\providecommand*\ctwo{\ensuremath{\text{c}_2}\xspace} 
\renewcommand{\r}{\ensuremath{\mu}}
\newcommand{\rhat}{\ensuremath{\hat{\mu}}}
\newcommand{\vectheta}{\ensuremath{\boldsymbol{\theta}}}

\newcommand{\PGtHad}{\ensuremath{\PGt_\text{h}}\xspace}

\providecommand{\redfixme}[1]{\textcolor{red}{FIXME : #1}}

\providecommand{\HH}{\ensuremath{\PH\PH}}
\providecommand{\klambda}{\ensuremath{\kappa_\lambda}}
\providecommand{\kvv}{\ensuremath{\kappa_{2\text{V}}}}
\providecommand*{\fb} {\mbox{\ensuremath{\,\text{fb}}}\xspace} 
\providecommand*{\pb} {\mbox{\ensuremath{\,\    text{pb}}}\xspace} 
\providecommand*{\ab} {\mbox{\ensuremath{\,\text{ab}}}\xspace} 

\providecommand{\muHHnull}{\ensuremath{\mu_\HH^\text{Asimov}}\xspace}

\newcommand{\keV}{\ensuremath{\,\text{ke\hspace{-.08em}V}}\xspace}
\newcommand{\MeV}{\ensuremath{\,\text{Me\hspace{-.08em}V}}\xspace}
\newcommand{\MeVns}{\ensuremath{\text{Me\hspace{-.08em}V}}\xspace} 
\newcommand{\GeV}{\ensuremath{\,\text{Ge\hspace{-.08em}V}}\xspace}
\newcommand{\GeVns}{\ensuremath{\text{Ge\hspace{-.08em}V}}\xspace} 
\newcommand{\gev}{\GeV}
\newcommand{\TeV}{\ensuremath{\,\text{Te\hspace{-.08em}V}}\xspace}
\newcommand{\TeVns}{\ensuremath{\text{Te\hspace{-.08em}V}}\xspace} 
\newcommand{\PeV}{\ensuremath{\,\text{Pe\hspace{-.08em}V}}\xspace}
\newcommand{\keVc}{\ensuremath{{\,\text{ke\hspace{-.08em}V\hspace{-0.16em}/\hspace{-0.08em}}c}}\xspace}
\newcommand{\MeVc}{\ensuremath{{\,\text{Me\hspace{-.08em}V\hspace{-0.16em}/\hspace{-0.08em}}c}}\xspace}
\newcommand{\GeVc}{\ensuremath{{\,\text{Ge\hspace{-.08em}V\hspace{-0.16em}/\hspace{-0.08em}}c}}\xspace}
\newcommand{\GeVcns}{\ensuremath{{\text{Ge\hspace{-.08em}V\hspace{-0.16em}/\hspace{-0.08em}}c}}\xspace} 
\newcommand{\TeVc}{\ensuremath{{\,\text{Te\hspace{-.08em}V\hspace{-0.16em}/\hspace{-0.08em}}c}}\xspace}
\newcommand{\keVcc}{\ensuremath{{\,\text{ke\hspace{-.08em}V\hspace{-0.16em}/\hspace{-0.08em}}c^\text{2}}}\xspace}
\newcommand{\MeVcc}{\ensuremath{{\,\text{Me\hspace{-.08em}V\hspace{-0.16em}/\hspace{-0.08em}}c^\text{2}}}\xspace}
\newcommand{\GeVcc}{\ensuremath{{\,\text{Ge\hspace{-.08em}V\hspace{-0.16em}/\hspace{-0.08em}}c^\text{2}}}\xspace}
\newcommand{\GeVccns}{\ensuremath{{\text{Ge\hspace{-.08em}V\hspace{-0.16em}/\hspace{-0.08em}}c^\text{2}}}\xspace} 
\newcommand{\TeVcc}{\ensuremath{{\,\text{Te\hspace{-.08em}V\hspace{-0.16em}/\hspace{-0.08em}}c^\text{2}}}\xspace}

\newcommand{\abinv} {\mbox{\ensuremath{\,\text{ab}^{-1}}}\xspace}
\newcommand{\fbinv} {\mbox{\ensuremath{\,\text{fb}^{-1}}}\xspace}
\newcommand{\pbinv} {\mbox{\ensuremath{\,\text{pb}^{-1}}}\xspace}
\newcommand{\nbinv} {\mbox{\ensuremath{\,\text{nb}^{-1}}}\xspace}
\newcommand{\mubinv} {\ensuremath{\,\mu\text{b}^{-1}}\xspace}
\newcommand{\mbinv} {\ensuremath{\,\text{mb}^{-1}}\xspace}
\newcommand{\percms}{\ensuremath{\,\text{cm}^{-2}\,\text{s}^{-1}}\xspace}
\newcommand{\lumi}{\ensuremath{\mathcal{L}}\xspace}
\newcommand{\Lumi}{\ensuremath{\mathcal{L}}\xspace}

\newcommand{\PT}{\ensuremath{p_{\mathrm{T}}}\xspace}
\newcommand{\pt}{\ensuremath{p_{\mathrm{T}}}\xspace}
\newcommand{\ET}{\ensuremath{E_{\mathrm{T}}}\xspace}
\newcommand{\HT}{\ensuremath{H_{\mathrm{T}}}\xspace}
\newcommand{\mT}{\ensuremath{m_{\mathrm{T}}}\xspace}
\newcommand{\mTii}{\ensuremath{m_{\mathrm{T2}}}\xspace}
\newcommand{\et}{\ensuremath{E_{\mathrm{T}}}\xspace}
\newcommand{\Em}{\ensuremath{E\hspace{-0.6em}/}\xspace}
\newcommand{\Pm}{\ensuremath{p\hspace{-0.5em}/}\xspace}
\newcommand{\PTm}{\ensuremath{{p}_\mathrm{T}\hspace{-1.02em}/\kern 0.5em}\xspace}
\newcommand{\PTslash}{\PTm}
\newcommand{\ETm}{\ensuremath{E_{\mathrm{T}}^{\text{miss}}}\xspace}
\newcommand{\MET}{\ETm}
\newcommand{\ETmiss}{\ETm}
\newcommand{\ptmiss}{\ensuremath{\pt^\text{miss}}\xspace}
\newcommand{\ETslash}{\ensuremath{E_{\mathrm{T}}\hspace{-1.1em}/\kern0.45em}\xspace}
\newcommand{\VEtmiss}{\ensuremath{{\vec E}_{\mathrm{T}}^{\text{miss}}}\xspace}
\newcommand{\ptvec}{\ensuremath{{\vec p}_{\mathrm{T}}}\xspace}
\newcommand{\ptvecmiss}{\ensuremath{{\vec p}_{\mathrm{T}}^{\kern1pt\text{miss}}}\xspace}
\newcommand{\tauh}{\ensuremath{\PGt_\mathrm{h}}\xspace}
\newcommand{\sqrtsNN}{\ensuremath{\sqrt{\smash[b]{s_{_{\mathrm{NN}}}}}}\xspace}
\newcommand{\mht}{\ensuremath{H_{\mathrm{T}}^{\text{miss}}}\xspace}
\newcommand{\htvecmiss}{\ensuremath{\vec{H}_{\text{T}}^{\text{miss}}}\xspace}
\pagestyle{Arxiv} 

\begin{center}{\Large \textbf{\color{scipostdeepblue}{
Effective templates: Modeling gluon-fusion Di-Higgs signal in HEFT using the matrix method at the LHC and HL-LHC\\
}}}\end{center}

\begin{center}\textbf{
Alexandra Carvalho\textsuperscript{1$\star$}, 
Maria Cepeda\textsuperscript{2$\dagger$},
Matheus Coelho\textsuperscript{3$\ddagger$},
Flavia de Almeida Dias\textsuperscript{4$\circ$},
Nicola De Filippis\textsuperscript{5$\S$},
Torben Lange\textsuperscript{6$\P$},
Silvia Goy Lopez\textsuperscript{2$\parallel$},
Nathan Prouvost \textsuperscript{7$\sharp$},
Marcel Rieger \textsuperscript{7$\clubsuit$}, and
Elvira Martin Viscasillas\textsuperscript{2$\star\star$}
}\end{center}

\begin{center}
{\bf 1} School of Physics, Peking University, Beijing, China
\\
{\bf 2} Centro de Investigaciones Energéticas, Medioambientales y Tecnológicas (CIEMAT), Madrid, Spain
\\
{\bf 3} Center for Natural and Human Sciences, Federal University of ABC (UFABC), Santo André, Brazil
\\
{\bf 4} University of Amsterdam and Nikhef, Amsterdam, The Netherlands
\\
{\bf 5} Department of Physics ``M. Merlin”, Politecnico and INFN Bari, Bari, Italy
\\
{\bf 6} National Institute of Chemical Physics and Biophysics, Tallinn, Estonia
\\
{\bf 7} University of Hamburg, Hamburg, Germany
\\[\baselineskip]
$\star$ \href{mailto:alexandra.oliveira@cern.ch}{\small alexandra.oliveira@cern.ch}\,,\quad
$\dagger$ \href{mailto:maria.cepeda@cern.ch}{\small maria.cepeda@cern.ch}\,,\quad
$\ddagger$ \href{mailto:matheus.pereira.coelho@cern.ch}{\small matheus.pereira.coelho@cern.ch}\,,\quad\\
$\circ$ \href{mailto:flavia.dias@cern.ch}{\small flavia.dias@cern.ch}\,,\quad
$\S$ \href{mailto:nicola.de.Filippis@cern.ch}{\small nicola.de.Filippis@cern.ch}\,,\quad
$\P$ \href{mailto:torben.lange@cern.ch}{\small torben.lange@cern.ch}\,,\quad\\
$\parallel$ \href{mailto:Silvia.Goy.Lopez@cern.ch}{\small Silvia.Goy.Lopez@cern.ch}\,,\quad
$\sharp$ \href{mailto:nathan.prouvost@cern.ch}{\small nathan.prouvost@cern.ch}\,,\quad
$\clubsuit$ \href{mailto:marcel.rieger@cern.ch}{\small marcel.rieger@cern.ch}\,,\quad\\
$\star\star\,$\href{mailto:elvira.martin.viscasillas@cern.ch}{\small elvira.martin.viscasillas@cern.ch}
\end{center}

\section*{\color{scipostdeepblue}{Abstract}}
\textbf{\boldmath{ 
The study of double Higgs boson production (HH) and the trilinear Higgs self coupling is currently one of the major topics of interest in high energy physics. 
The study of these processes allows for both the constraint of standard model (SM) properties and a multitude of different physics scenarios within one single analysis. 
As experimental \HH analyses mature, their sensitivity to beyond the SM scenarios is expanding, including to effective field theory (EFT) interpretations within the Higgs EFT (HEFT) framework. 
The high dimensionality of the associated parameter space, however, poses a significant computational challenge if not complemented by methods to effectively model the \HH signal over the tested parameter space without the need for large scale simulation/processing. 
This paper discusses one such approach, the "matrix-inversion" method, as applied to the EFT modeling of gluon-gluon fusion \HH events. 
We discuss the choice of basis, potential expansions of the method, and different schemes for evaluating the associated uncertainties. }}


\vspace{\baselineskip}



\vspace{10pt}
\noindent\rule{\textwidth}{1pt}
\tableofcontents
\noindent\rule{\textwidth}{1pt}
\vspace{10pt}


\section{Introduction}
\label{sec:intro}

The study of Di-Higgs (\HH) final states has become one of the most important topics of the LHC physics program and likely will stay in the focus for many more years to come. 
Since the discovery of the Higgs boson in 2012 by the CMS and ATLAS collaborations \cite{ATLAS:2012yve,CMS:2012qbp,CMS:2013btf}, 
many of the Higgs boson properties have been found in perfect agreement with the Standard Model of particle physics (SM) \cite{StandardModel67_1,StandardModel67_2,StandardModel67_3}. 
Among the remaining unmeasured properties is the Higgs boson self-coupling, which can be directly probed through \HH and triple-Higgs boson production.\\  

With the self-coupling directly linked to the underlying Higgs boson potential, its measurement and searches for multi-Higgs boson production provide a direct probe of the Brout-Englert-Higgs (BEH) mechanism \cite{Englert:1964et,Higgs:1964ia,Higgs:1964pj,Guralnik:1964eu}, while also offering sensitivity to physics beyond the SM (BSM). 
Searches for BSM physics in multi-Higgs final states target both resonant production via new BSM particles and modifications of non-resonant production, which can be interpreted within the framework of an effective field theory (EFT).\\

One of the main processes to probe the Higgs boson self-coupling is the gluon-gluon fusion (\ggHH) production of \HH, which is the dominant production mode at the LHC.
In this process, modifications to couplings such as the Higgs boson self-coupling or the top quark Yukawa coupling can significantly alter the \HH production cross section and kinematic distributions. These modifications are intensified if additional BSM couplings are present (see for example Refs.~\cite{Carvalho:2017vnu,Alasfar:2023xpc}). \\

The diversity of SM and BSM topologies available in a given \HH or \HHH final state represents a blessing and a curse for experimentalists as it allows for the extraction of a multitude of results within a single analysis but also heavily increases the burden for the modeling of various signal topologies. 
When setting constraints on parameters, such as deviations of the Higgs boson couplings in the $\kappa$-framework~\cite{LHCXSWG:2012} or Wilson coefficients in the EFT framework~\cite{Grzadkowski_2010}, one needs to be able to continuously model the signal for a large variety of parameter combinations. 
That could, in principle, be achieved by simulating a large number of signal samples for different parameter combinations, but it is computationally very expensive and thus not always feasible in practice. 
The situation can be improved, for example, by employing event-level reweighting (ELR) techniques, as explored in~\cite{Carvalho:2017vnu,Alasfar:2023xpc,Cadamuro:2025car,ELR_R5}, which can substantially reduce the required simulation budget. However, ELR does not alleviate the computational cost associated with processing the resulting signal templates through lengthy experimental analyses workflows. Moreover, the large number of signal templates remains a challenge for the statistical interpretation of the results, which typically relies on likelihood fits to the data. \\

This paper explores one of the methods used by experimentalists to handle this challenge, commonly known as the "matrix inversion method". 
The method itself is not new and has previously been employed in \HH searches by both ATLAS and CMS collaborations; examples in which its use is explicitly documented can be found in Refs.~\cite{CMS_combination,ATLAS:2024pov}.
It elegantly simplifies the problem, allowing to model the signal for a large variety of parameter combinations by simulating only a small number of signal samples and then using the matrix method to interpolate between them through a linear combination of these few samples. 
This work applies the method to \ggHH production at the next-to-leading order (NLO) within the Higgs EFT (HEFT) framework and extends the coverage of previous CMS and ATLAS results~\cite{CMS_combination,ATLAS:2025tkn} to the simultaneous variations of all five leading HEFT operators considered in Refs.~\cite{Alasfar:2023xpc,Carvalho:2017vnu}. \\

A key challenge of the matrix method, particularly in high-dimensional parameter spaces such as the one considered here, where a large number of parameters modify the \HH production cross section and kinematics, is the selection of a suitable set of basis points. A poorly chosen basis can lead to biases due to insufficient linear independence, large statistical uncertainties, or a combination of both, potentially resulting in unphysical \HH predictions, including negative cross sections.
To tackle the basis-finding problem, the matrix method is combined with ELR techniques, using the differential \ggHH cross section derived for ELR in~\cite{ELR_R5} to create toy-based \mHH templates during basis optimization. This enables an algorithmic search over the basis-point parameter space, guided by a scoring function that accounts for both shape agreement and statistical precision. The basis selection is thus treated in a semi-continuous manner, analogously to a hyperparameter optimization problem, with the particle swarm optimization (PSO) algorithm~\cite{488968,Tani:2020dyi,Tani:2022izz} used to identify a suitable basis.\\

In reviewing the matrix method, this work also explores an extension in which the statistical uncertainties of the input templates are explicitly incorporated, in a matter analogous to a fitting procedure. This renders the method statistics-aware ad reduces its susceptibility to the issues described above, particularly when using an over-constrained basis. The resulting approach provides an approximate theoretical best-case benchmark against which the standard matrix method and the optimized basis developed in this work can be compared.    
Finally this work also discusses potential uncertainty schemes covering any shape bias effects encountered with the matrix method.\\

An alternative approach to optimizing the basis of the matrix method, applicable when faster leading order simulations are used, is presented in Ref.~\cite{HH_nonggf_R5} for \HHH and \ttHH production. While this work doesn't consider Standard Model Effective Field Theory (SMEFT), the method can be easily extended to the SMEFT framework, and such an extension is left for future work.\\

The results are given for the three center-of-mass energies at which \ggHH is measured
over the lifetime of the machine -- $13\TeV$ for the Run~2 legacy analyses, $13.6\TeV$
for Run~3 and $14\TeV$ for the HL-LHC -- and a single basis is recommended for all
three. Section~\ref{sec:optimization} explains why one basis suffices and
App.~\ref{sec:appendix_xsec_from_basis} verifies it.  \\

This paper is structured as follows: Section~\ref{sec:matrix} gives an overview of the matrix method and Section~\ref{sec:frameworks} of the HEFT framework and the couplings discussed in this study.
Section~\ref{sec:optimization} discusses how to choose a good basis for the matrix method, and Section~\ref{sec:results} the performance of the optimized basis, validated first on toy \mHH shapes, and then on LHE events, where the uncertainty scheme covering the residual shape bias is proposed in Section~\ref{sec:uncertainties}, and finally in a realistic analysis scenario.
Section~\ref{sec:stataware} expands the method by incorporating the statistical uncertainties of the input templates, with a summary and conclusions in Section~\ref{sec:conclusion}.


\section{The Matrix Inversion Method}
\label{sec:matrix}
For any physical process, such as \ggHH production, the cross section can be written as a linear combination of $A_i$ coefficients with corresponding coupling/Wilson coefficients that appear in the Lagrangian relevant to that process.
These $A_i$ coefficients can be obtained by fitting the cross section parametrization to a set of example cross sections either inclusively (to model changes in the total cross section) or differentially (to also capture kinematic changes), as was done, for example, for the \ggHH process in Refs.~\cite{Carvalho:2017vnu,Alasfar:2023xpc,Cadamuro:2025car,ELR_R5}.
This ELR method is useful for reducing the number of simulated events needed to cover several scenarios, but it doesn't reduce the number of signal templates that need to be produced by experimental analysis chains after initial event simulation. As such, even with ELR, a full analysis might still be very time and resource consuming and therefore not feasible for large parameter scans. \\

For this reason both ATLAS and CMS, in their respective analyses, use what this paper refers to as the "matrix inversion method", taking advantage of the factorized cross section formulation by rewriting the cross section as a linear combination of cross sections evaluated at different sets of coupling/Wilson coefficients (basis). 
The coefficients of this linear combination are simple functions of the coupling/Wilson coefficients defining the basis and the target scenario, requiring no additional fit and allowing signal templates to be constructed efficiently during statistical inference. 
This allows for smooth parameter scans, without the need to simulate events or reweight individual distributions at high granularity across the parameter space, instead relying on a fixed and limited set of basis templates.\\

To explain in a more formal way, any cross section $\sigma_\ggHH(c_i,\,c_j,\,...)$ at a given set of coupling/Wilson coefficients $c_i,\,c_j,...$ can be written as: 
\begin{equation}
    \sigma_\ggHH(c_i,\,c_j,\,\cdots)=\vec{c}^\top(c_i,\,c_j,\,\cdots)\cdot\vec{a},
    \label{eq:matrixmethod}
\end{equation}
with $\vec{c}^\top(c_i,\,c_j,\,\cdots)$ a vector including the cross section dependence on the couplings and $\vec{a}=(A_0,\, A_1\,...)$ a vector holding the $A_i$ coefficients. To solve for $\vec{a}$, one can write this equation down $n$ times for different coupling scenarios, with $n$ greater or equals the number of unknown $A_i$:
\begin{equation}
  \vec{\sigma}_\ggHH(\vec{c_i}^\prime,\,\vec{c_j}^\prime,\,\cdots) =  \begin{pmatrix}   \sigma_\ggHH(c_i^a,\,c_j^a,\,\cdots) \\  \sigma_\ggHH(c_i^b,\,c_j^b,\,\cdots) \\ \vdots \end{pmatrix} = \begin{pmatrix} \vec{c}^\top(c_i^a,\,c_j^a,\,\cdots) \\ \vec{c}^\top(c_i^b,\,c_j^b,\,\cdots) \\ \vdots \end{pmatrix} \cdot \vec{a} = C(\vec{c_i}^\prime,\,\vec{c_j}^\prime,\,\cdots)\cdot \vec{a} .
\end{equation}

To solve for/fit $\vec{a}$ we can see that: \\
\begin{equation}\label{eq:Acoeffs}
    \vec{a}=C^{-1}(\vec{c_i}^\prime,\,\vec{c_j}^\prime,\,\cdots)\cdot\vec{\sigma}_\ggHH(\vec{c_i}^\prime,\,\vec{c_j}^\prime,\,\cdots).
\end{equation}

Instead of actually retrieving the $A_i$ coefficients directly in a least squared fit, one can also plug this back into Eq.\ref{eq:matrixmethod}: \\
\begin{equation}
    \sigma_\ggHH(c_i,\,c_j,\,...)=\vec{c}^\top(c_i,\,c_j,\,\cdots)\cdot C^{-1}(\vec{c_i}^\prime,\,\vec{c_j}^\prime,\,\cdots)\cdot\vec{\sigma}_\ggHH(\vec{c_i}^\prime,\,\vec{c_j}^\prime,\,\cdots) .
\end{equation}

This rewrites the cross section $\sigma_\ggHH(c_i,\,c_j,\,...)$ at a given set of coupling parameters $c_i$ as a linear combination of cross sections at different coupling parameters $\vec{c}_i^\prime$ (basis) with linear coefficients given as a function of the coupling values of the target scenario $\vec{c}^\top(c_i,\,c_j,\,\cdots)$ and the coupling parameters of the basis scenarios  $C^{-1}(\vec{c_i}^\prime,\,\vec{c_j}^\prime,\,...)$. \\
This equation (given a proper choice of basis scenarios) holds for any cross section, including differential cross-sections and the kinematic distributions / multi-variate analysis outputs used in the signal extraction of experimental \HH searches.\\

The advantages of obtaining signal shapes in this manner compared to the reweighting approach are stark: the method not only saves the time required for costly event simulation, as is already achieved with reweighting, but also the time needed to process each signal shape and its systematic variations through the entire analysis workflow. Instead, only a few signal scenarios need to be processed, and the final signal templates are built from a limited number of histograms during signal extraction.\\

Note that, for an overdetermined system, $C^{-1}$ can be replaced by the pseudo-inverse, allowing more basis points to be included.

\section{ggHH production in the HEFT framework}
\label{sec:frameworks}

For \ggHH production in the HEFT framework, the relevant part of the Lagrangian is given by the following equation:

\begin{equation}
    \mathcal{L}_{\text{HEFT}}^{\HH}=-m_\PQt\left(c\frac{\PH}{v}+c_{2}\frac{\PH^2}{v^2}\right)\PAQt\PQt-c_{\PH\PH\PH}\frac{m_\PH^2}{2v}\PH^3+\frac{\alpha_s}{8\pi}\left(c_{\Pg}\frac{\PH}{v}+c_{2\Pg}\frac{\PH^2}{v^2}\right)G^a_{\mu\nu}G^{a,\mu\nu}.
    \label{eq:heftL}
\end{equation}

\begin{figure}
    \centering
    \includegraphics[width=\textwidth]{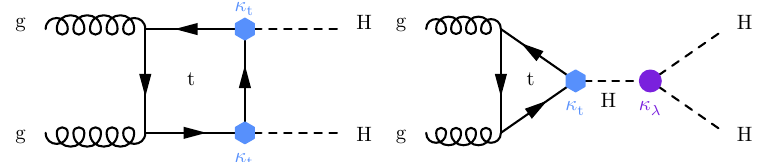}\\[10pt]
    \includegraphics[width=\textwidth]{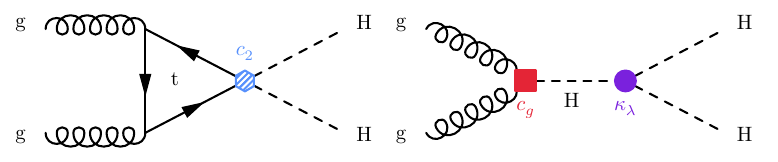}\\[10pt]
    \includegraphics[width=0.5\textwidth]{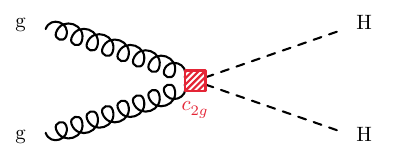}
    \caption{Leading order Feynman diagrams contributing to \ggHH production, with the HEFT couplings that affect each of them highlighted. The first row shows the diagrams that are also present in the SM, while the last two rows show the pure-BSM topologies that are unique to the EFT extension.
    }
    \label{fig:feymnhh}
\end{figure}

Here, the terms $c_{\PH\PH\PH},\,c_\PQt,\,c_{2},\,c_\Pg$ and $c_{2\Pg}$ represent the effective trilinear Higgs self-coupling $c_{\PH\PH\PH}=\kappa_{\lambda}=\lambda/\lambda^\text{SM}$; the effective coupling between the Higgs boson and the top quark $c_\PQt=\kappa_\PQt=y_\PQt/y_\PQt^\text{SM}$; and the effective couplings between two Higgs bosons and two top quarks $c_{2}$, the Higgs boson and a pair of gluons $c_\Pg$, and two Higgs bosons and two gluons $c_{2\Pg}$. Therefore, a point in HEFT parameter space is fixed by $\mathbf{c}^{\text{HEFT}}=\{\kappa_{\lambda}, \kappa_{t}, c_{2},c_{g}, c_{2g}\}$, with the SM being identified as $\mathbf{c}^{\text{SM}}=\{1,1,0,0,0\}$.  
The corresponding leading order Feynman diagrams contributing to \ggHH can be seen in Figure~\ref{fig:feymnhh}.\\

By taking into account all coupling combinations arising at the squared matrix-element level, the cross section at NLO QCD can be parameterized in a polynomial form in terms of 23 coefficients ($\mathbf{A}$):

\begin{equation}
\sigma^{\text{NLO}}_{\ggHH}(\mathbf{c}^{\text{HEFT}})=Poly(\mathbf{c}^{\text{HEFT}},\,\mathbf{A})\;,
\label{eq:heftpara}
\end{equation}
where the $A$-coefficients absorb all the dynamics multiplying each of the couplings combinations (see Appendix \ref{xsecparameterization}). From the 23 components in the cross section, 15 come from the LO diagrams shown in Figure \ref{fig:feymnhh}, while the remaining ones originate from new diagrams contributing at NLO QCD, as described in Ref. \cite{HEFT1}. Once the $A$-coefficients are known in a bin-by-bin basis, the same functional form can be applied for the modeling of differential cross sections in any phase-space variable of interest.

\section{Finding a good basis}
\label{sec:optimization}


One of the main challenges of the matrix method is to find a good basis. The basis is a set of scenarios (coupling values) that are used as input to the matrix method to model any other scenario in the parameter space. 
The choice of basis is crucial for the performance of the matrix method, as it determines how well the method can model the signal across the parameter space. \\

A good basis should be chosen such that it spans the parameter space well and captures the relevant features of the signal.
If the provided points are not orthogonal to each other, the method doesn't work and the predicted signal shape becomes distorted, and will not correctly model a signal. \\ 

Furthermore, as the signal is modeled as a linear combination of the basis points, a poorly chosen basis can lead to significantly amplified statistical uncertainties in certain regions of the parameter space. This can occur, for example, when a small signal yield is obtained through the subtraction of two large contributions as a consequence of a poorly chosen basis (e.g. $\sigma=9999\sigma_i-9988\sigma_j$). 
Together, these effects can result in nonphysical signal shapes that not only mismodel the signal and increase its uncertainty, but cal also predict negative signal yields, preventing a meaningful signal extraction. \\

In the case of the HEFT scenario considered here, a minimum of 23 basis points is required, making the identification of a suitable basis a significant challenge. 

\subsection{Toy based evaluation}

To be able to pragmatically evaluate the performance of a given basis and use an iterative optimization approach to improve basis choices, one needs a fast way to produce signal shapes.
For this, the cross section parameterization introduced in the previous section, Equation~\ref{eq:heftpara}, is used to obtain the differential \ggHH cross section as a function of \mHH. This distribution is taken as the ground truth, using the $A_i$ coefficients and explicit parameterization from Ref.~\cite{ELR_R5}.    
While the parameterization itself provides the exact theoretical signal shape, the effects of limited simulation statistics are emulated by generating a finite number of events from the corresponding \mHH probability density function. The resulting toy distributions are then used as input to the matrix method.  \\

\begin{figure}
    \centering
    \includegraphics[width=0.75\linewidth]{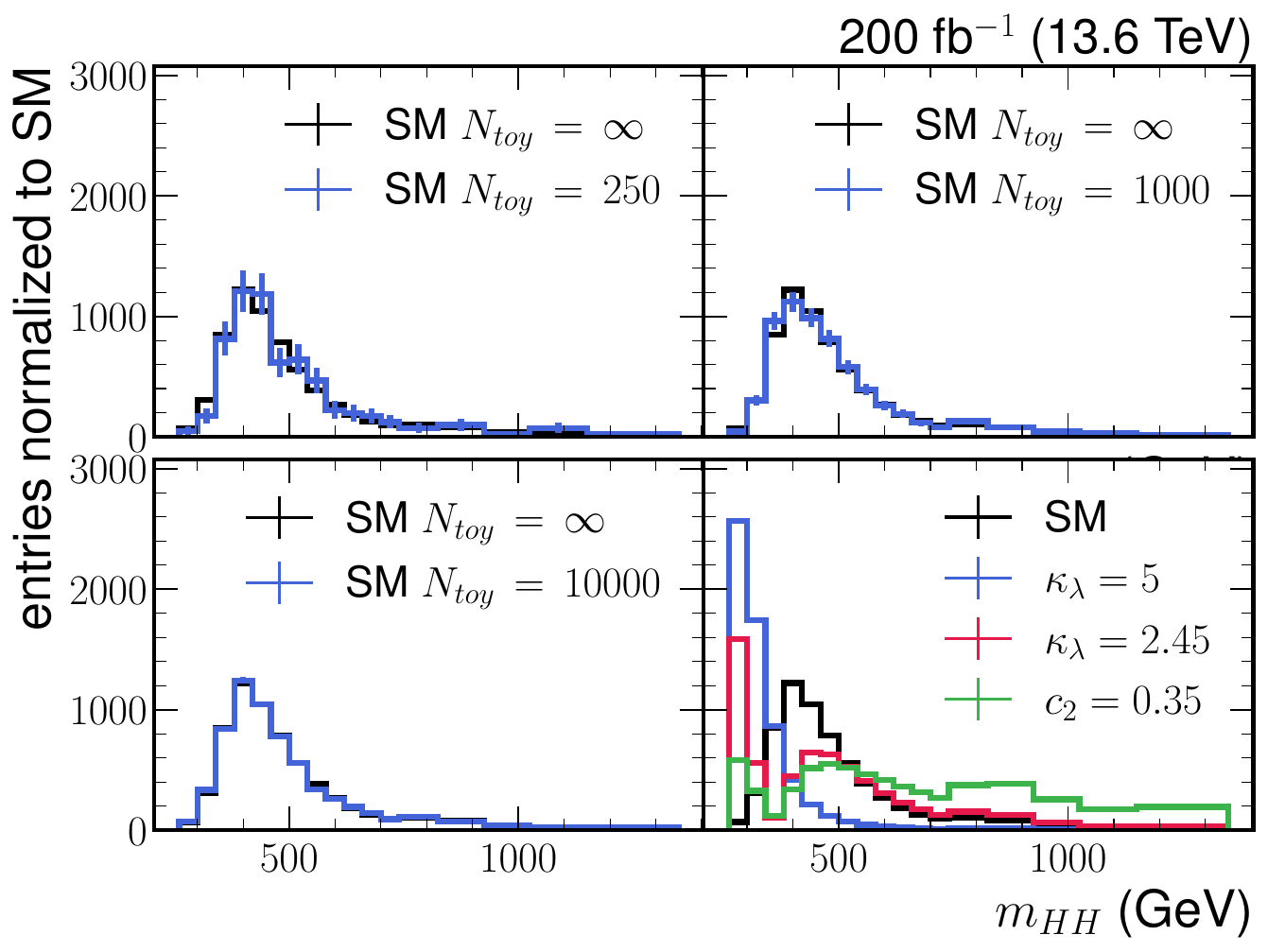}
    \caption{Top left, top right and bottom left: toy distributions for the SM for a variable number of toys ($N_{toy}\,=\,250/1000/1000$) compared to the underlying truth level distribution according to Equation~\ref{eq:heftpara} ($N_{toy}\,=\,\infty$). Bottom right: truth level distribution according to Equation~\ref{eq:heftpara} for the SM and a few exemplary BSM cases. Couplings not indicated are fixed at their SM value.}
    \label{fig:statvar}
\end{figure}

This is illustrated in Fig.~\ref{fig:statvar}, which shows the dependence of the distribution on the number of thrown toys.
One can see that for a low number of toys the distribution is very noisy and the statistical uncertainty is large, while for a high number of toys the distribution approaches the underlying truth level distribution according to Equation~\ref{eq:heftpara}.
In an additional panel, the truth level distribution for a few exemplary BSM cases with variations in theory parameters such as \klambda and $c_2$ is shown, where couplings not indicated are fixed at their SM value.

\subsection{Iterative basis optimization}

To optimize the selection of a basis, an objective function quantifying the matrix method's ability to model the signal adequately over the considered parameter space is defined. In an optimal basis, the resulting signal template agrees well with a signal template produced through direct simulation (or our toy distribution) and offers a comparatively low statistical uncertainty that is not much higher than the templates that are used as input to the matrix method. As a practical concern, one can add a third quality criteria: the avoidance of negative event counts. Those, even if covered by statistical uncertainties, are nonphysical and can cause problems within the common statistical tools used in the signal extraction of particle physics analysis.\\

To quantify all three criteria in a single objective function suitable for optimization, the following terms are defined by comparing histograms of a signal observable, such as \mHH, obtained from direct simulation or toys, $H_{t}$, with those produced using the matrix method, $H_{m}$:
\begin{itemize}
    \item The \textbf{Wasserstein distance} or earth movers distance\cite{ramdas2015wassersteinsampletestingrelated, 2020SciPy-NMeth} $d_W(H_{t},H_{m})$ quantifies the "cost" of transforming one distribution/histogram into the other. It is a commonly used measure in machine learning problems as it always has a well defined gradient, and is stable with respect to small variations. As an additional advantage for comparing kinematic histograms, it is not a bin by bin measure, but a true distance metric: i.e., if a histogram of the invariant \HH mass is shifted to slightly lower mass values, the per bin differences might look dramatic at a steeper part of the distribution, while the effect through the experimental lens of resolution and signal acceptance is actually small. The Wasserstein distance takes this into account. In this paper, the implementation of \textsc{SciPy} is used. As the distance is only defined for positive values, we set negative bin entries to 0.0000001. 
    \item A \textbf{statistical uncertainty term} is defined by comparing the per bin error $\delta_i^{m}$ of $H_{m}$ with the corresponding bin content $b_i^{m}$, and $\delta_i^{m}$ with the per bin error $\delta_i^{t}$ of $H_{t}$:\\ $f_{stat}(H_{t},H_{m})=1/N_\text{bins}\cdot\sum_{i=0}^{i=N_\text{bins}}(0.5\cdot\delta_i^\text{m}/b_i^{m} +0.5\cdot\delta_i^{m}/\delta_i^{t})$.
    \item To account for the occurrence of negative bins, their number, $N_{neg}$, is counted in $H_{m}$. This quantity is used to penalize basis choices that result in negative bins in the reconstructed signal template.
\end{itemize}

The final objective function is defined as:
\begin{equation}
\label{eq:scorefunc}
    s(H_{t},H_{m})=\frac{1}{1+a\cdot d_W(H_{t},H_{m}) + b\cdot f_{stat}(H_{t},H_{m}) + c\cdot N_{neg}} ,
\end{equation}
with parameters $a,\,b,\,c$ determining the strength of each respective objective. As default, the values  $a=0.6,\,b=0.3$ and $c=2$ are used. 
This results in a score that takes a value of 1 in the ideal case, 0.5 when $H_{m}$ and $H_{t}$ have equal statistical precision, and approaches 0 in the limit of increasingly poor performance.
    
\subsection{Algorithmic optimization}
For the basis optimization itself, the problem is phrased in the form of a hyperparameter optimization: 
\begin{equation}
 B=\left[ \begin{bmatrix}  c_1^{1},  & c_1^{2},  & \cdots & c_1^{nc}, \end{bmatrix},\, \begin{bmatrix}  c_2^{1},  & c_2^{2},  & \cdots & c_2^{nc},  \end{bmatrix},\, ...\, \begin{bmatrix}  c_{nb}^{1},  & c_{nb}^{2},  & \cdots & c_{nb}^{nc},  \end{bmatrix}\right] ,
 \label{eq:basicbasis}
\end{equation} 
for a case with $nc$ couplings and $nb$ basis points such that it maximizes the objective function $s(H_{t},H_{m})$ over a wide range of test cases.
To reduce the number of hyperparameters, this work postulates a minimal basis to look like:


\begin{multline}\Bigl[ \begin{bmatrix} 0, & \kappa^{(1)}_{t}, & 0, & 0, & 0 \end{bmatrix},\,\\ 
 \begin{bmatrix} \kappa^{(2)}_{\lambda}, & \kappa^{(2)}_{t}, & 0, & 0, & 0 \end{bmatrix},\,\\ 
 \begin{bmatrix} \kappa^{(3)}_{\lambda}, & \kappa^{(3)}_{t}, & 0, & 0, & 0 \end{bmatrix},\,\\ 
 \vdots \\
 \begin{bmatrix}  \kappa^{(21)}_{\lambda}, & \kappa^{(21)}_{t}, & 0, & c^{(21)}_{g}, 0, & 0 \end{bmatrix},\,\\ 
 \begin{bmatrix} 0, & 0, & c^{(22)}_{2}, & c^{(22)}_{g}, & 0 \end{bmatrix},\,\\ 
 \begin{bmatrix} 0, & \kappa^{(23)}_{t}, & c^{(23)}_{2}, & c^{(23)}_{g}, & 0 \end{bmatrix} \Bigl] 
  \label{eq:chosenbasis}
\end{multline}

Each basis point is in the form of $\begin{bmatrix} \klambda, & \kt, & c_2, & c_g, & c_{2g} \end{bmatrix}$. 
The full basis parameterization can be found in the appendix Sec.~\ref{sec:basispara}.
With this choice, each basis point corresponds uniquely to one of the $A_i$ coefficients in Equation~\ref{eq:heftpara}. 
This reduces the number of hyperparameters to 53, while also giving the basis an ordering, making it easier to deal with in a minimizer. Instead, in a basis of general form as in Eq.~\ref{eq:basicbasis}, there are $nb!$ equivalent basis sets with a different ordering. 
The couplings are varied within the ranges summarized in Table~\ref{tab:ranges}.

\begin{table}[H]
    \centering
    \begin{tabular}{c|c}
     HEFT parameter    & Range  \\ %
     \hline
     \klambda & $[-15,\,15]$ \\
    \kt & $[0.5,\,2.5]$  \\
     $c_2$ & $[-3,\,3]$ \\
    $c_g$ & $[-3,\,3]$ \\
    $c_{2g}$& $[-5,\,5]$ \\
    \end{tabular}
    \caption{Parameter ranges used in the basis optimization.}
    \label{tab:ranges}
\end{table}

These ranges were chosen based on the \HH cross section in two-dimensional scans of each pair of HEFT couplings, with the aim of restricting the cross section to $<\approx100\times$ the SM prediction. Larger cross sections are unlikely to be phenomenologically relevant, as they would be expected to be excluded by the \HH signal alone. \\

To optimize this defined hyperparameter problem, the PSO algorithm~\cite{488968,Tani:2020dyi,Tani:2022izz} is used, as it is well suited to problems of this complexity and dimensionality. 
PSO is a population-based stochastic optimization algorithm in which a swarm of particles moves through the hyperparameter space, with each particle characterized by their position and momentum. In each iteration, the objective function is evaluated at the current position of each particle. The subsequent motion of each particle is influenced by both its personal best position, corresponding to the best score previously obtained by that particle, and the global best, which is the hyperparameter coordinates corresponding to the best score of the whole swarm detected so far. The latter information is propagated through the swarm by allowing each particle to communicate with a fixed number of neighboring particles at each iteration. Based on these two attractors and its current position, the coordinates of each particle are updated for the next iteration. Retaining a contribution from the previous momentum promotes exploration of the parameter space, while the attraction towards both the personal and global best positions guides the swarm towards promising regions of the parameter space and mitigates the chance of the swarm getting stuck in a local minimum/maximum. \\

As an alternative, a Bayesian optimization\cite{Tani:2022izz,BayesPaper1,BayesPaper2,BayesPaper3,BayesPaper4,BayesBook} (BO) was tried, but PSO was found to be a more reliable choice as BOs surrogate functions never seemed to sufficiently learn the underlying score landscape. 
To evaluate the performance of a basis, the score is summed over two sets of toy-based test points: points distributed across two-dimensional scan planes within the parameter ranges defined above, and 5000 points randomly distributed throughout the full parameter space.\\

\begin{figure}[h!]
    \centering
    \includegraphics[width=0.75\linewidth]{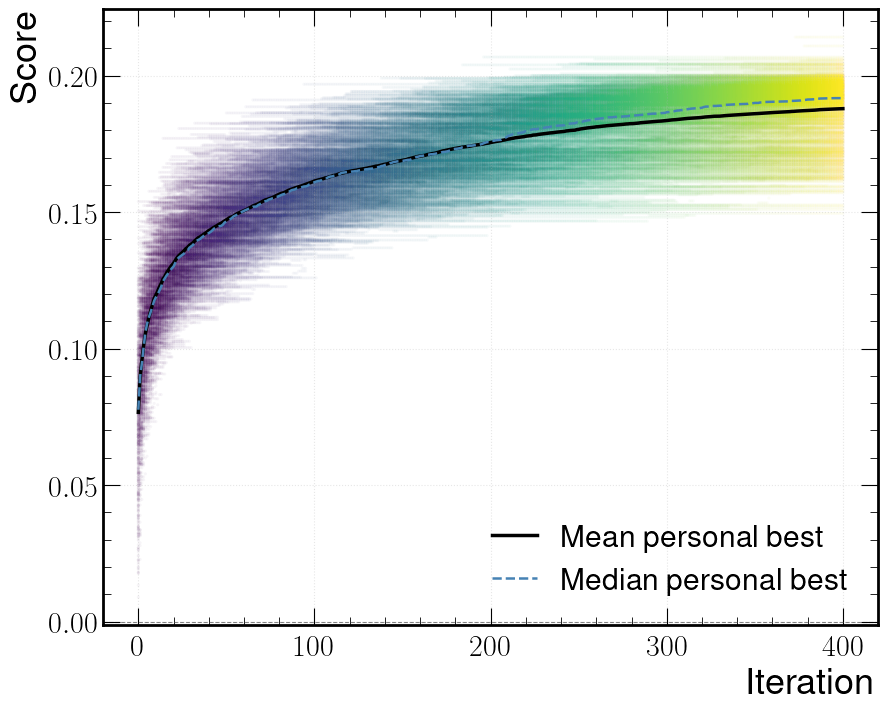}    
    \caption{The best personal score of each particle over the course of the optimization. The median and mean best personal score of all particles is also shown. Note that this plot doesn't show the actual score per iteration for the particles, but their personal best, and therefore the noise of exploration is excluded from this figure. }
    \label{fig:convergence}
\end{figure}

Fig.~\ref{fig:convergence} shows the convergence of the PSO score. Different configurations of the score parameters $a,\,b,\,c$ were tried, and found to yield 
similarly strong basis sets. The implementation of PSO used in Refs.~\cite{Tanigithubpso,Tani:2020dyi,Tani:2022izz} was used.
PSO was configured with 800 "particles" and the number of informants, i.e. the number of particles exchanging information about the global best, was set to 5.\\

\begin{figure}
    \centering
    \includegraphics[width=0.68\linewidth]{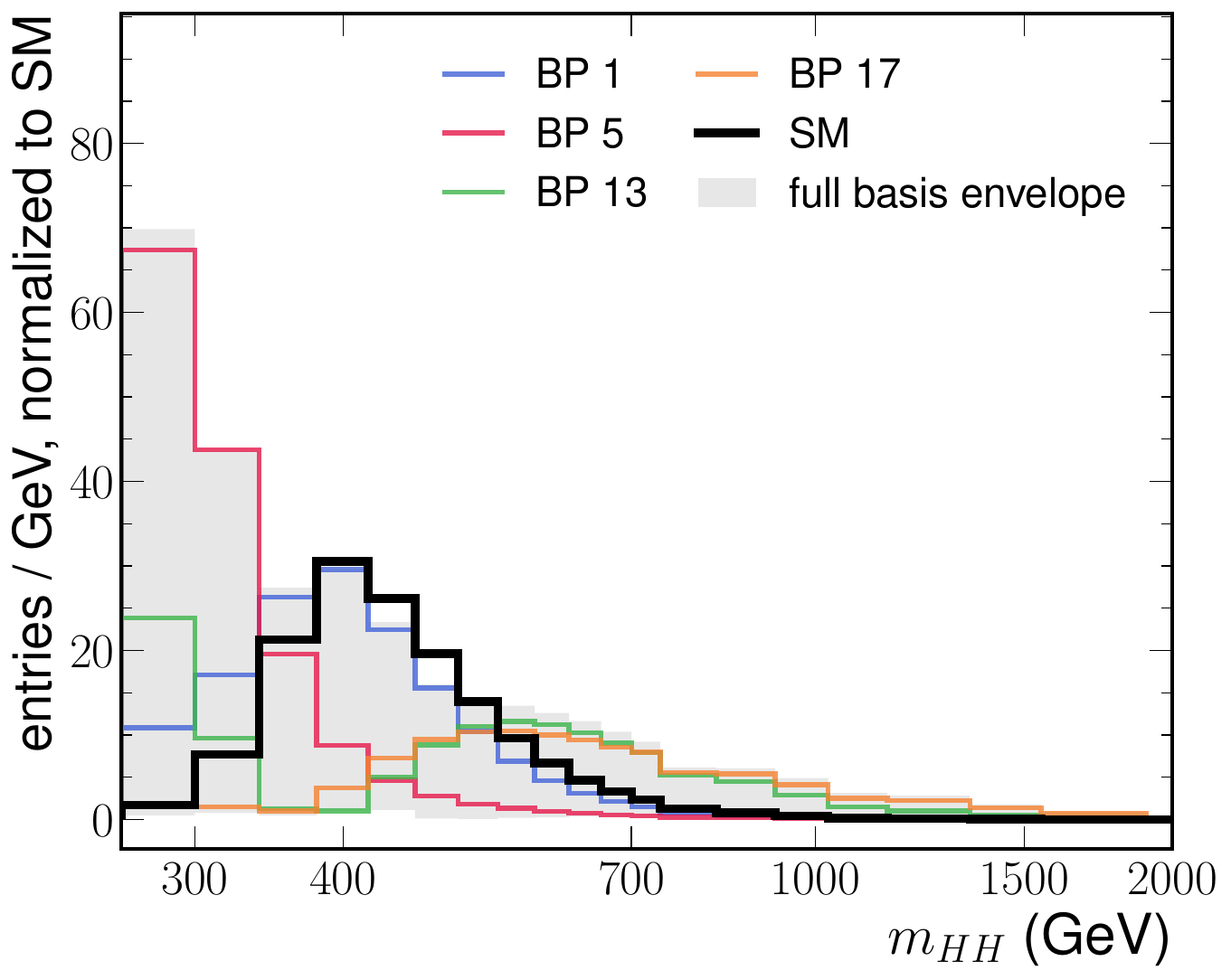}
    \caption{The \mHH shapes spanned by the basis sets found for HEFT (Table~\ref{tab:bestheft}). The gray band is the envelope of the different basis points; the colored lines are four representative basis points, labeled by the couplings switched on at each of them; the thick black line is the SM.
    }
    \label{fig:basisoverview}
\end{figure}

The best performing basis set is given in Table~\ref{tab:bestheft}. 
To shorten and simplify the notation, we introduce the acronym "BP" for each of the basis points. 
Fig.~\ref{fig:basisoverview} shows an overview of the \mHH shapes present in the basis set. 
For visualization purposes, only a few representative basis points are shown explicitly, while the range of kinematics between all the basis points is shown as a gray shaded area. 
As can be seen, the different basis sets provide good coverage of a broad range of kinematic configurations.
Figures with the individual basis point shapes can be found in appendix Sec.~\ref{sec:basisshapes}. \\

Four main features can be identified in the \mHH shapes present in the basis, consistent with the findings of previous cluster analyses and the construction of shape benchmarks in Refs.~\cite{Carvalho:2017vnu,Alasfar:2023xpc}.
A first group is threshold-like: the distribution has its maximum in the first accessible \mHH bin and falls monotonically at higher masses.
A second group exhibits SM-like kinematics, with a maximum around $400\GeV$.
A third group shows a double peak due to destructive interference between the SM box and triangle diagrams (top left and top right diagrams, respectively, in Fig.~\ref{fig:feymnhh}), with a maximum at threshold and a second maximum between $450$ and $600\GeV$.
The fourth group is mostly boosted: the region close to threshold is suppressed and most of the rate is concentrated above $450\GeV$, with the maximum at $500$--$600\GeV$.
The boosted behavior is observed for basis points that switch on one of the two-Higgs contact interactions, $c_2$ or $c_{2g}$, for which the box contribution dominates over the triangle contribution.
This behavior arises from interference effects: either contact interaction considered individually still produces a maximum below $400\GeV$, as does the box contribution considered in isolation.
Their interference suppresses the region close to threshold, shifting the maximum of the resulting distribution towards higher \mHH. \\

\begin{table}
    \centering
    \begin{tabular}{l|c|c|c|c|c}
      Basis point & \klambda & \kt & $c_2$ & $c_{g}$ & $c_{2g}$ \\
      \hline
      $\mathrm{BP}_{1}$ & 0 & 2.349 & 0 & 0 & 0 \\
      $\mathrm{BP}_{2}$ & 0 & 0 & 1.385 & 0 & 0 \\
      $\mathrm{BP}_{3}$ & 0 & 2.206 & 2.532 & 0 & 0 \\
      $\mathrm{BP}_{4}$ & 13.670 & 0.772 & 0 & 0 & 0 \\
      $\mathrm{BP}_{5}$ & 6.579 & 1.469 & 0 & 0 & 0 \\
      $\mathrm{BP}_{6}$ & 0 & 0 & -2.345 & 0 & 2.722 \\
      $\mathrm{BP}_{7}$ & 8.548 & 0 & 0 & 2.561 & -2.314 \\
      $\mathrm{BP}_{8}$ & 0 & 0 & 0 & 0 & 1.429 \\
      $\mathrm{BP}_{9}$ & 14.530 & 2.469 & 0 & 0 & -1.468 \\
      $\mathrm{BP}_{10}$ & 8.953 & 0 & 2.325 & -1.662 & 0 \\
      $\mathrm{BP}_{11}$ & 0.249 & 0 & 0 & 4.782 & 0 \\
      $\mathrm{BP}_{12}$ & -4.324 & -2.353 & 0 & -4.699 & 0 \\
      $\mathrm{BP}_{13}$ & -14.192 & 0.834 & 2.654 & 0 & 0 \\
      $\mathrm{BP}_{14}$ & 0 & 2.234 & 0 & 0 & 1.969 \\
      $\mathrm{BP}_{15}$ & -11.201 & 1.058 & 0 & -3.321 & 0 \\
      $\mathrm{BP}_{16}$ & 0 & 0 & 0 & -5.000 & -0.888 \\
      $\mathrm{BP}_{17}$ & 0 & 1.713 & 0 & -5.000 & 1.748 \\
      $\mathrm{BP}_{18}$ & 0 & 1.461 & 0 & 4.739 & 0 \\
      $\mathrm{BP}_{19}$ & 0 & 0.929 & 0 & 5.000 & 0 \\
      $\mathrm{BP}_{20}$ & -14.882 & 0 & 0 & -5.000 & 0 \\
      $\mathrm{BP}_{21}$ & 13.347 & 0.856 & 0 & -0.849 & 0 \\
      $\mathrm{BP}_{22}$ & 0 & 0 & -1.711 & -5.000 & 0 \\
      $\mathrm{BP}_{23}$ & 0 & 1.640 & 1.919 & -4.236 & 0 \\
    \end{tabular}
    \caption{Best basis found for the HEFT case with 23 basis points $\mathrm{BP}_i$ used as input to the matrix method, corresponding to different $A_i$ coefficients in Equation~\ref{eq:heftpara}. 
    }
    \label{tab:bestheft}
\end{table}
 
One property of the score defined above deserves to be made explicit, as it
determines the applicability range of a given basis. 
Of the two ingredients balanced by the optimization, only one is intrinsic to the basis itself. 
The numerical stability of the inversion is determined by the matrix $C$, whose entries are the monomials of the parameterization evaluated at the chosen coupling points. Since no cross section information enters $C$, 
changing $\sqrt{s}$ leaves both $C$ and its condition number unchanged. In contrast, the statistical term depends on the number of events in each basis sample and therefore varies with the center-of-mass energy. Consequently, re-optimizing the basis at a different energy can shift the basis points only through changes in the expected sample sizes, rather than through changes in the conditioning of the matrix. \\

We accordingly recommend the basis given in Table~\ref{tab:bestheft} for $13$, $13.6$ and
$14\TeV$ alike, adjusting the number of generated events rather than the coupling points
when moving between center-of-mass energies. 
App.~\ref{sec:appendix_xsec_from_basis} validates this choice using the inclusive cross section. 
The coefficients extracted using the basis at $13$ and $13.6\TeV$ agree with the independent determination of Ref.~\cite{ELR_R5}. At $14\TeV$, for which the samples are generated in this work, they reproduce the simulated cross sections at a set of points not used in the inversion. 

\clearpage
\section{Performance validations}
\label{sec:results}

The performance of the basis found in the previous section is assessed at three different levels: 
\begin{enumerate}
    \item Comparing the toy-generated \mHH distributions with the ones obtained using the matrix method (MM);
    \item Comparing agreement on other variables by comparing LHE events to MM;
    \item Checking the performance of the presented approach and validating it in a realistic analysis signal region, using materials made publicly available by the CMS collaboration on the HH$\rightarrow$ 4b channel~\cite{hepdata.171917,CMS:2026znu}.
\end{enumerate}

\subsection{Validations on toys}

\begin{figure}
    \centering
    \includegraphics[width=0.4\linewidth]{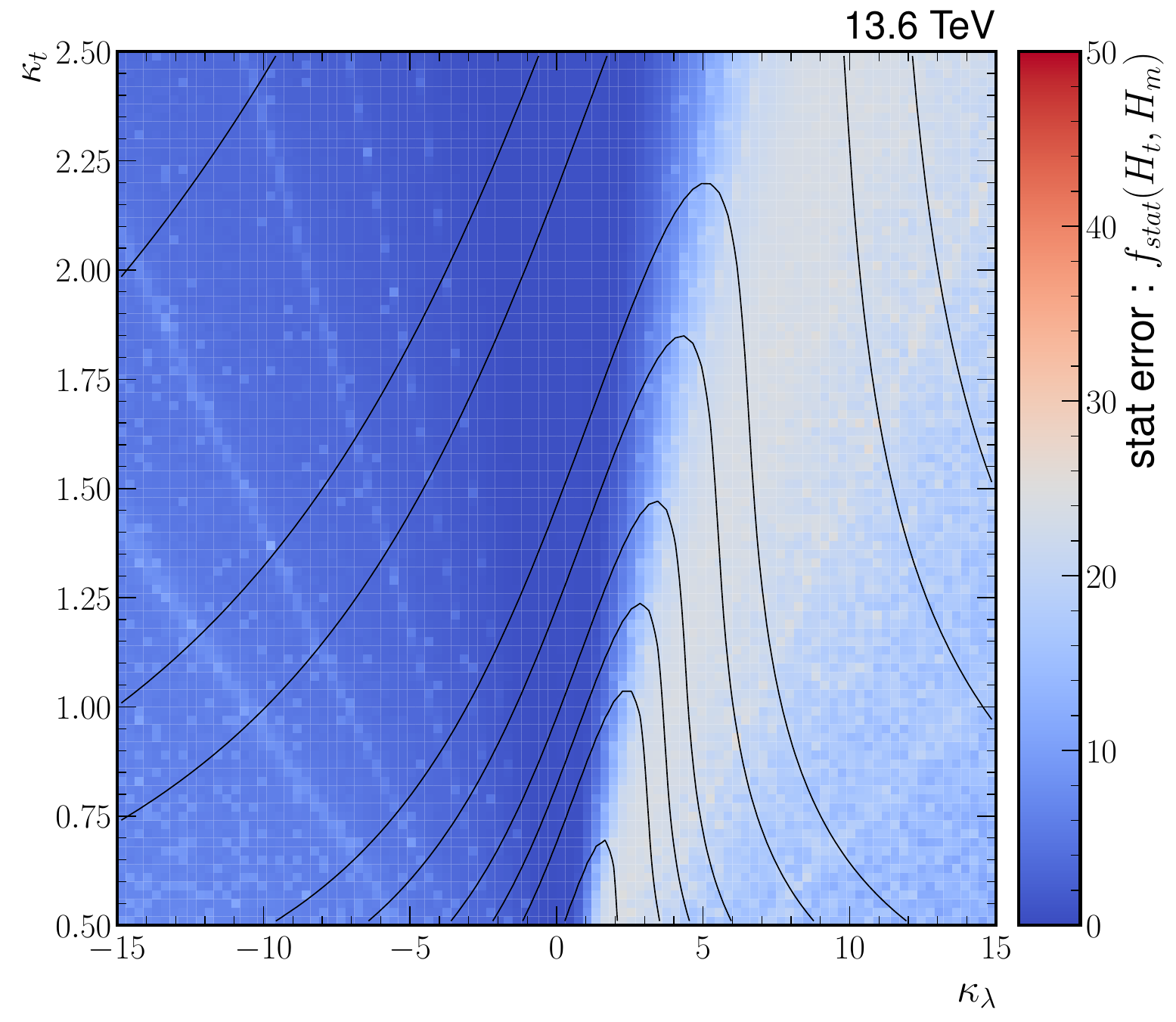}
     \includegraphics[width=0.4\linewidth]{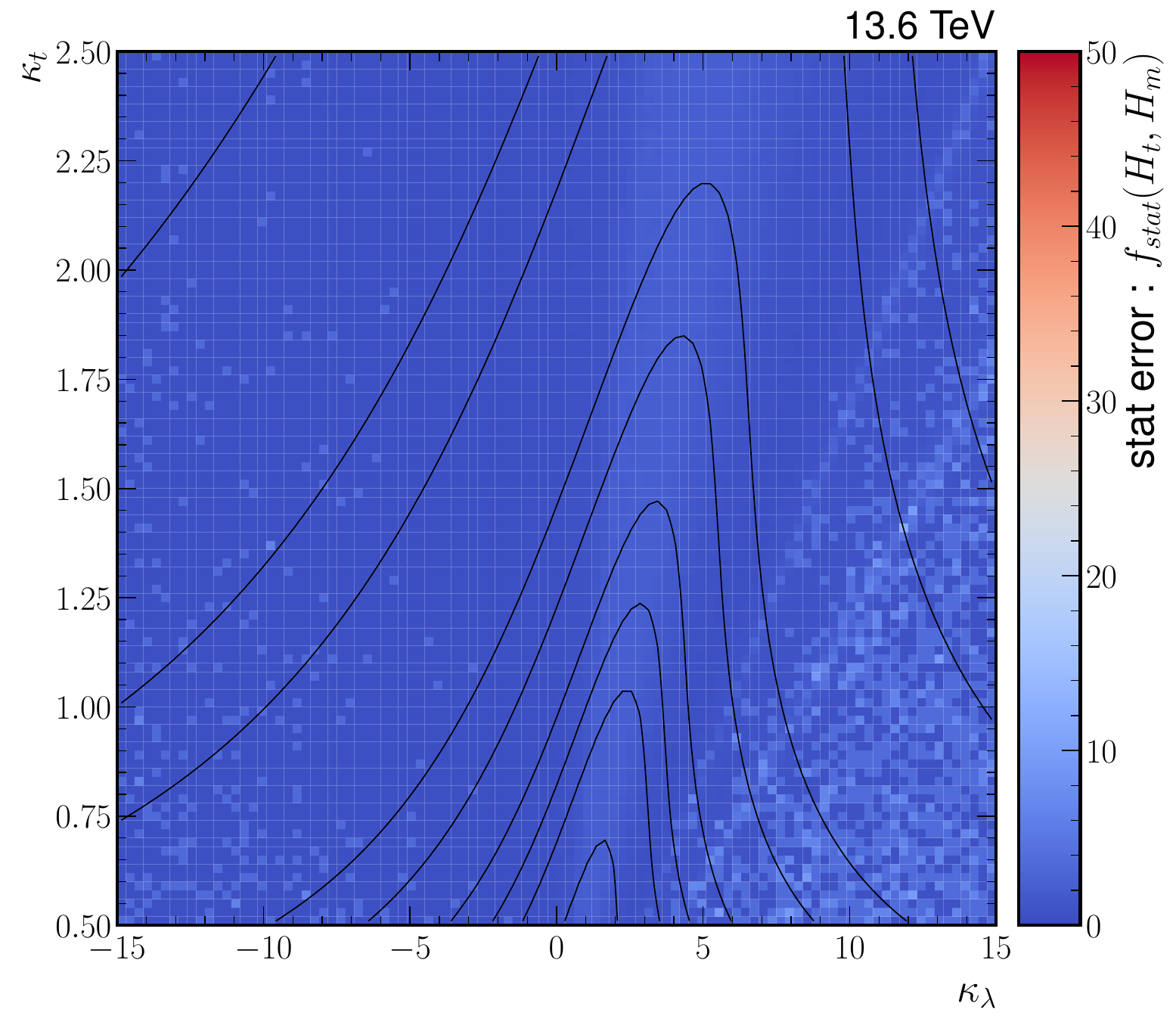}\\
      \includegraphics[width=0.4\linewidth]{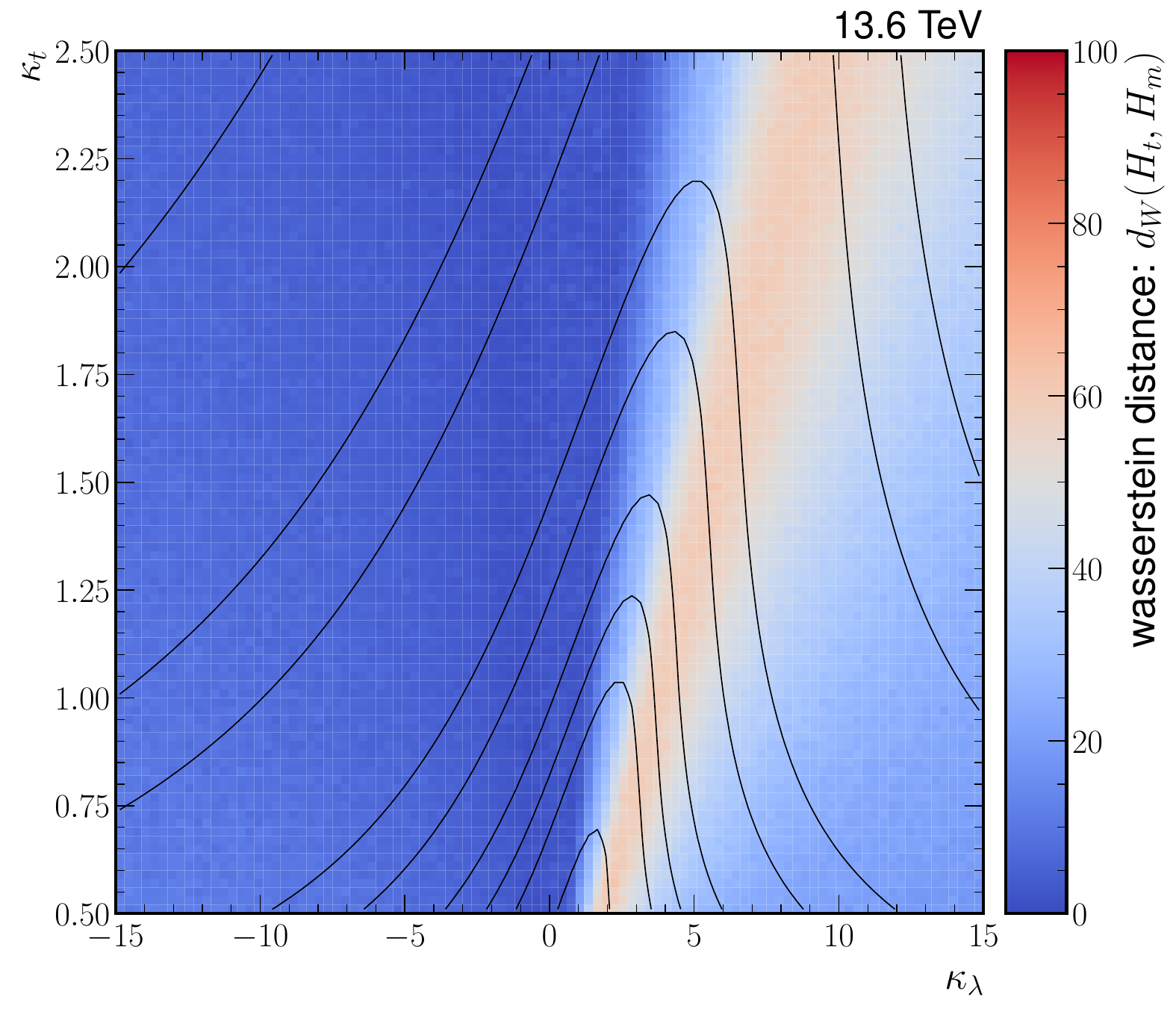}
     \includegraphics[width=0.4\linewidth]{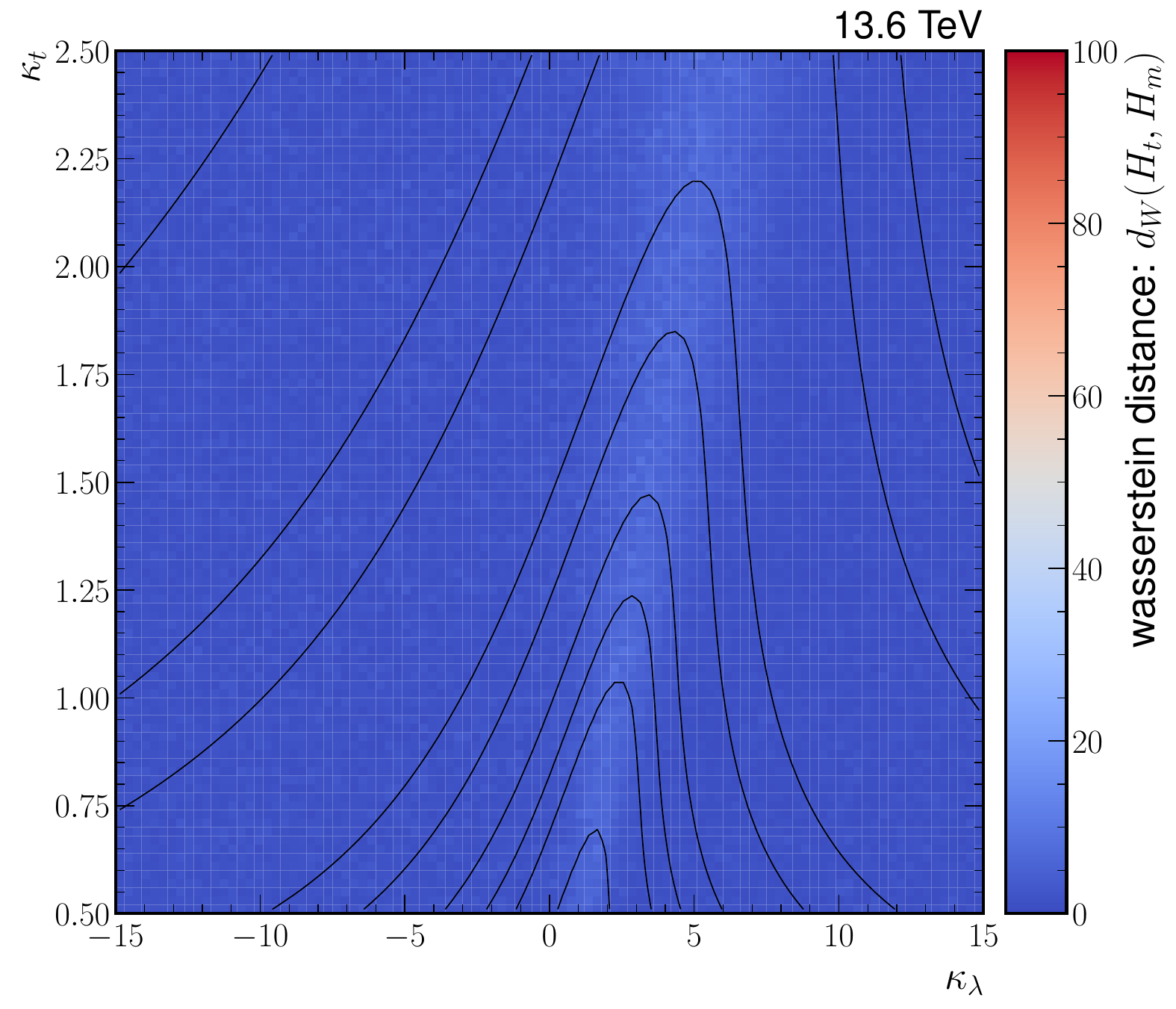}\\
    \caption{The relative statistical uncertainty term $f_{stat}(H_{t},H_{m})$ (top) and Wasserstein distance $d_W(H_{t},H_{m})$ (bottom) between the toy-based \mHH shape $H_t$ and the matrix-method prediction $H_m$. The $x$- and $y$-axes correspond to \klambda and $\kappa_t$, respectively, while the $z$-axis shows the corresponding metric. Results are shown for a non-optimized basis (left) and the PSO-optimized basis summarized in Table~\ref{tab:bestheft} (right).}
    \label{fig:comparePSO_SM_like}
\end{figure}

To evaluate the performance of the basis using toy \mHH shapes, the two metrics utilized in the optimization process are examined: $d_W(H_{t},H_{m})$ and $f_{stat}(H_{t},H_{m})$. 
%
The MM extrapolations obtained using a ``starting basis'', defined by setting the coefficients in 
Eq.~\ref{eq:chosenbasis}
to $1$ or $-1$, are compared with those obtained using the PSO-optimized basis in Figure~\ref{fig:comparePSO_SM_like}. The comparison is first performed for variations of the SM-like couplings \klambda and \kt, which provide the simplest case considered here, as they modify the relative contributions and interference of the SM-like triangle and box diagrams in \ggHH production without introducing additional interaction vertices.
Here, the non-optimized basis patterns for the largest \(d_W(H_{t},H_{m})\) and \(f_{stat}(H_{t},H_{m})\) correspond to minima in cross sections, indicating cancellations between diagrams. 
These patterns smooth out with the optimized basis, showing the basis optimization to work as expected. \\

\begin{figure}
    \centering
      \includegraphics[width=0.4\linewidth]{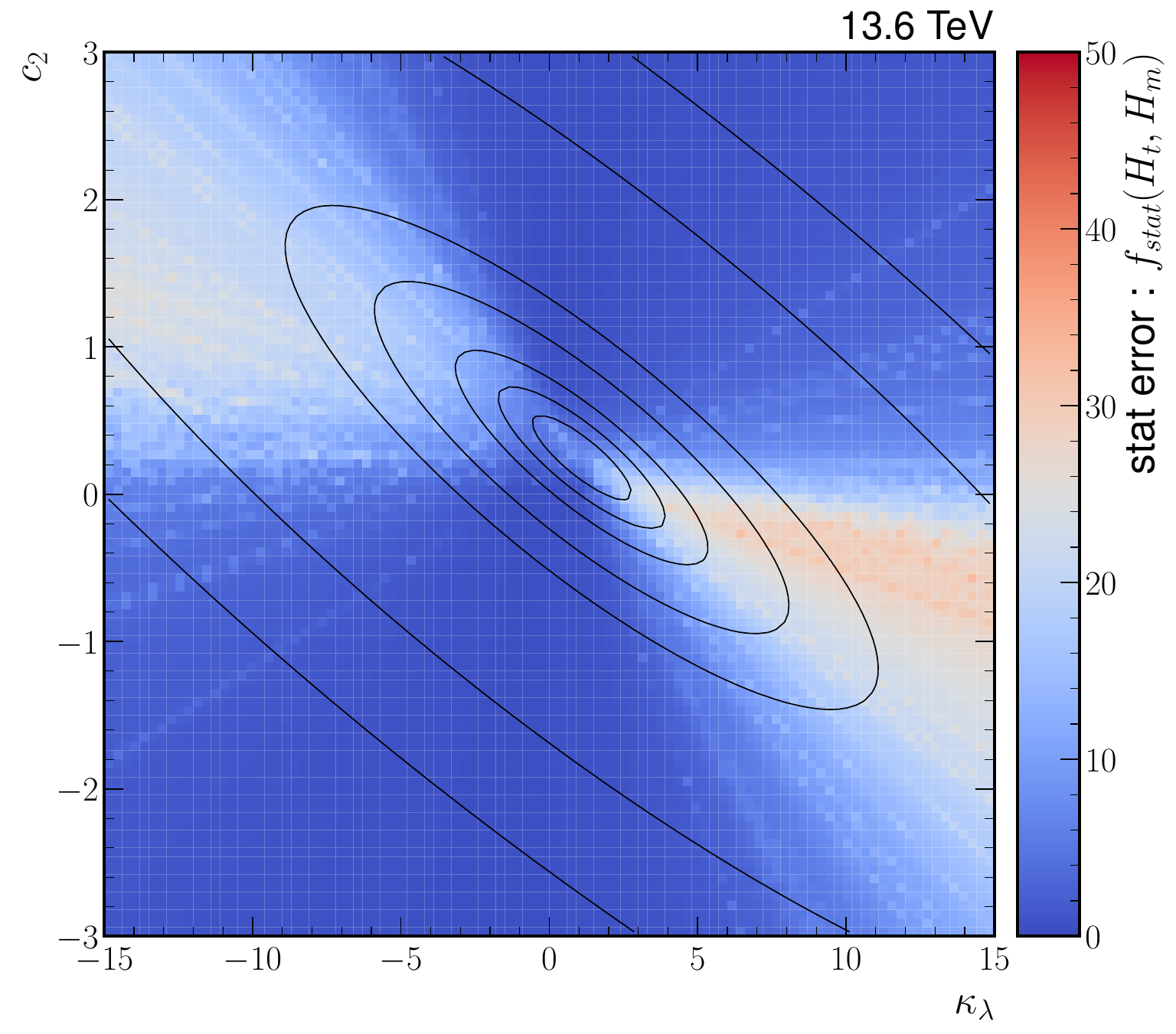}
     \includegraphics[width=0.4\linewidth]{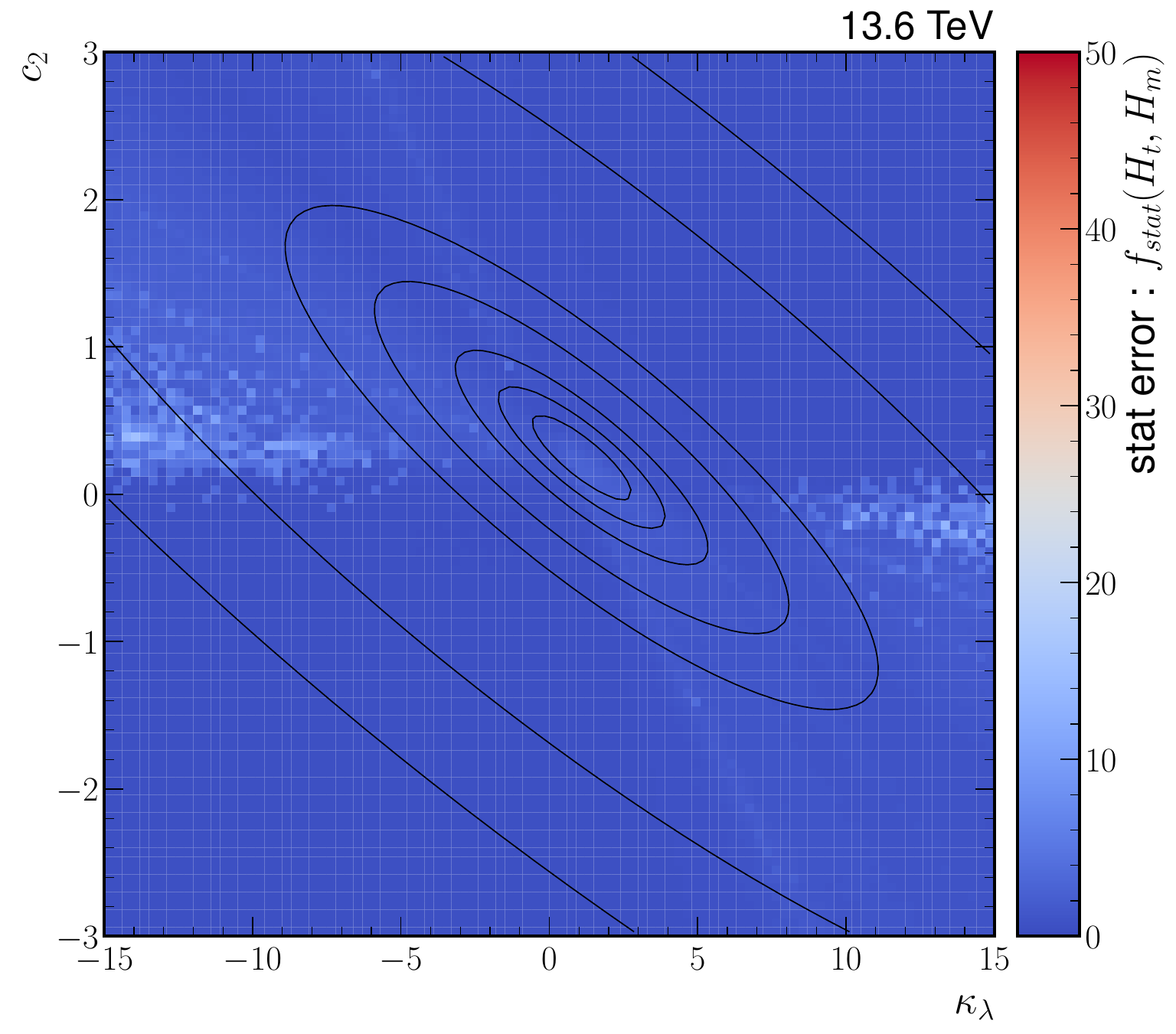}\\
    \caption{The relative statistical uncertainty term $f_{stat}(H_{t},H_{m})$ between the toy based \mHH shape $H_{t}$ and the \mHH shape obtained from the matrix method $H_{m}$. 
    The $x$- and $y$-axes correspond to \klambda and $c_2$, respectively, while the $z$-axis shows the corresponding metric. Results are shown for a non-optimized basis (left) and the PSO-optimized basis summarized in Table~\ref{tab:bestheft} (right).}
    \label{fig:comparePSO_BSM_like_1}
\end{figure}

\begin{figure}
    \centering
      \includegraphics[width=0.4\linewidth]{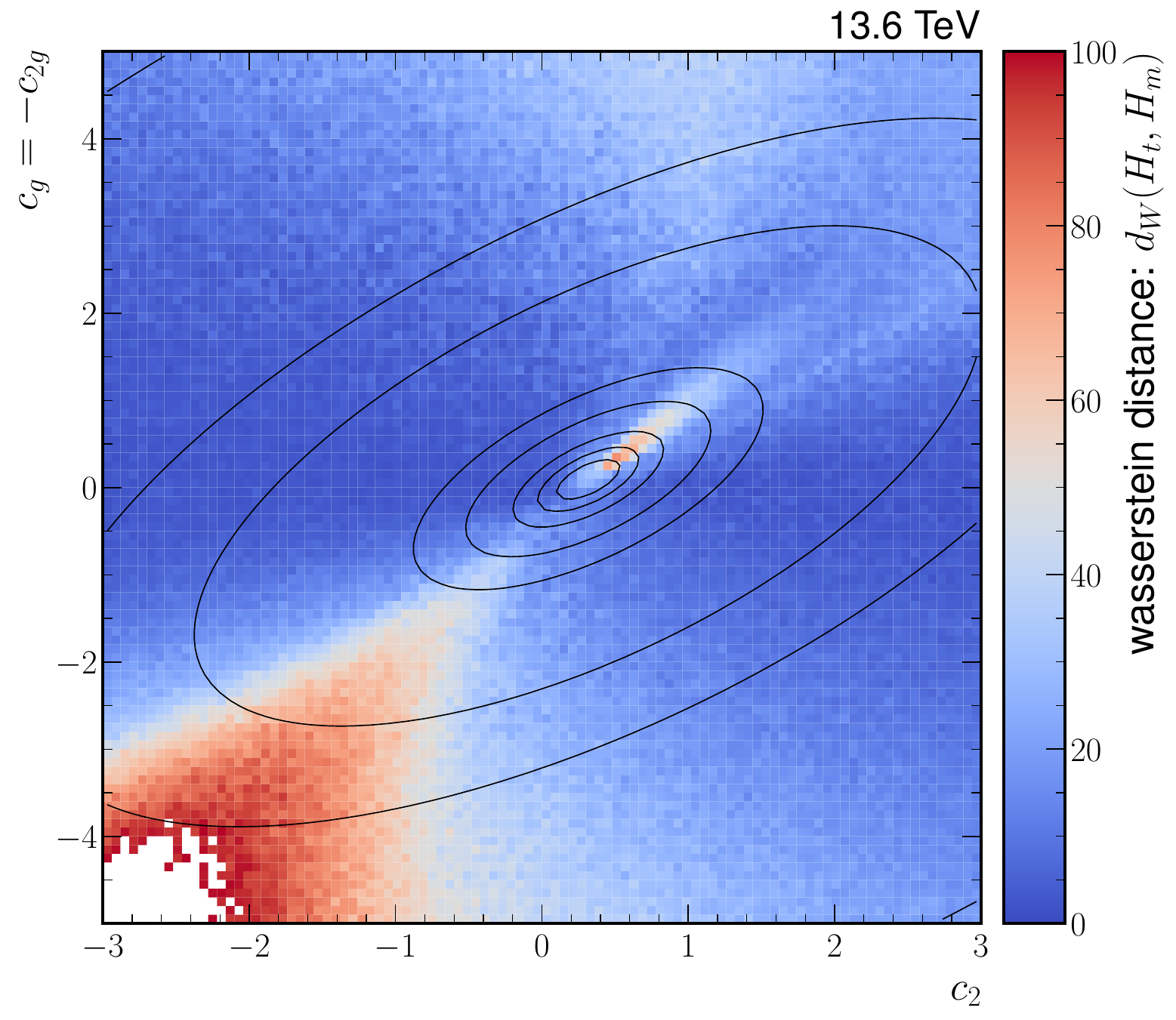}
     \includegraphics[width=0.4\linewidth]{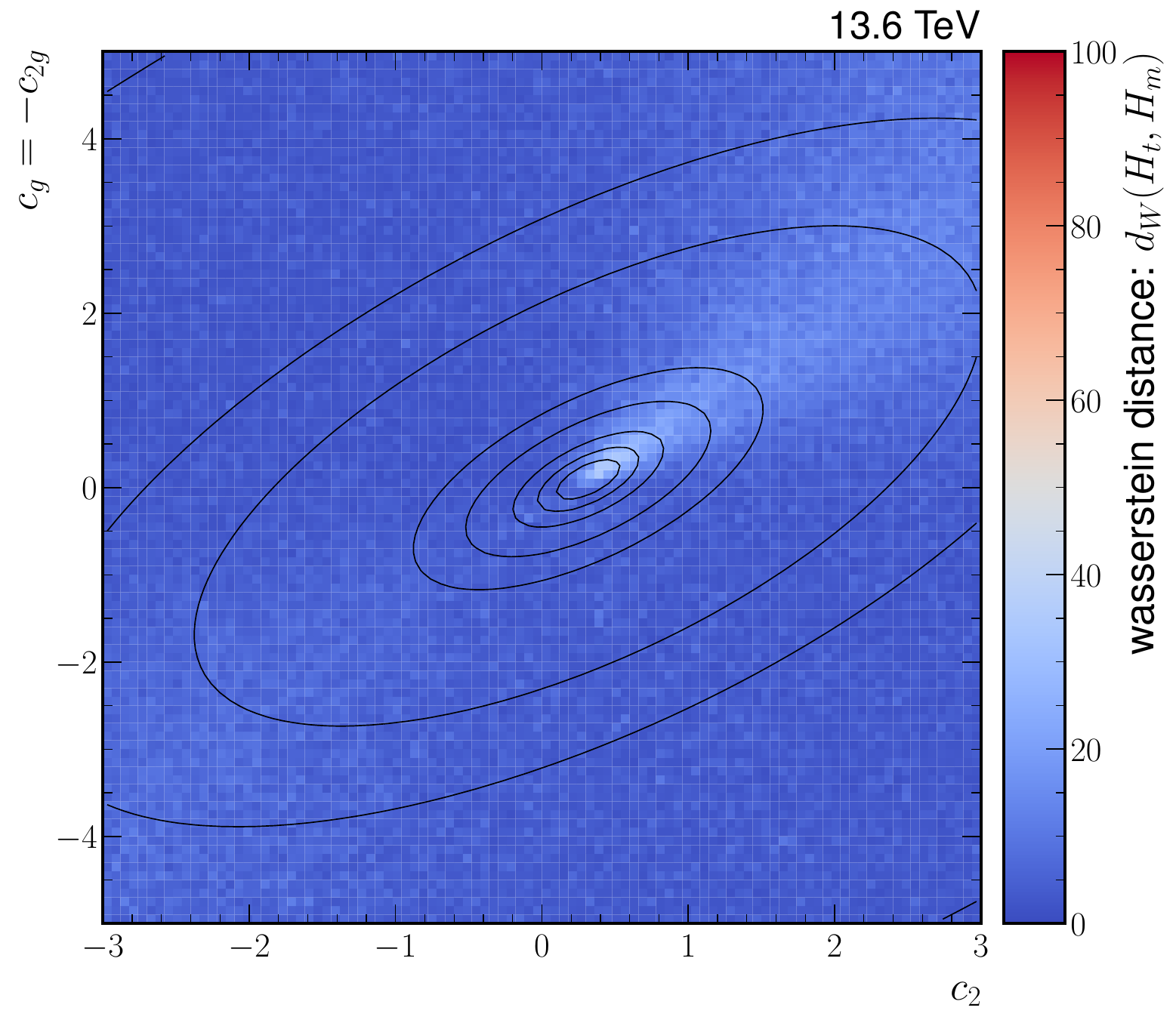}\\
    \caption{The Wasserstein distance $d_W(H_{t},H_{m})$ between the toy based \mHH shape $H_{t}$ and the \mHH shape obtained from the matrix method $H_{m}$. The $x$- and $y$-axes correspond to $c_2$ and $c_g$, respectively, while the $z$-axis shows the corresponding metric.Results are shown for a non-optimized basis (left) and the PSO-optimized basis summarized in Table~\ref{tab:bestheft} (right).}
    \label{fig:comparePSO_BSM_like_2}
\end{figure}

Introducing BSM effects increases the complexity of the process, adding more diagrams and interference terms. 
In Figure~\ref{fig:comparePSO_BSM_like_1}, where the $c_2$ parameter is varied with $\klambda$, larger values are noted in the non-optimized results compared to the SM-like parameters, but they also smooth out with optimization.
Figure~\ref{fig:comparePSO_BSM_like_2} shows a pure BSM case focusing on $d_W(H_{t},H_{m})$, with BSM couplings $c_{2g}$ and $c_2$. 
Here, $c_g$ is kept at $c_g = -c_{2g}$ to adhere to SMEFT correlation as indicated in~\cite{Carvalho:2017vnu}, maximizing the number of diagrams and complexity of the modeling in this last toys demonstration.
In this scenario, large deviations are noted in the non-optimized basis but are again resolved with the optimized basis. 



\subsection{Performance on LHE events}

The toy \mHH shapes are based on a simplified model of the di-Higgs process and therefore do not capture the full kinematic information of the process.
To evaluate the performance of the MM more accurately, we analyze Les Houches Events (LHE) that are generated using a complete matrix element calculation, capturing all the kinematic information of the process.
This evaluation is conducted using matrix-element level events generated with the \texttt{POWHEG-BOX-V2} framework~\cite{powheg1,powheg2,powheg3}, using the non-linear (HEFT) implementation of \ggHH at NLO QCD with full top-quark mass dependence of Ref.~\cite{HEFTpowheg} and the cross section parameterization of Ref.~\cite{ELR_R5}. 
The samples are produced at $\sqrt{s}=13$ and $13.6~\TeV$ with the \texttt{PDF4LHC15nlo30} parton distribution set~\cite{pdf}, from which $\alpha_s(m_\PZ)=0.118$ is also taken. The top-quark mass is fixed to $m_\PQt=173~\GeV$ in the on-shell scheme, the Higgs boson mass to $m_\PH=125~\GeV$, and the renormalization, factorization are all set to $\mu_\mathrm{R}=\mu_\mathrm{F}=
\mHH/2$. The \textsc{POWHEG} method matches the NLO QCD calculation to a parton shower by generating the hardest emission first and regulating the remaining radiation with its Sudakov form factor. Since the matrix method is applied to matrix-element level distributions, the events are used at LHE level and are not showered, so no further matching or merging prescription enters this study. This configuration is identical to the one used to extract the ELR coefficients in Ref.~\cite{ELR_R5}, where the full list of generator inputs is tabulated, so that the toy \mHH shapes, the ELR-derived basis templates and the LHE test samples all correspond to the same generator setup.\\

For the derivation of the $A_i$ coefficients on which this works toys are based, 5,000 samples with 40,000 LHE events each, corresponding to random combinations of coupling parameters within the relevant coupling space. 
These samples are also employed in validation studies on the MM in this report.
Random combinations of coupling parameters are drawn from Gaussian distributions centered around the Standard Model values, ensuring that the generated events capture a wide variety of kinematic configurations.
The coupling ranges used for the ELR are larger than those used for the basis optimization, listed in Table~\ref{tab:ranges}, so the region relevant for the MM is fully contained in them.
More details on the samples set can be found in Ref.~\cite{ELR_R5}. 
They are available for public use and can be found in~\cite{carvalho_2026_24941911}.\\


As a first step, the performance of the MM on the LHE events is compared with that obtained using the toy-based \mHH shapes. The distributions of $d_W(H_{t},H_{m})$ 
are evaluated using both the toy-based test set and a dedicated set of LHE events.
For the evaluation using LHE events, 4000 of the 5000 samples are used, while the remaining 1000 are reserved for modeling the MM basis points through ELR. For a fair comparison, the ``simulation budget'' of each basis set is kept constant by undersampling events from the LHE samples where necessary. \\

\begin{figure}
    \centering
    \includegraphics[width=0.58\linewidth]{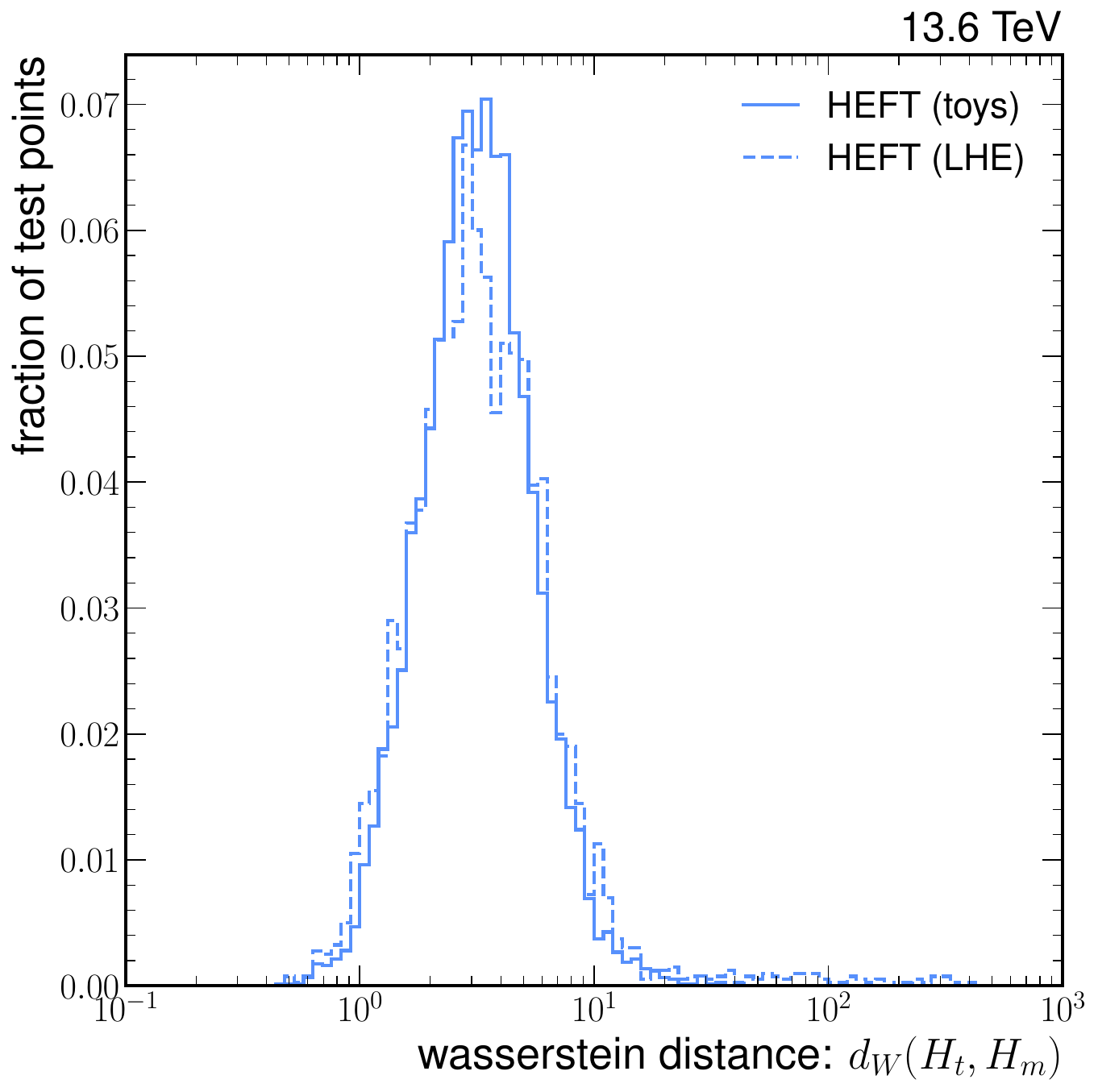}\hfill
    \caption{Distributions of  $d_W(H_{t},H_{m})$ 
    for the HEFT basis of Table~\ref{tab:bestheft}. Solid lines are evaluated on toy \mHH shapes and dashed lines on the LHE events. Each histogram is normalized to the number of test points. The x-axis is logarithmic.
    }
    \label{fig:performance}
\end{figure}

The resulting performance is shown in Figure~\ref{fig:performance} through the distributions of $d_W(H_t,H_m)$ evaluated using both the toy-based \mHH shapes and the LHE events. Very similar performance is observed for the LHE events and the toy-based evaluation. \\


 \label{sec:uncertainties}

From the two-dimensional distributions of $d_W(H_{t},H_{m})$ and $f_{stat}(H_{t},H_{m})$, four characteristic performance regimes can be identified. 
Cases with low $d_W(H_{t},H_{m})$ and low $f_{stat}(H_{t},H_{m})$ are considered ideal, as good agreement between the shapes is obtained with low statistical uncertainty.
Cases with low $d_W(H_{t},H_{m})$ but high $f_{stat}(H_{t},H_{m})$ are less optimal, as good shape agreement is maintained but larger statistical uncertainties are present.
Cases in which both $d_W(H_{t},H_{m})$ and $f_{stat}(H_{t},H_{m})$ are high are less favorable, as disagreement between the shapes is observed, although it is at least partially covered by the statistical uncertainties.
Finally, cases with high $d_W(H_{t},H_{m})$ but low $f_{stat}(H_{t},H_{m})$ are of particular concern, as disagreement between the modeled and true shapes can be observed without being accounted for by the statistical uncertainties.
Based on the observed performance, points satisfying $d_W(H_{t},H_{m})>50$ and $f_{stat}(H_{t},H_{m})<1$ are classified as belonging to the problematic region.
This region corresponds to large shape discrepancies accompanied by comparatively small statistical uncertainties. \\

\begin{figure}
    \centering
    \includegraphics[width=0.55\linewidth]{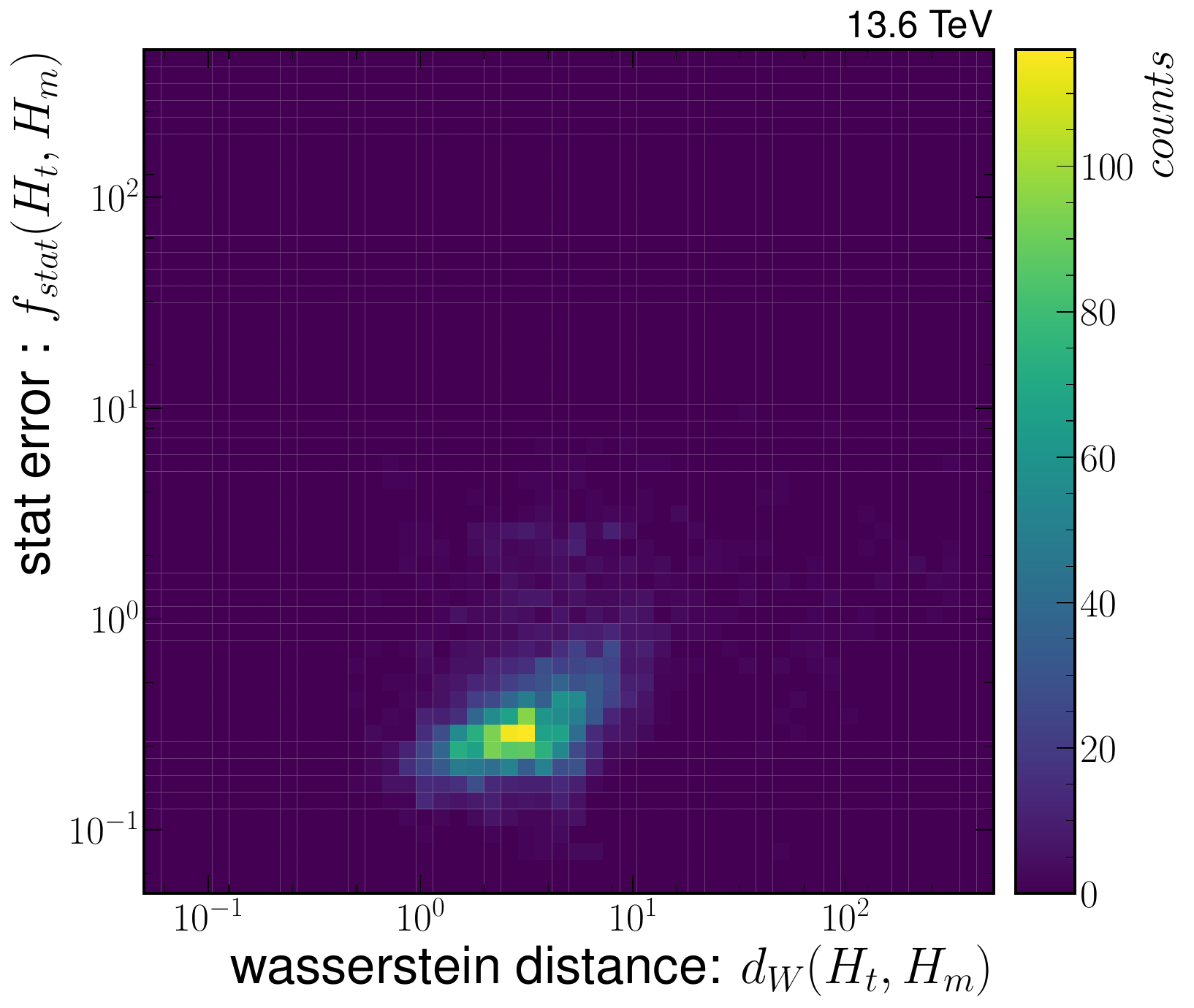}
    \caption{2D distributions of $d_W(H_{t},H_{m})$ vs $f_{stat}(H_{t},H_{m})$ on the \mHH shapes as evaluated on 4000 LHE points.}
    \label{fig:lhe_performance2D}
\end{figure}

The two-dimensional distribution of $d_W(H_{t},H_{m})$ versus $f_{stat}(H_{t},H_{m})$ for the LHE \mHH shapes is shown in Figure~\ref{fig:lhe_performance2D}.
The MM is evaluated on the LHE test set using the basis points listed in Table~\ref{tab:bestheft}.
Most points are concentrated at low values of $d_W(H_{t},H_{m})$, with the vast majority exhibiting $d_W(H_{t},H_{m})<10$ and reasonable values of $f_{stat}(H_{t},H_{m})$.
Only a small number of points extend towards larger values of $d_W(H_{t},H_{m})$, with very few falling within the problematic region defined above.
This demonstrates that good modeling performance is achieved across the vast majority of the parameter space considered. \\

Although rare, phase-space points within the problematic region can result in biased signal shapes for which the discrepancy is not sufficiently covered by the statistical uncertainty.
An additional systematic uncertainty is therefore required for such cases.
The Wasserstein distance $d_W(H_{t},H_{m})$ provides a measure of the magnitude of the shape discrepancy and can be used to define the corresponding systematic uncertainty. \\

Based on these results, a bin-by-bin uncertainty ranging from $d_W(H_{t},H_{m})/2\,\%$ to $d_W(H_{t},H_{m})\,\%$ of the bin content is proposed for each resulting signal distribution.
For this purpose, the values of $d_W(H_{t},H_{m})$ obtained from the toy-based evaluation for all relevant scan planes are provided as JSON files and can be found in~\cite{carvalho_2026_24941911}.
One file is provided for each coupling plane, allowing the corresponding uncertainty to be obtained directly for any coupling point of interest. \\

\begin{figure}
    \centering
    \includegraphics[width=0.49\linewidth]{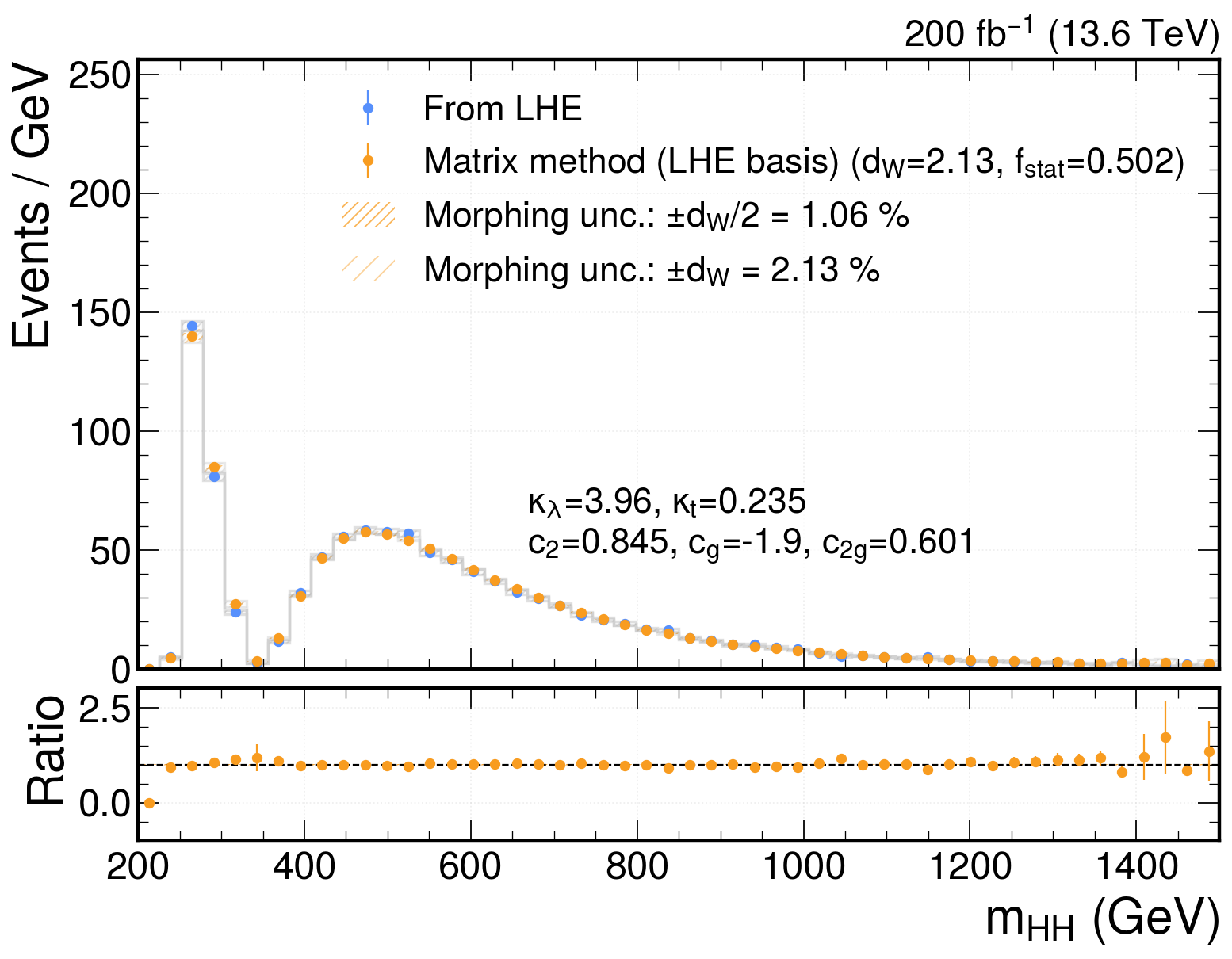}
    \includegraphics[width=0.49\linewidth]{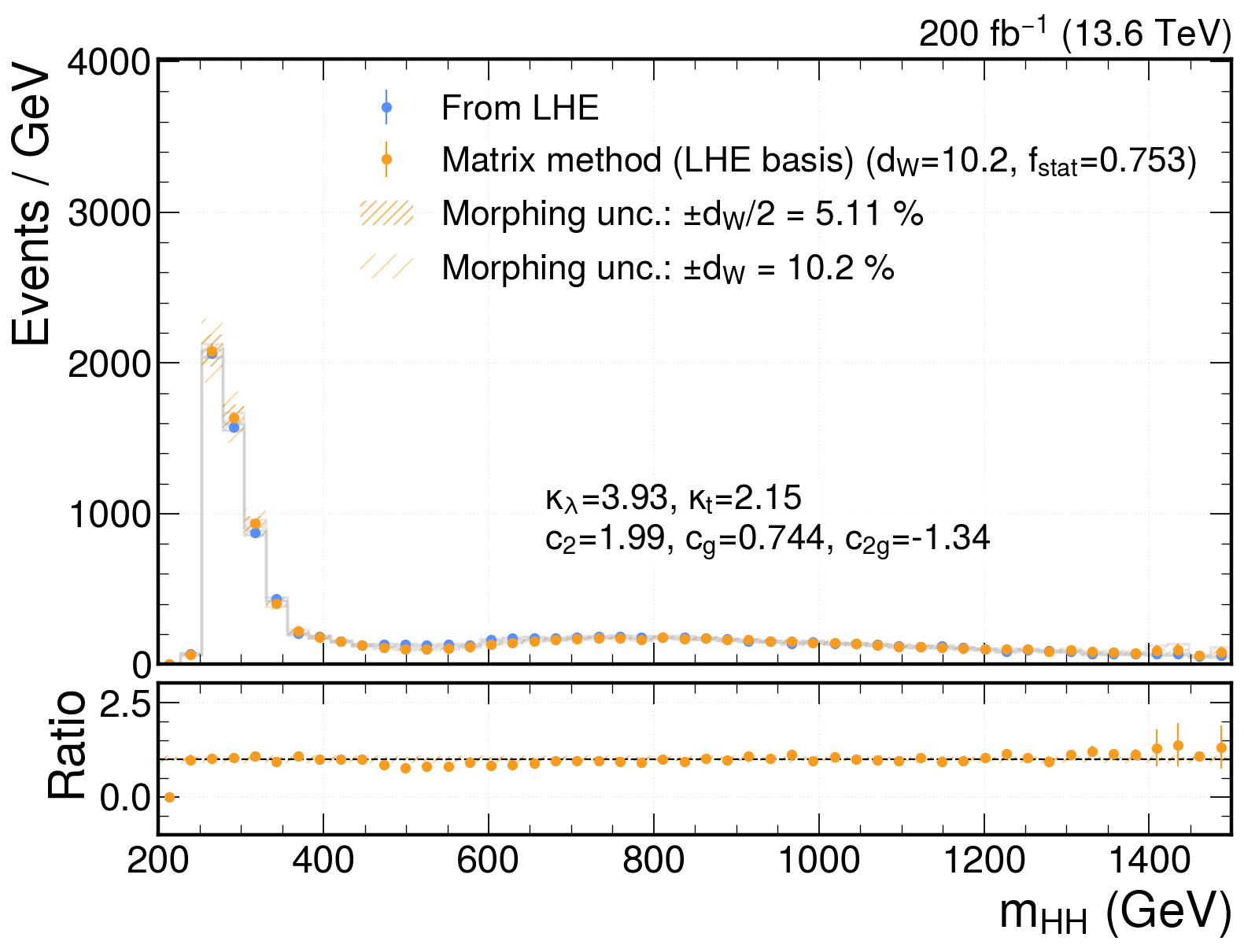}
    \caption{Comparison of \mHH shapes as modeled by LHE events and as modeled via the MM as examples for different Wasserstein distances for low values from around 2 to around 10. The hatched bands show the bin-by-bin uncertainty suggested in Sec.~\ref{sec:uncertainties}, spanning $d_W(H_{t},H_{m})/2$ to $d_W(H_{t},H_{m})$~\% of the MM bin content (dense and sparse hatching respectively). They are independent of the statistical uncertainty of the MM shape, which is shown as the filled band and the error bars on the points.}
    \label{fig:heftexamples_low}
\end{figure}

\begin{figure}
    \centering
    \includegraphics[width=0.49\linewidth]{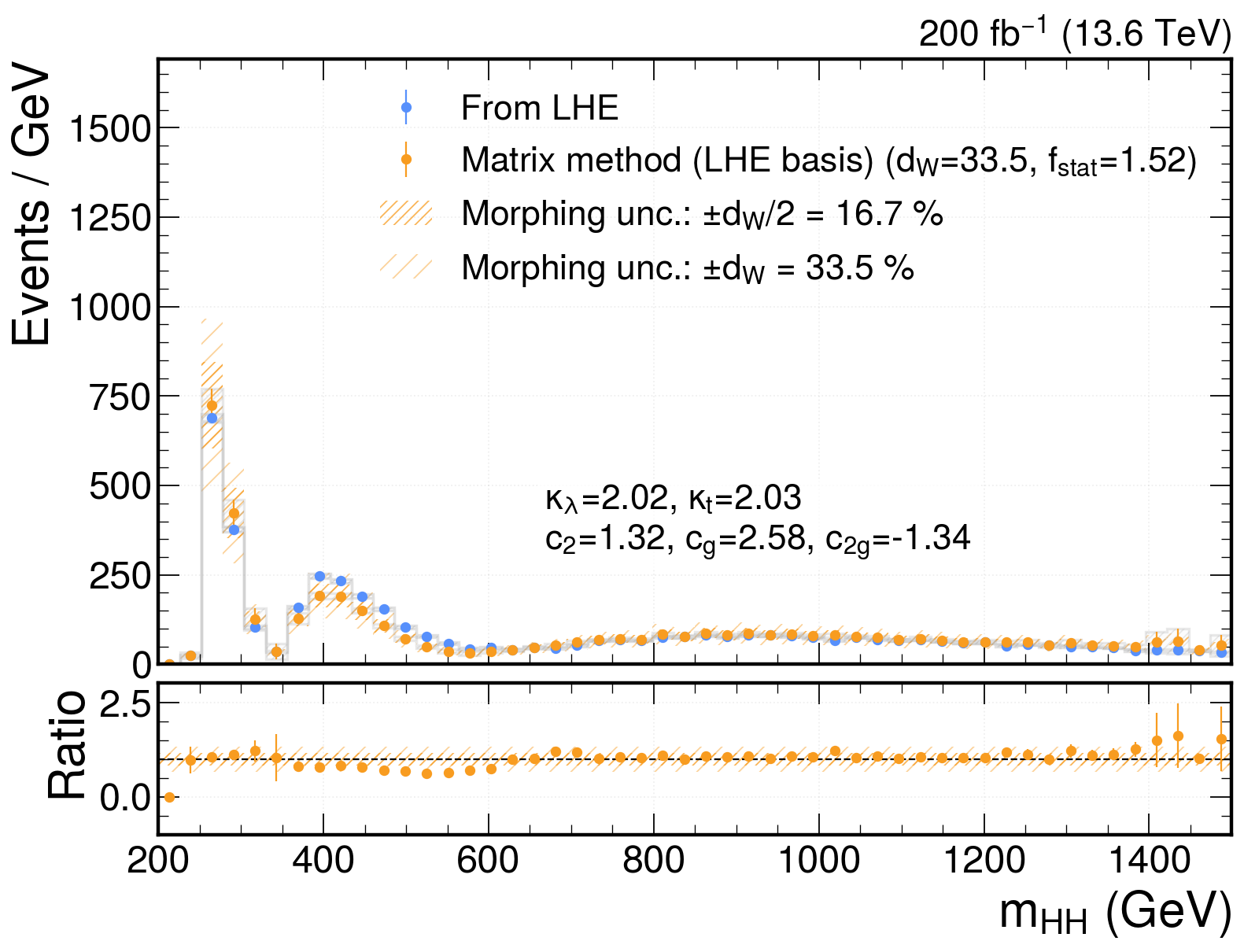}
    \includegraphics[width=0.49\linewidth]{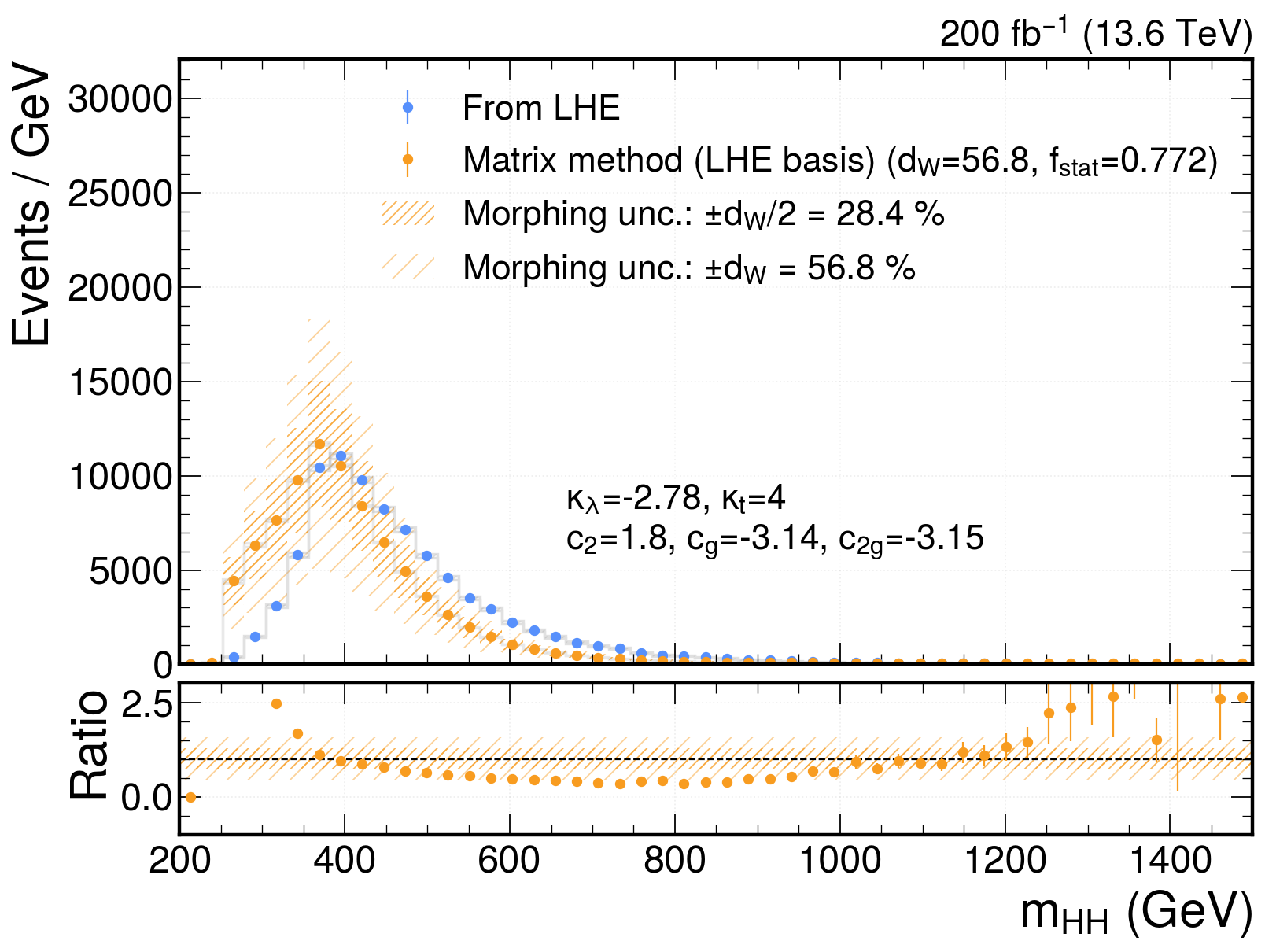}
    \caption{Comparison of \mHH shapes modeled by LHE events and as modeled via the MM as examples for different Wasserstein distances for high values from around 30 to around 60. The hatched bands show the bin-by-bin uncertainty suggested in Sec.~\ref{sec:uncertainties}, spanning $d_W(H_{t},H_{m})/2$ to $d_W(H_{t},H_{m})$~\% of the MM bin content (dense and sparse hatching respectively). They are independent of the statistical uncertainty of the MM shape, which is shown as the filled band and the error bars on the points.}
    \label{fig:heftexamples_high}
\end{figure}

To illustrate the resulting \mHH distributions, Figures~\ref{fig:heftexamples_low} and~\ref{fig:heftexamples_high} present several example scenarios spanning the different performance regimes observed in Figure~\ref{fig:lhe_performance2D}.
Figure~\ref{fig:heftexamples_low} shows that the LHE \mHH shapes are accurately reproduced for $d_W(H_{t},H_{m})$ values ranging from approximately $2$ (left) to $10$ (right).
This range contains the vast majority of the evaluated points.
At larger values of $d_W(H_{t},H_{m})$, as shown in Figure~\ref{fig:heftexamples_high}, deviations between the modeled and LHE shapes become increasingly visible.
For Wasserstein distances up to approximately $30$ (left), these deviations remain covered by the proposed systematic uncertainty.
Only for extreme cases, with $d_W(H_{t},H_{m})$ around $60$ (right), is a disagreement observed that is not fully covered by the proposed uncertainty.
Such cases are rare and correspond to highly non-linear regions of the parameter space that are particularly challenging to model and are not typically encountered within the scan regions considered in experimental analyses.

\clearpage
\subsection{Performance in a realistic analysis}
\label{sec:realisticval}

A recent CMS \HH analysis targeting the $4\PQb$ final state~\cite{CMS:2026znu} in both the resolved and boosted regime released event trees with generator level information for four different values of \klambda, $\klambda=0,\,1,\,2.45$ and $5$ in HEPdata~\cite{hepdata.171917}.
These event level trees are used to validate the matrix method and the basis found in a realistic analysis scenario.
That is especially important as the analysis selection is complex and the signal region is defined in a multi-dimensional space, which can lead to instabilities in the modeling of the signal acceptance and efficiency across the coupling space.
In particular for the fully boosted regime, where the phase space is reduced and the selection is more restrictive, the modeling of the signal acceptance and efficiency can be challenging, especially for extreme values of the couplings. \\

\begin{figure}
    \centering
    \includegraphics[width=0.49\linewidth]{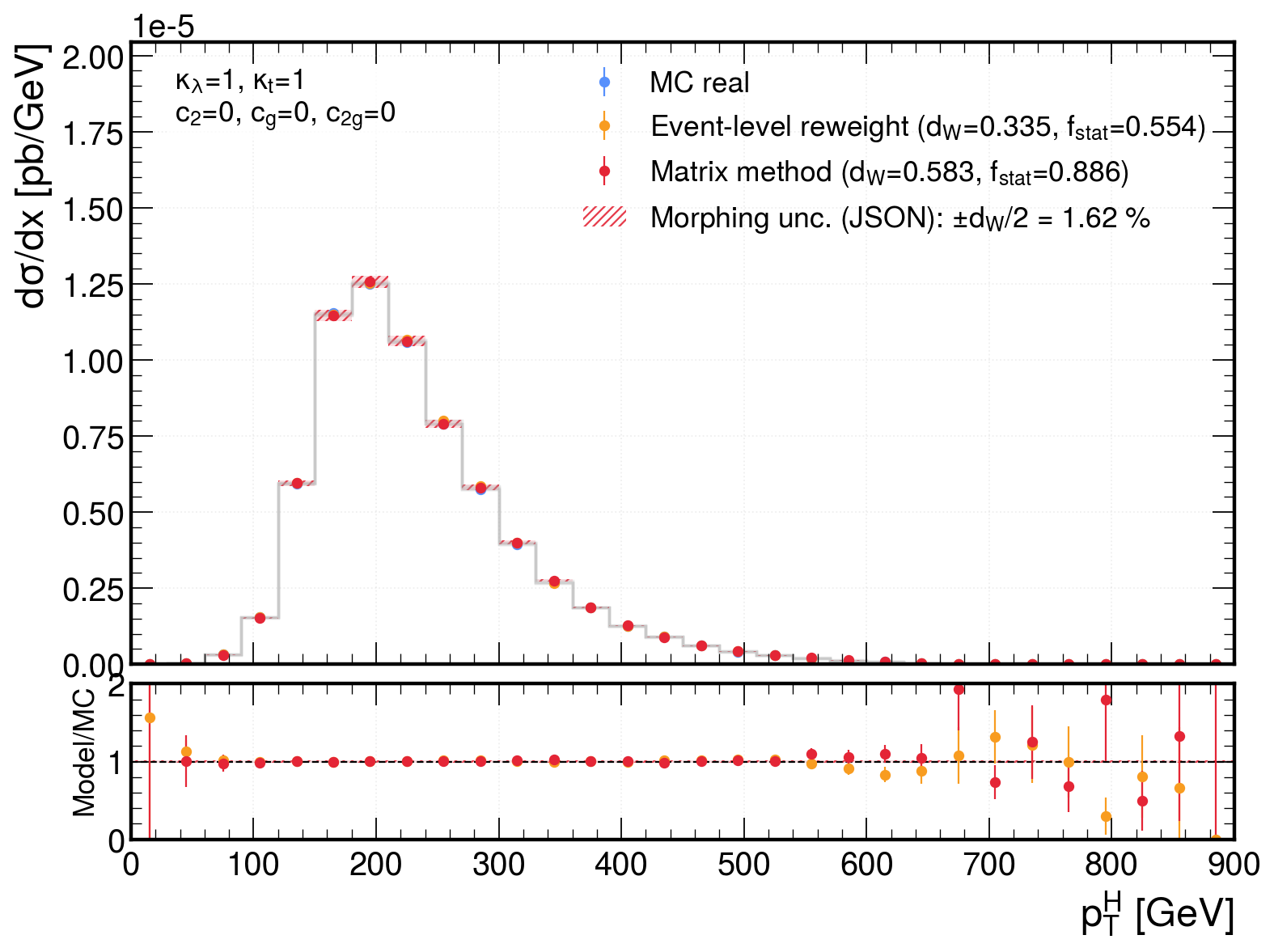}
    \includegraphics[width=0.49\linewidth]{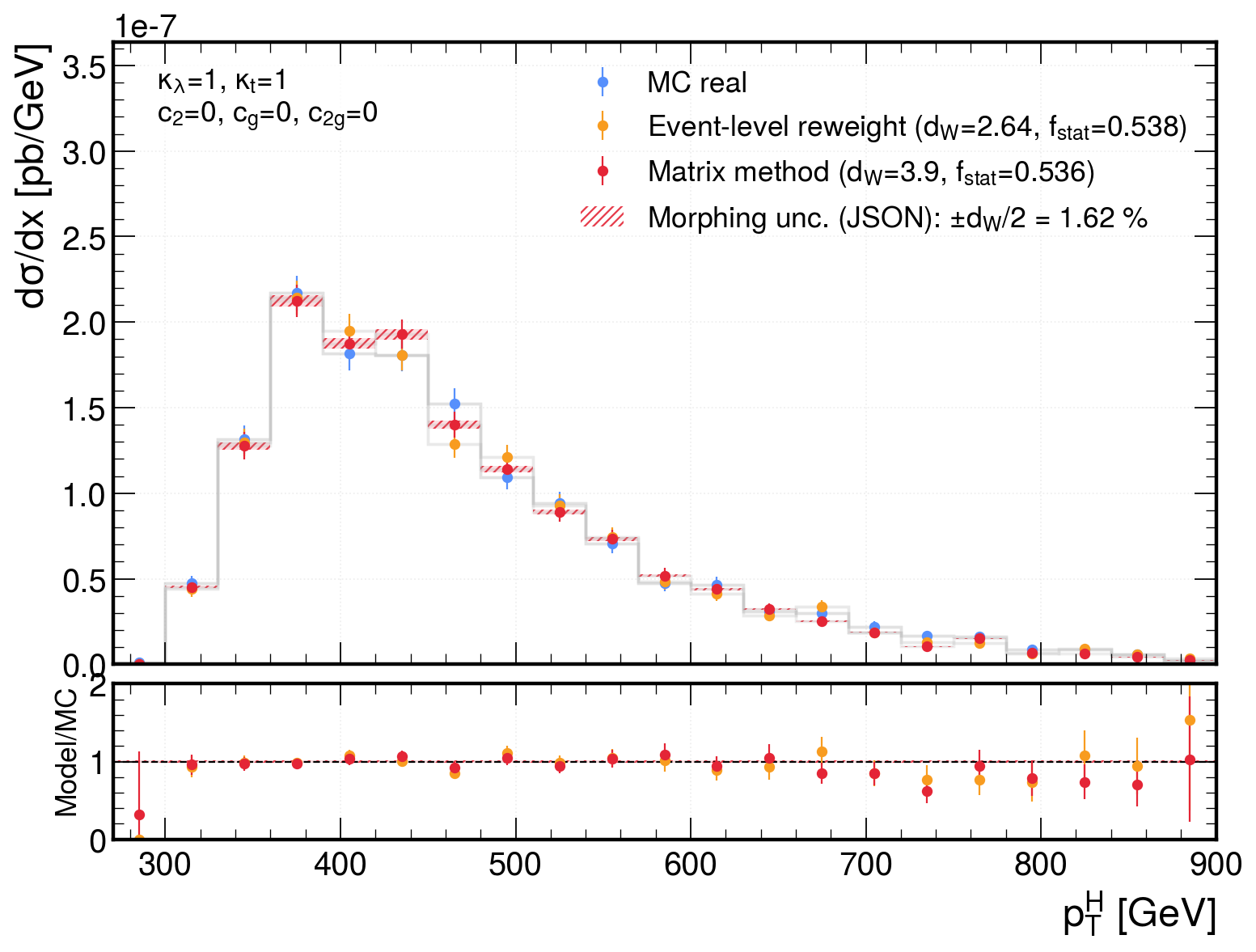}
    \includegraphics[width=0.49\linewidth]{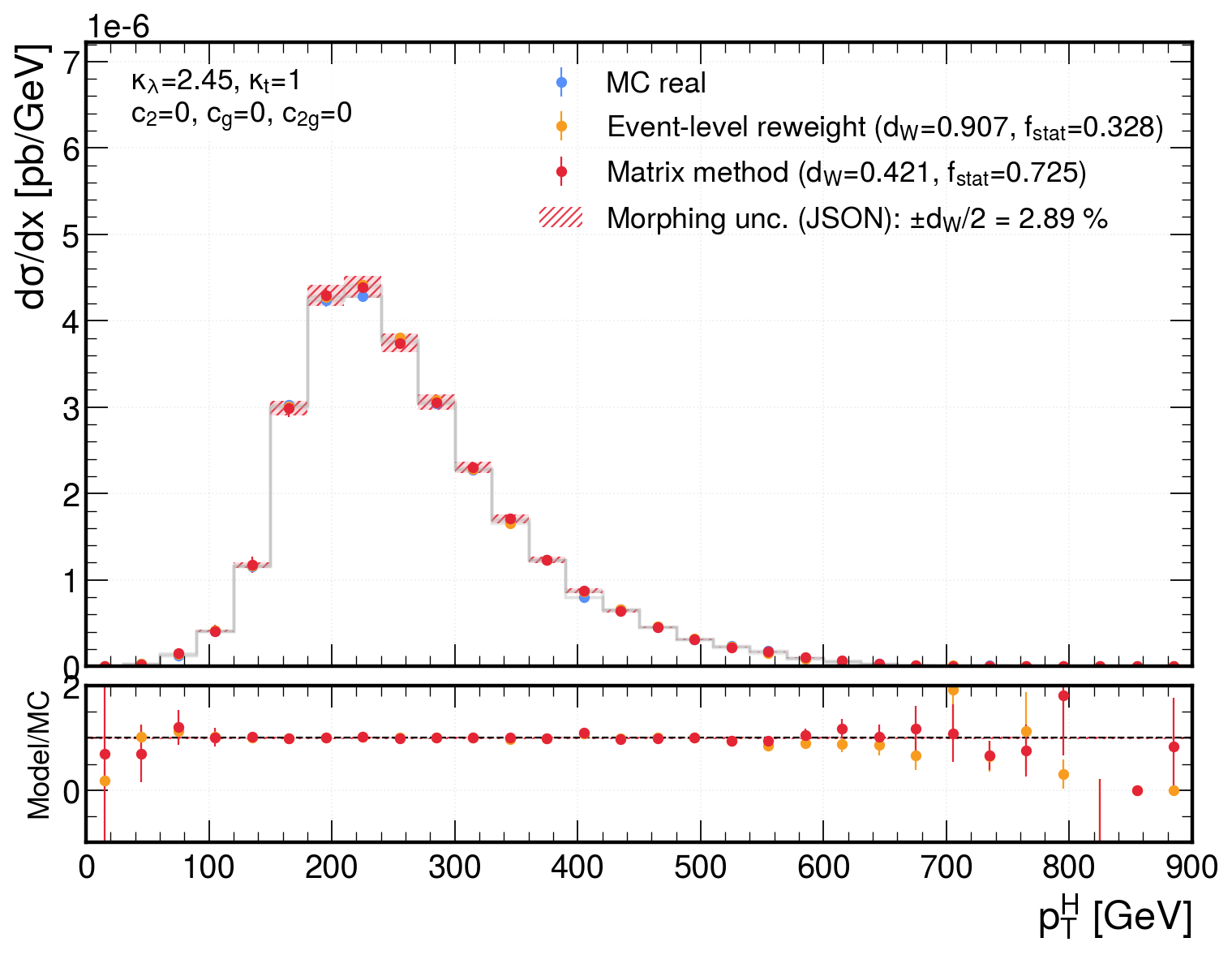}
    \includegraphics[width=0.49\linewidth]{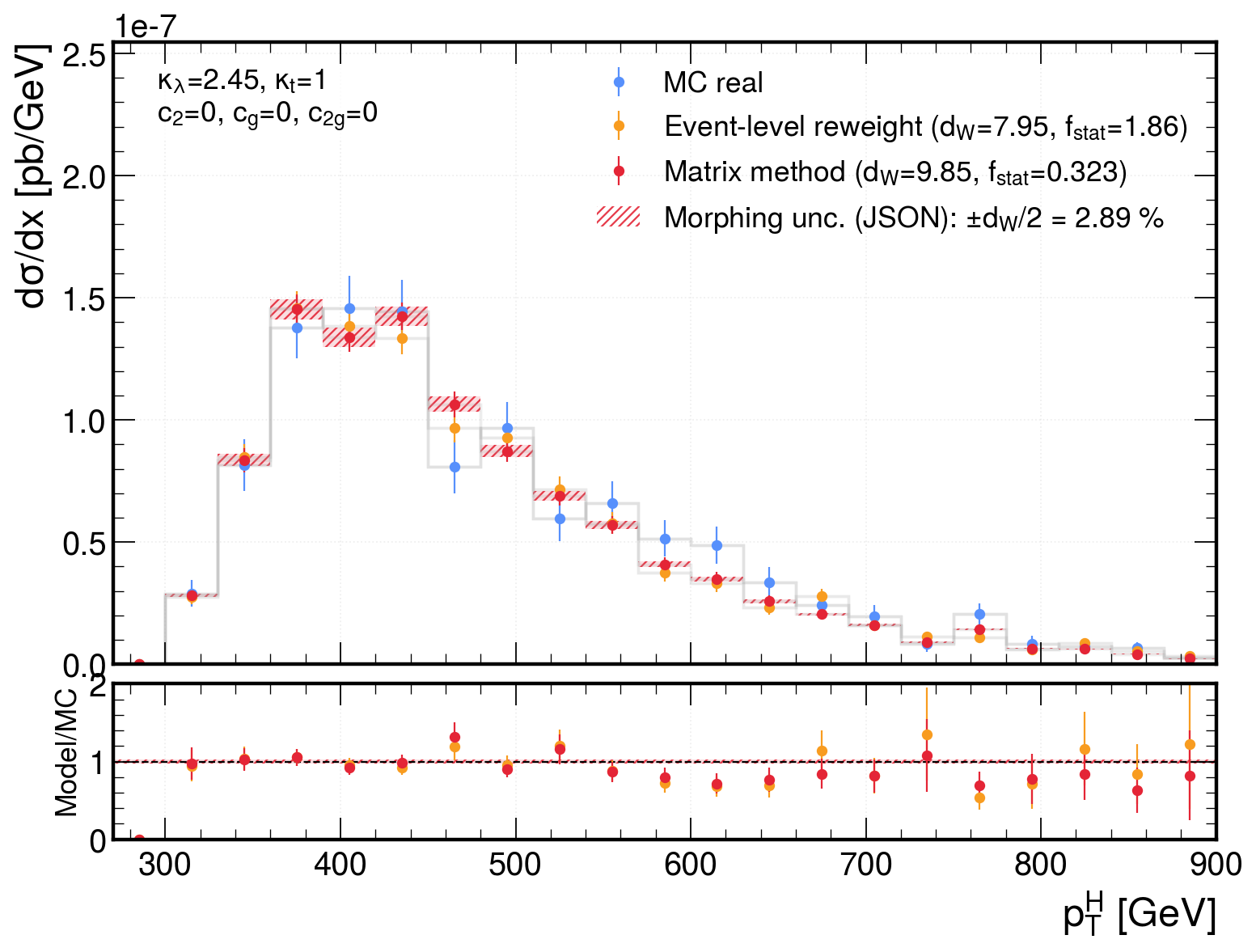}
    \includegraphics[width=0.49\linewidth]{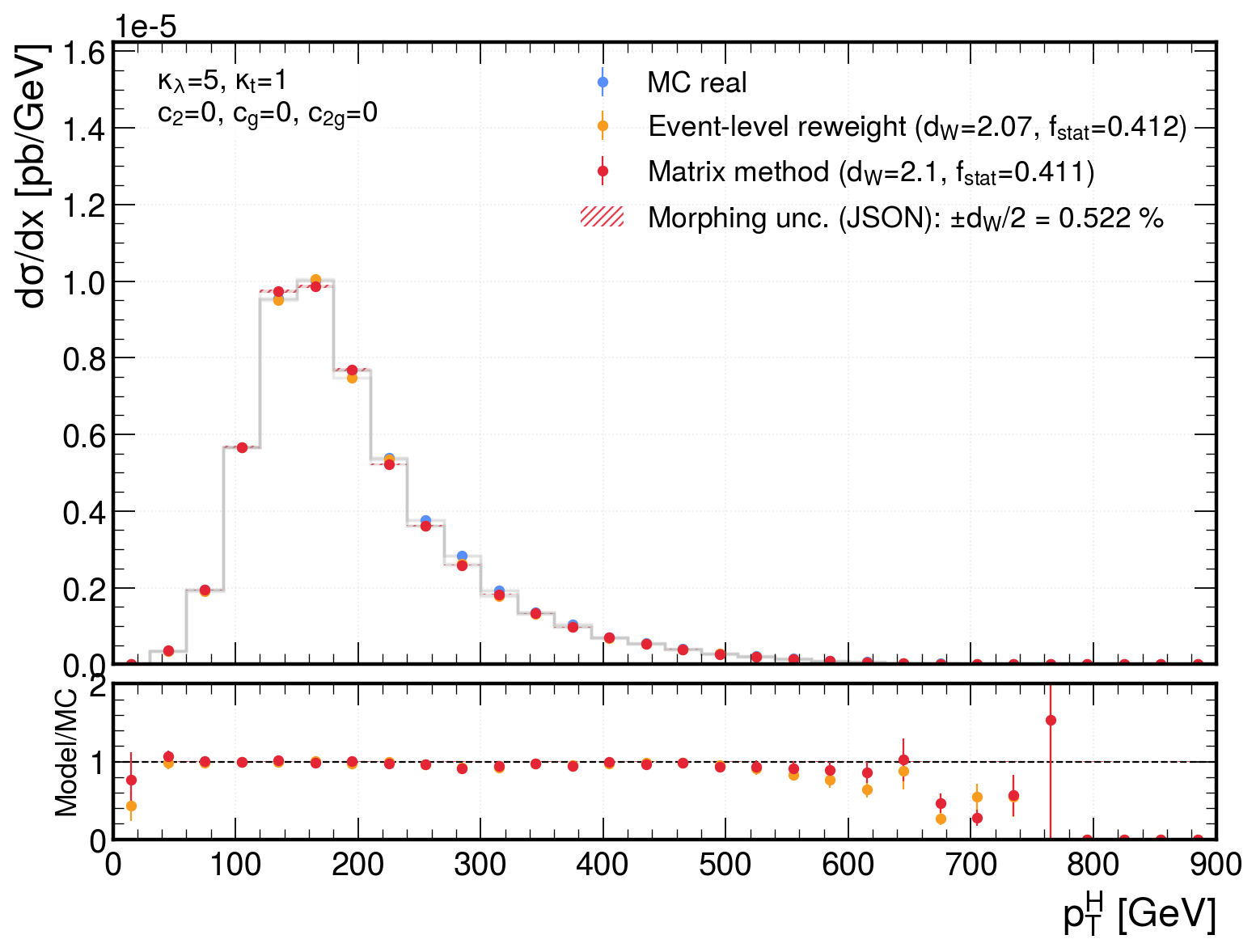}
    \includegraphics[width=0.49\linewidth]{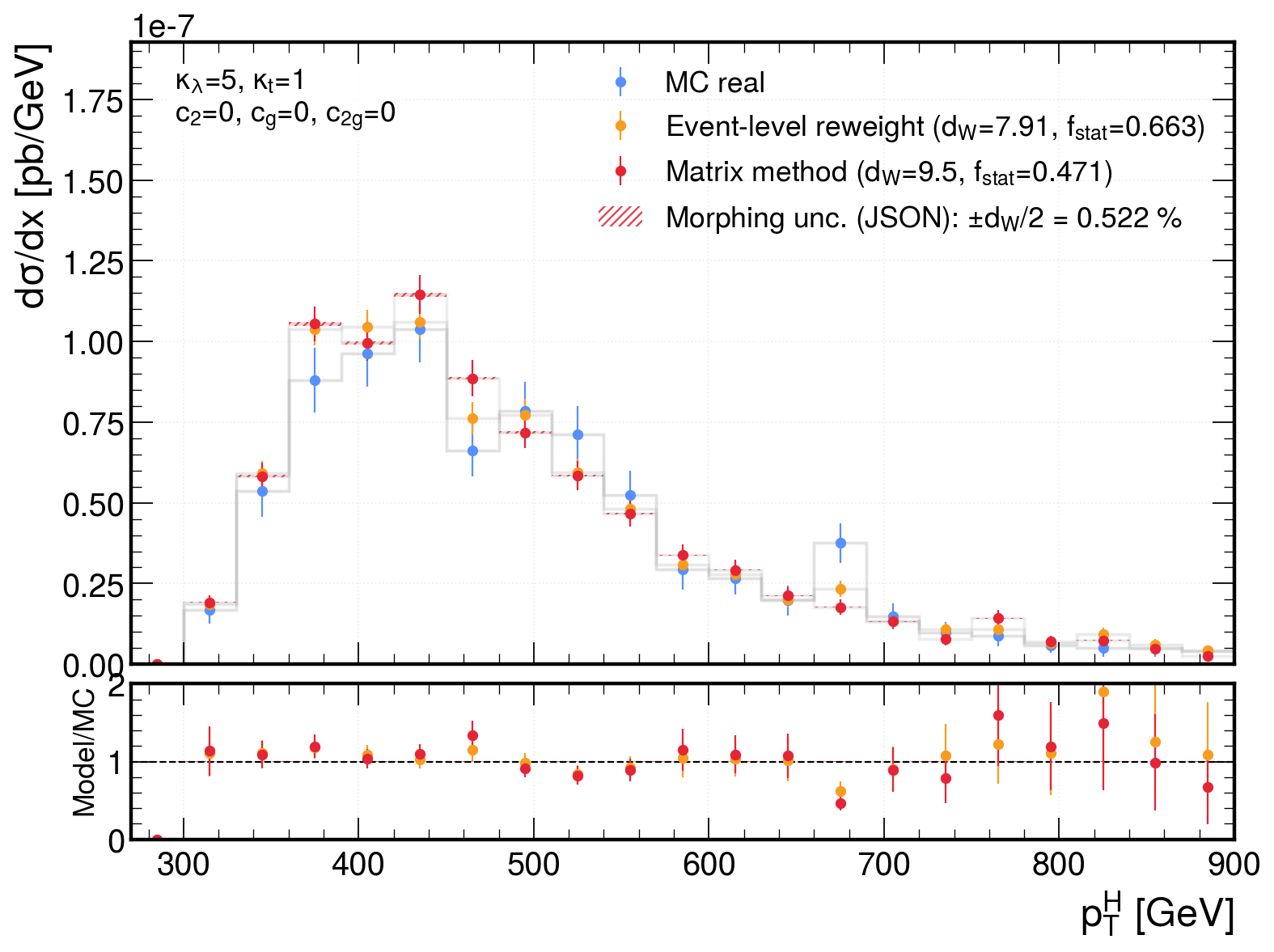}
    \caption{Distributions of the transverse momentum of the Higgs boson $\pt^{\PH}$ for the $\HH\to\HHbbbb$ final state in the resolved regime (left) and the boosted regime (right), comparing the generator-level events (blue), ELR (orange), and the matrix method (red) for the three \klambda points considered: $\klambda=1$ (top), $\klambda=2.45$ (middle), and $\klambda=5$ (bottom). The legend quotes, per point, the Wasserstein distance $d_W(H_t,H_m)$ and the relative statistical uncertainty term $f_\text{stat}(H_t,H_m)$ of Sec.~\ref{sec:optimization} with respect to the simulation.
    }
    \label{fig:ptHH_4b_performance}
\end{figure}

To perform this validation and obtain the 23 signal templates as input to the matrix method, the multi-reference method for ELR as described in~\cite{ELR_R5} is used. 
Figure~\ref{fig:ptHH_4b_performance} shows the comparison the distributions of the transverse momentum of the Higgs boson $\pt^{\PH}$, as obtained from the generator-level events, ELR and the matrix method for three of the the four points considered by CMS in Ref.~\cite{CMS:2026znu}.
The SM, and the $\klambda=\,2.45$ and $5$ points are shown (the $\klambda=0$ point is omitted as it is kinematically very similar to the SM case). \\

In the resolved regime, shown in the left column of Fig.~\ref{fig:ptHH_4b_performance}, the agreement between the three methods is very good over the whole spectrum: the Wasserstein distance between the matrix method and the simulation is $d_W=0.58$, $0.42$ and $2.1$ for $\klambda=1$, $2.45$ and $5$ respectively, and the only visible deviations sit in the tail above about $600\GeV$, where the event counts are low.
As expected, the fully boosted regime, shown in the right column of Fig.~\ref{fig:ptHH_4b_performance}, is more challenging to model, as the more restrictive selection reduces the available phase space -- only $\pt^{\PH}\gtrsim300\GeV$ is accepted -- resulting in lower statistics and larger statistical uncertainties.
There the distances grow to $d_W=3.9$, $9.9$ and $9.5$ for the same three points, and the deviations are no longer confined to the tail: both BSM points undershoot the simulation between $500$ and $700\GeV$, by an amount comparable to the statistical uncertainty of the individual bins.
Unlike the \mHH spectrum, the transverse momentum of the individual Higgs boson does not single out the $\klambda=5$ point: its threshold-like \mHH shape translates into a \pt spectrum that the boosted selection treats much like the $\klambda=2.45$ one, and the two are modeled with comparable accuracy. \\

The coupling dependence of the normalization after selection must also be accurately modeled. For this purpose, the matrix method is applied to the selected cross section in each signal region,
\begin{equation}
    \sigma^{r}_\text{sel}(\vec{c}) \;=\; \sigma_{\ggHH}(\vec{c})\cdot (A\times\epsilon)^{r}(\vec{c}),
    \label{eq:sigmasel}
\end{equation}
where $r$ runs over the resolved and boosted signal regions and $\vec{c}$ denotes the coupling point. 

\begin{figure}
    \centering
    \includegraphics[width=0.78\linewidth]{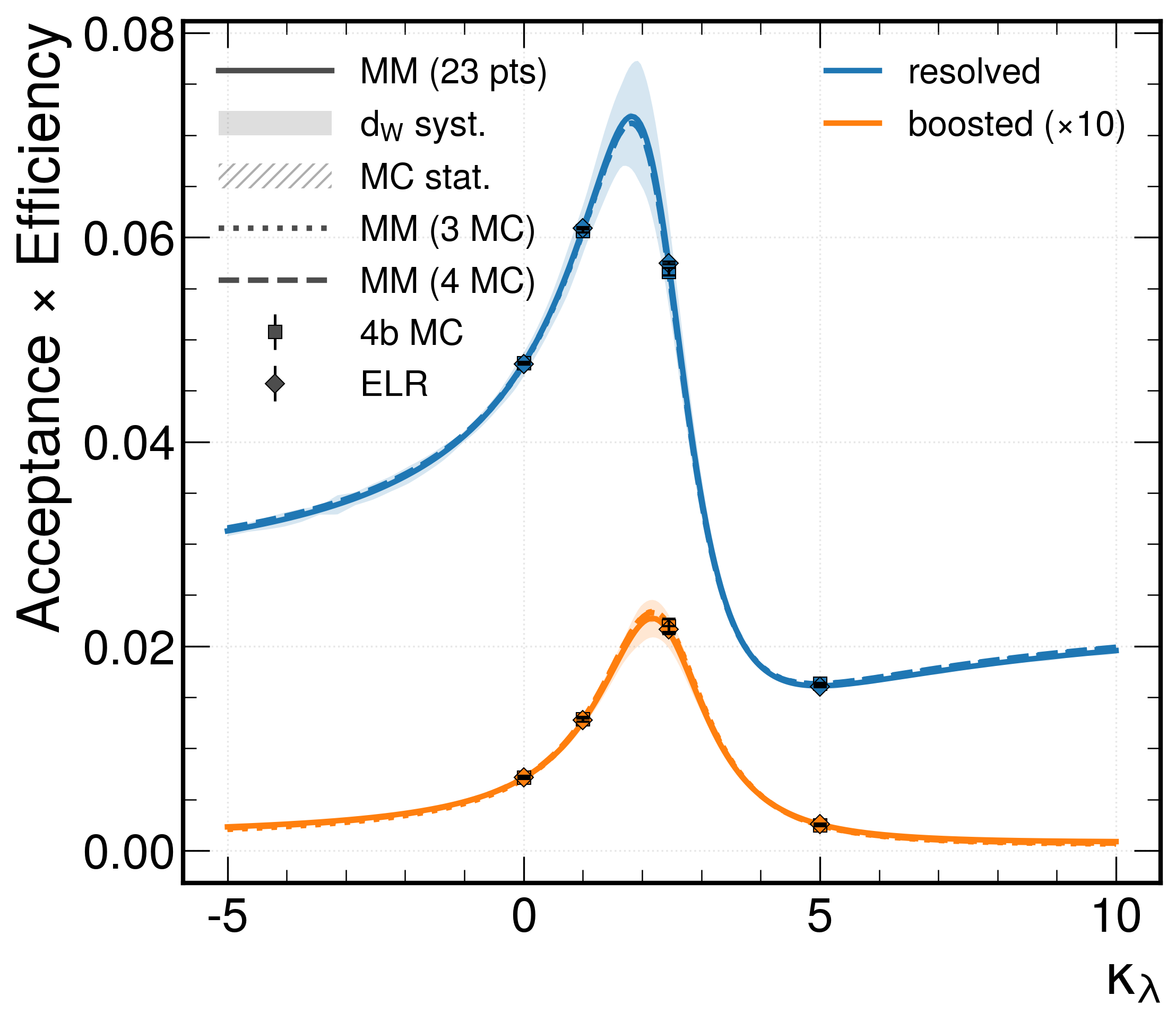}
    \caption{
    \klambda dependence of the acceptance times efficiency, $A\times\epsilon$, for the $\HH\to\HHbbbb$ resolved (blue) and boosted (orange, scaled by a factor of ten) signal regions. The matrix-method prediction obtained using the 23 basis templates of Table~\ref{tab:bestheft} (solid line) is compared with the corresponding values obtained directly from the $\HH\to\HHbbbb$ simulation (square markers), the matrix method constructed from four (dashed line) and three (dotted line) simulated samples, and the ELR prediction (diamond markers). The hatched band represents the MC statistical uncertainty of the basis templates, while the solid band represents the $d_W$ closure systematic uncertainty defined in Sec.~\ref{sec:uncertainties}.      
   }
    \label{fig:klambda_scans_4b}
\end{figure}

Fig.~\ref{fig:klambda_scans_4b} shows the resulting \klambda scans of $A\times\epsilon$ 
obtained using the matrix method and compares them with the corresponding values obtained directly from simulation for the $\HH\rightarrow 4\PQb$ boosted and resolved analysis regimes.
Five predictions are overlaid:
\begin{itemize}
    \item The matrix method applied to the 23 basis templates of Table~\ref{tab:bestheft}, obtained from the four samples with the multi-reference ELR of~\cite{ELR_R5} (solid line);
    \item The four simulated samples themselves, shown with their MC statistical uncertainties (square marker);
    \item The matrix method applied directly to those four simulated samples (dashed line); 
    \item The matrix method applied with only three of the simulated samples, $\klambda=1,\,2.45,\,5$ (dotted line);
    \item The ELR prediction evaluated directly at each \klambda (diamond marker).
\end{itemize}
Two uncertainty bands are drawn on the 23-point matrix-method curve: the hatched band is the propagated MC statistical uncertainty of the basis templates, and the solid band is the closure systematic suggested in Sec.~\ref{sec:uncertainties}. The boosted region is scaled by a factor of ten, for visualization purposes.\\

The 23-point matrix method reproduces the four directly simulated points within $0.2-4.2\%$ in the resolved and $0.6-2.8\%$ in the boosted region, in all cases well inside the assigned $d_W$ systematic, which grows from about $1\%$ at the edges of the scan to $7.4\%$ around the interference area for $\klambda\approx2.45$. \\

\begin{figure}
    \centering
    \includegraphics[width=0.33\linewidth]{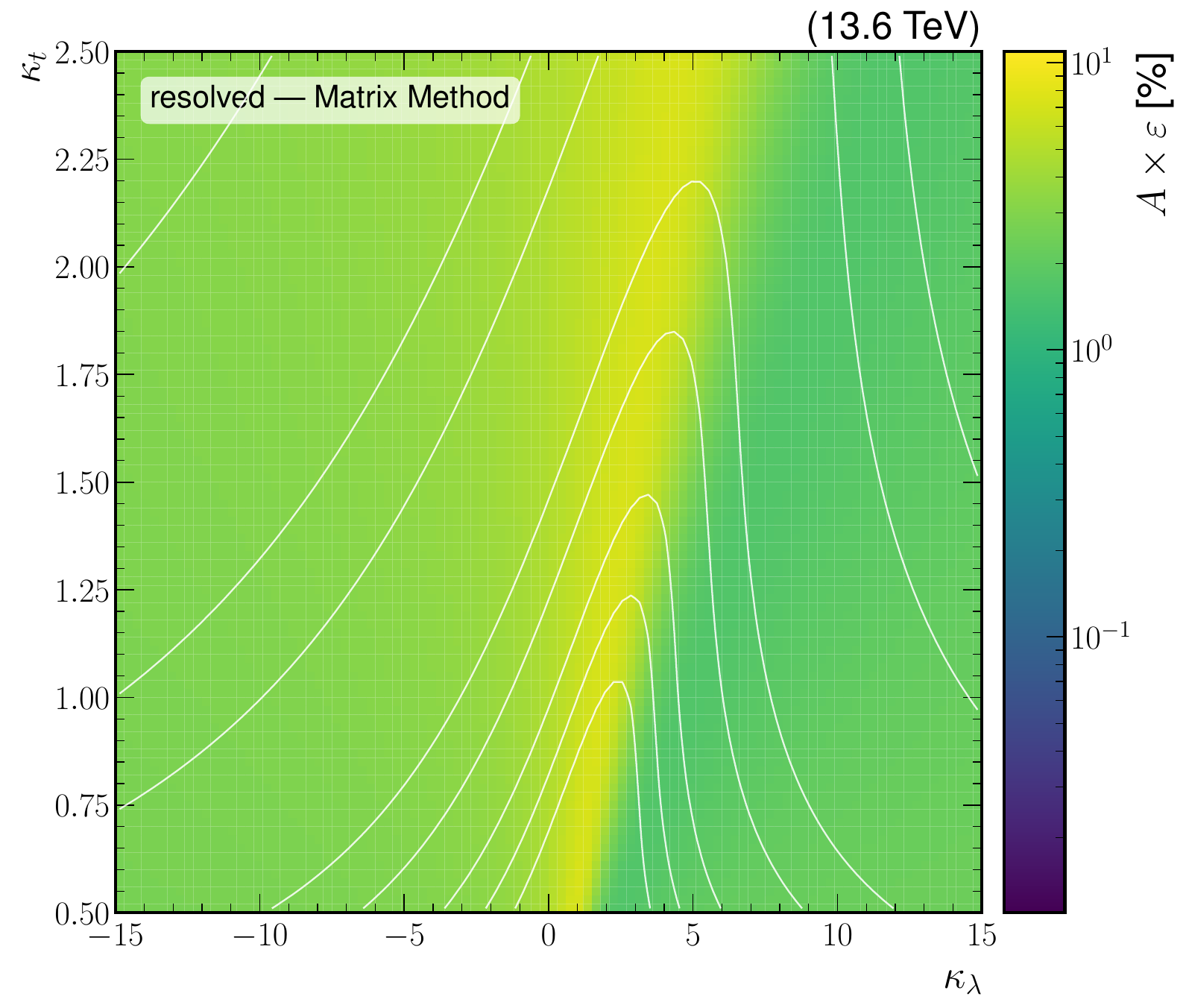}\hfill
    \includegraphics[width=0.33\linewidth]{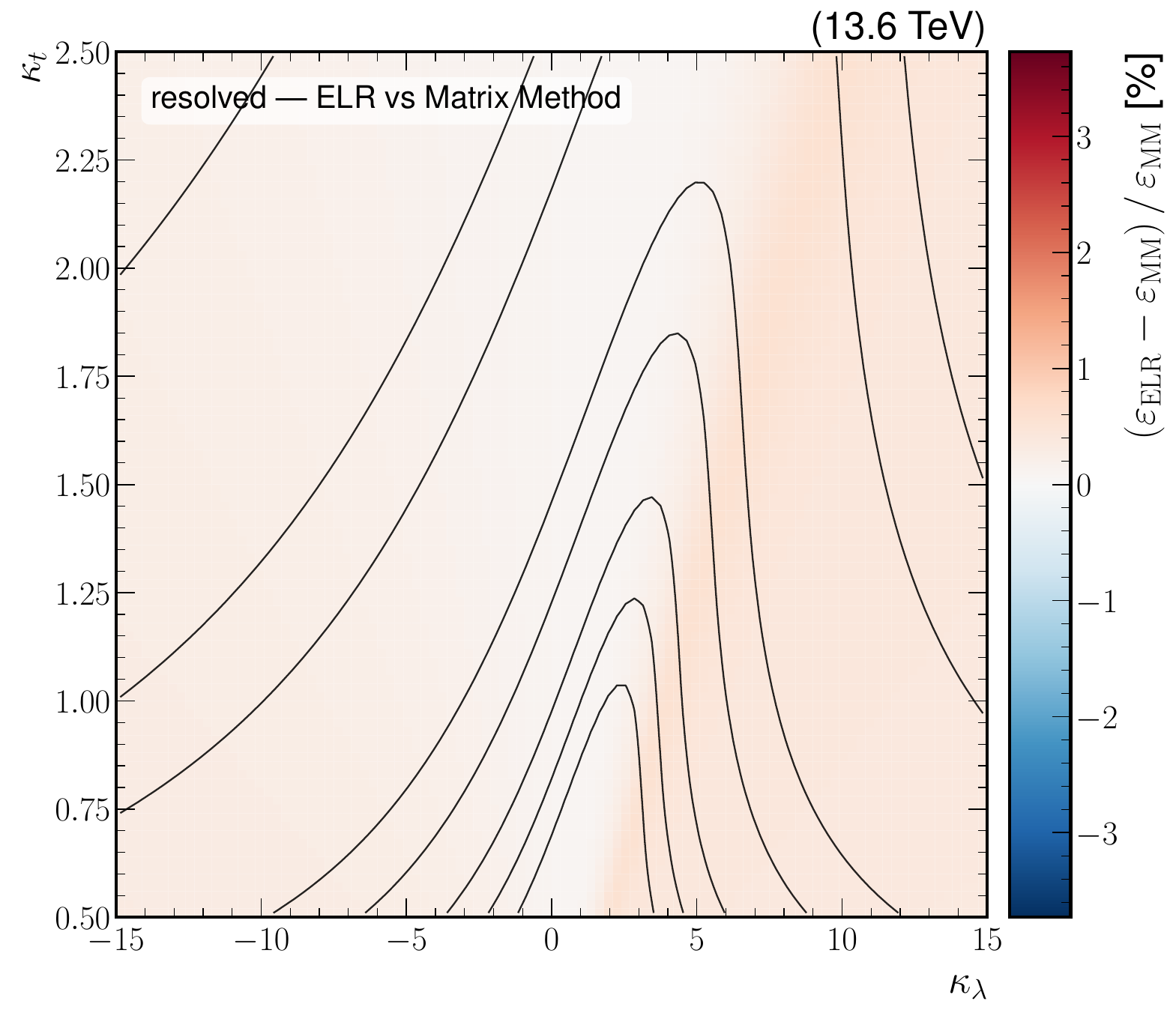}\hfill
    \includegraphics[width=0.33\linewidth]{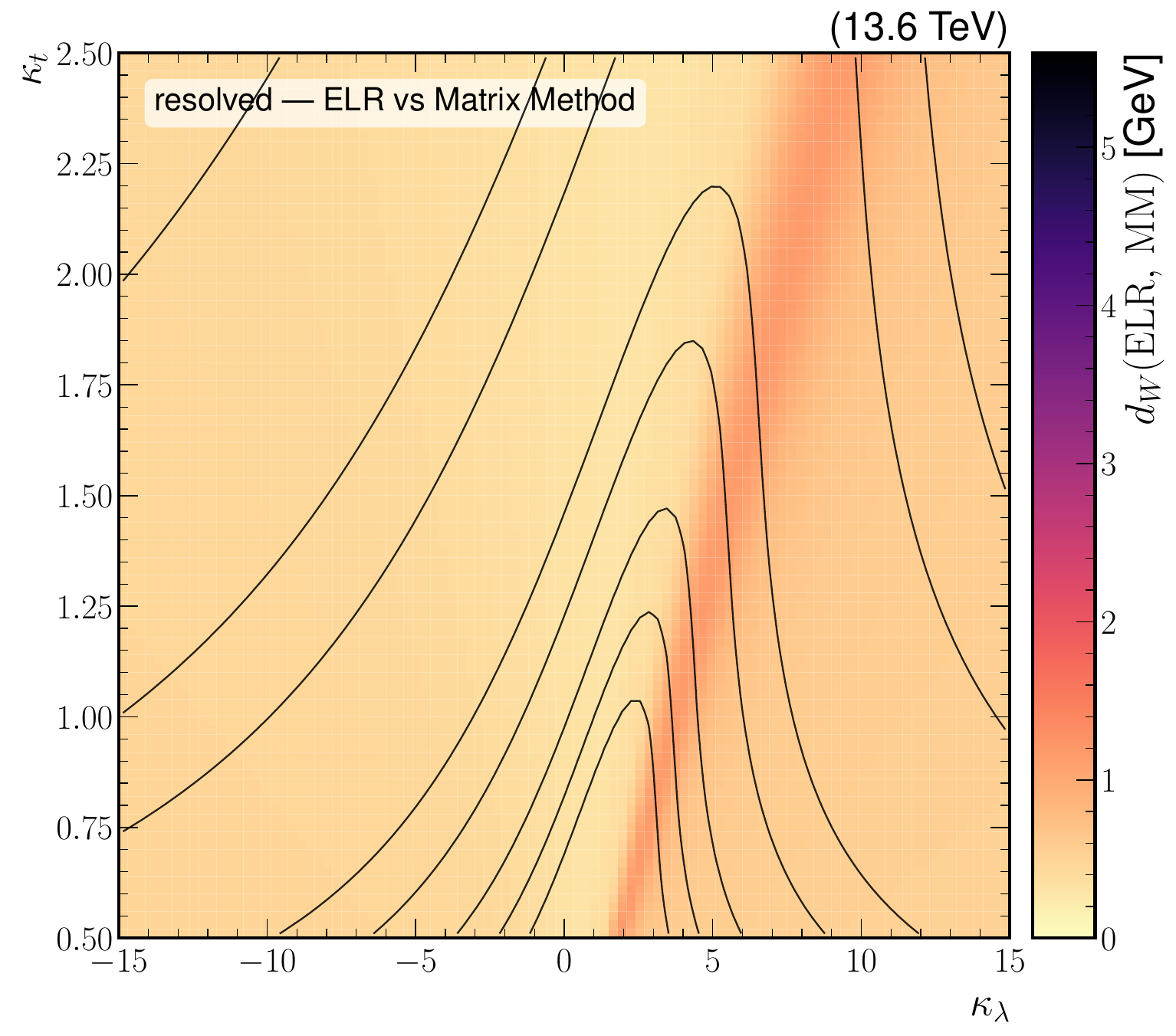}\\[2pt]
    \includegraphics[width=0.33\linewidth]{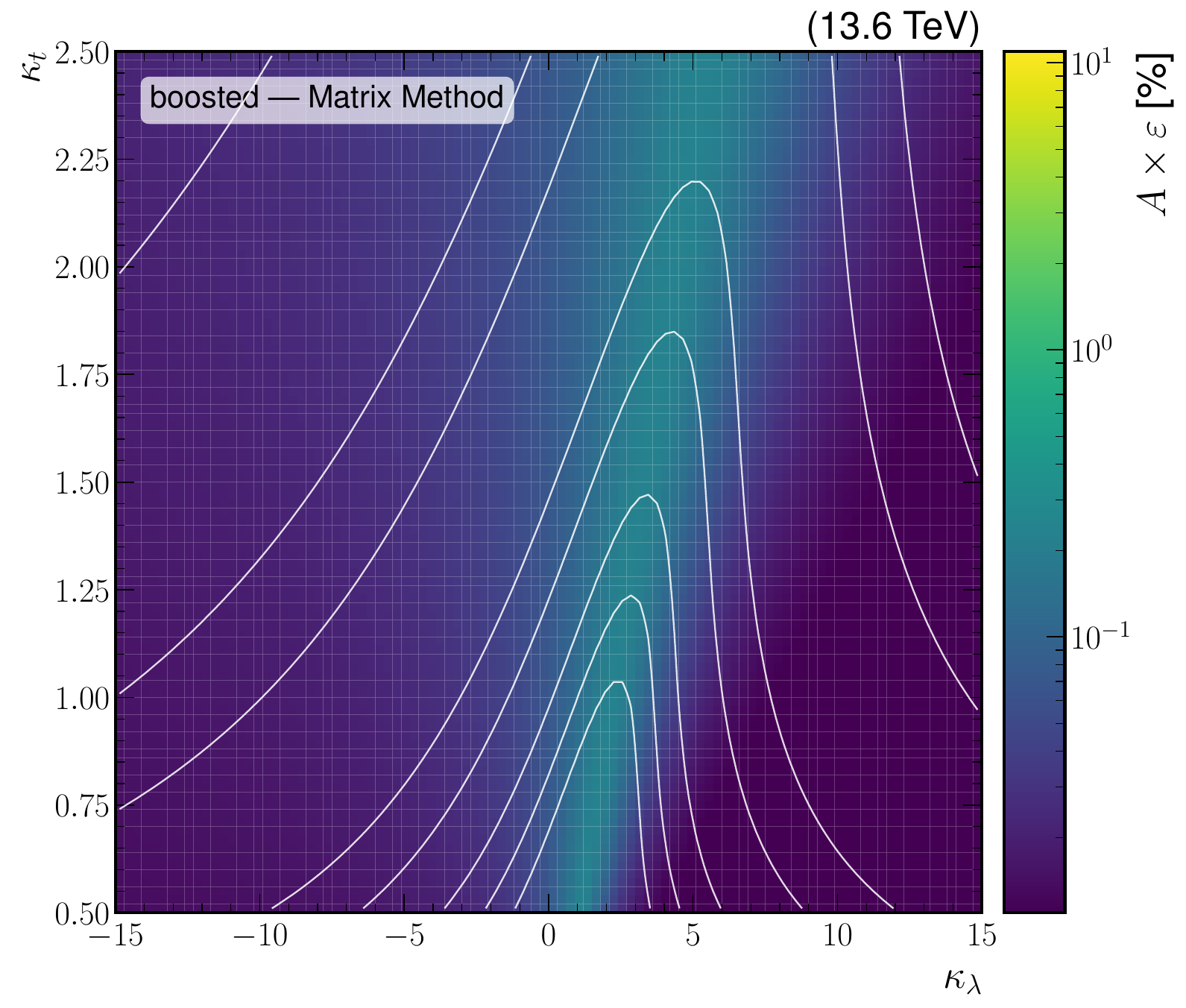}\hfill
    \includegraphics[width=0.33\linewidth]{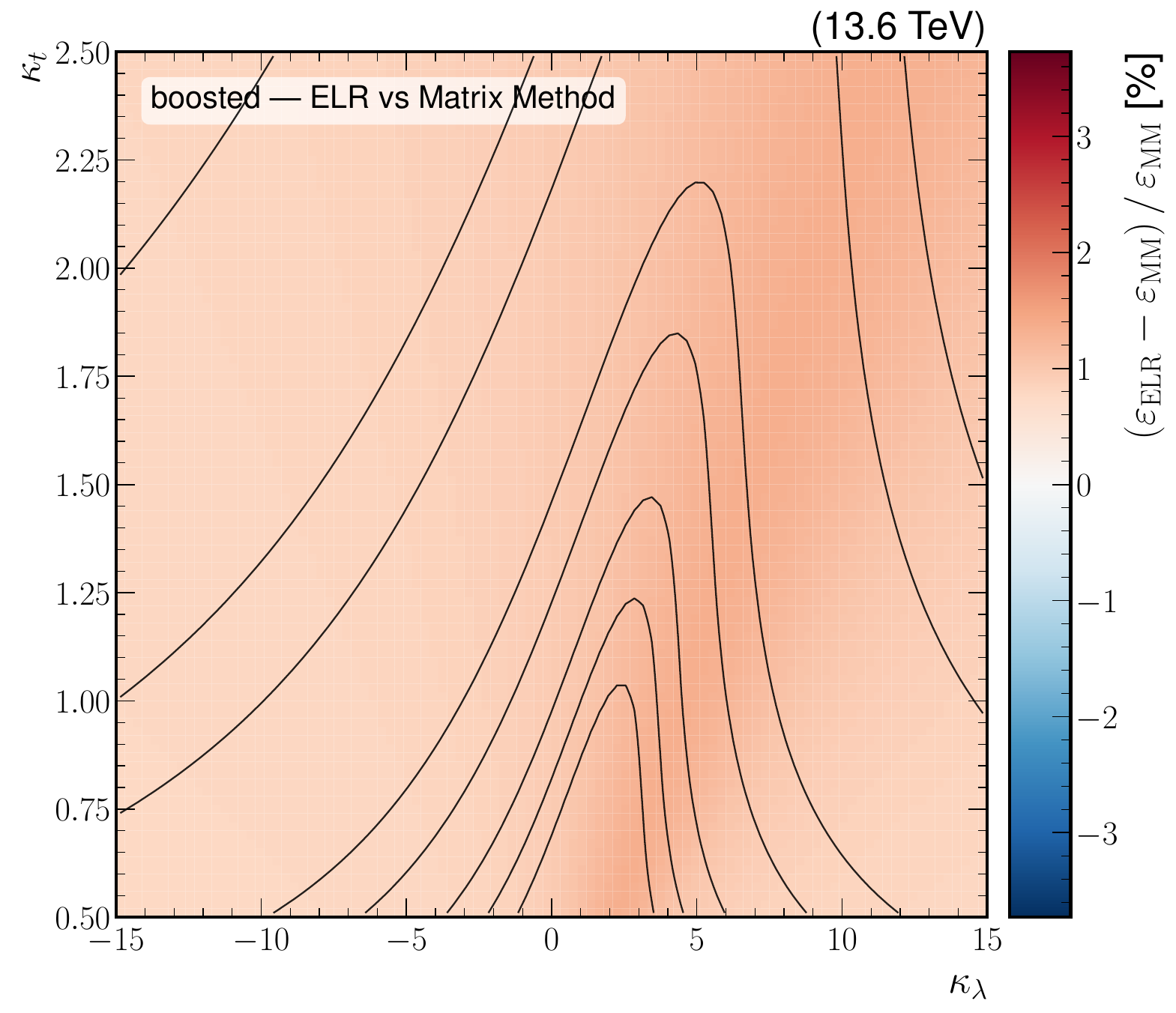}\hfill
    \includegraphics[width=0.33\linewidth]{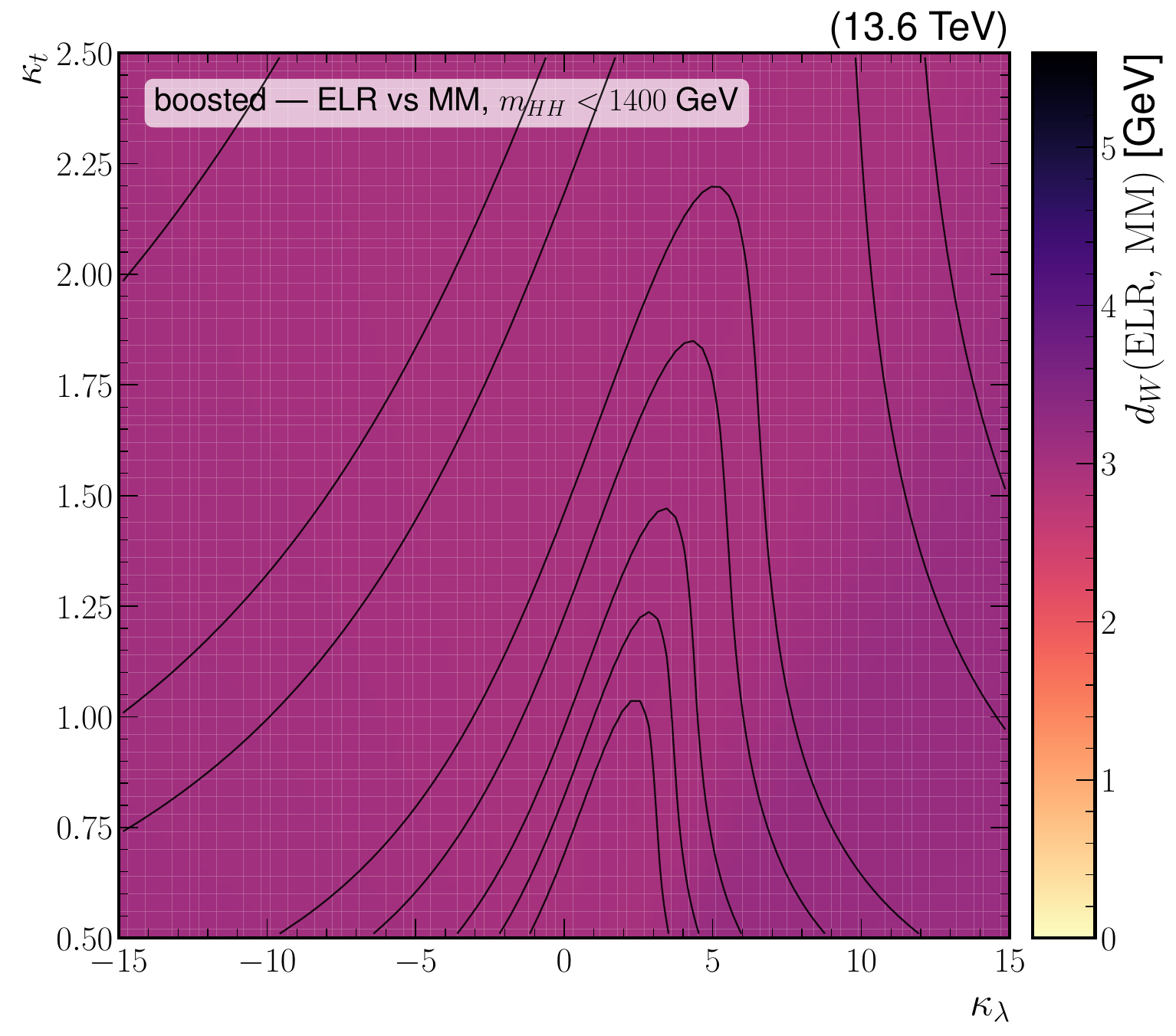}\hfill
    \caption{The \klambda-\ktop plane of the CMS $\HH\to\HHbbbb$ analysis, for the resolved signal region (top row) and the boosted one (bottom row). From left to right: $A\times\epsilon$ as obtained by the matrix method; the relative difference between ELR and the matrix method; and the Wasserstein distance between the two selected \mHH spectra, $d_W(\text{ELR},\text{MM})$. The black (white) curves are isolines of $\sigma_{\ggHH}$. }
    \label{fig:scan2d_kl_kt}
\end{figure}

\begin{figure}
    \centering
    \includegraphics[width=0.33\linewidth]{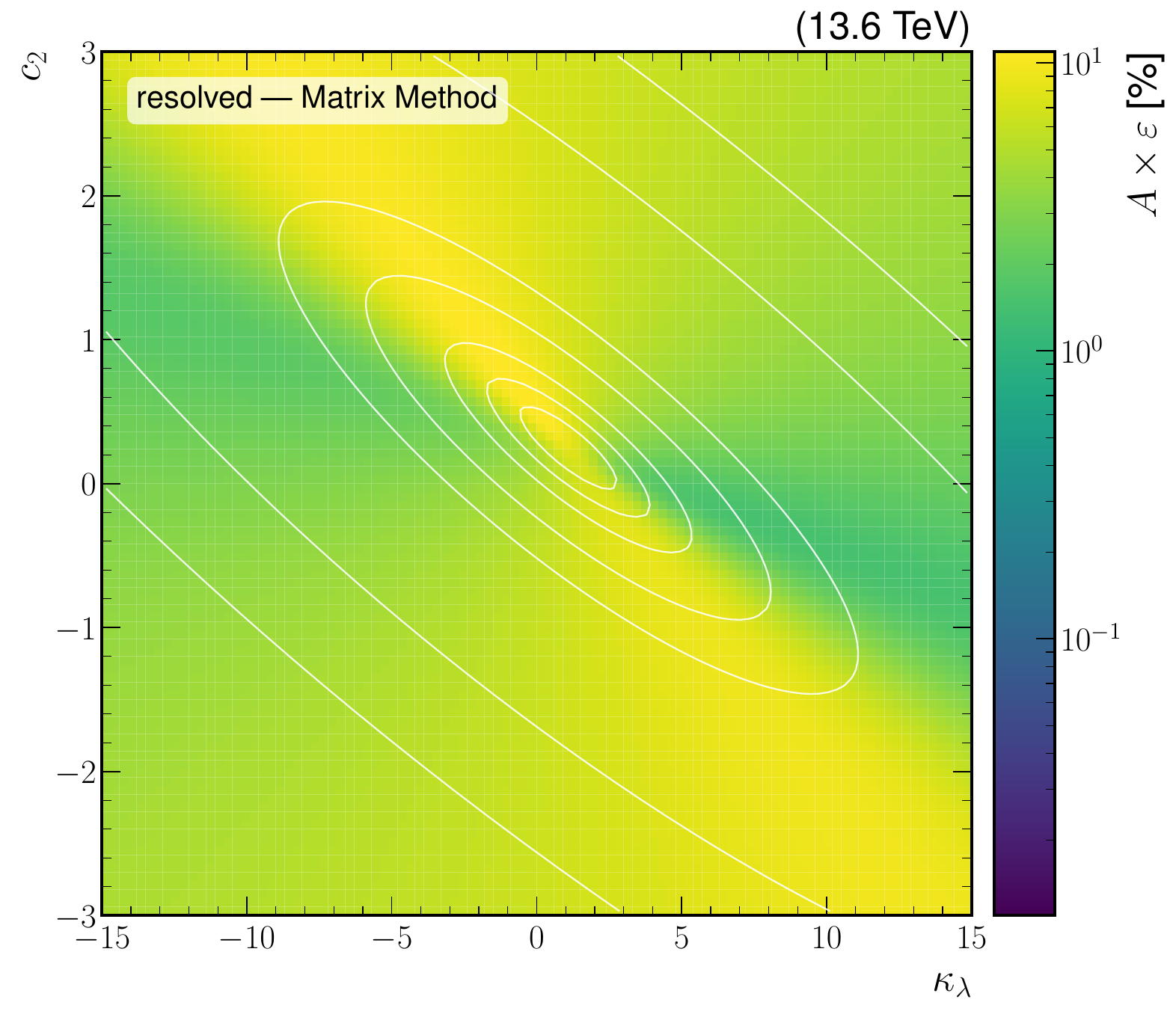}\hfill
    \includegraphics[width=0.33\linewidth]{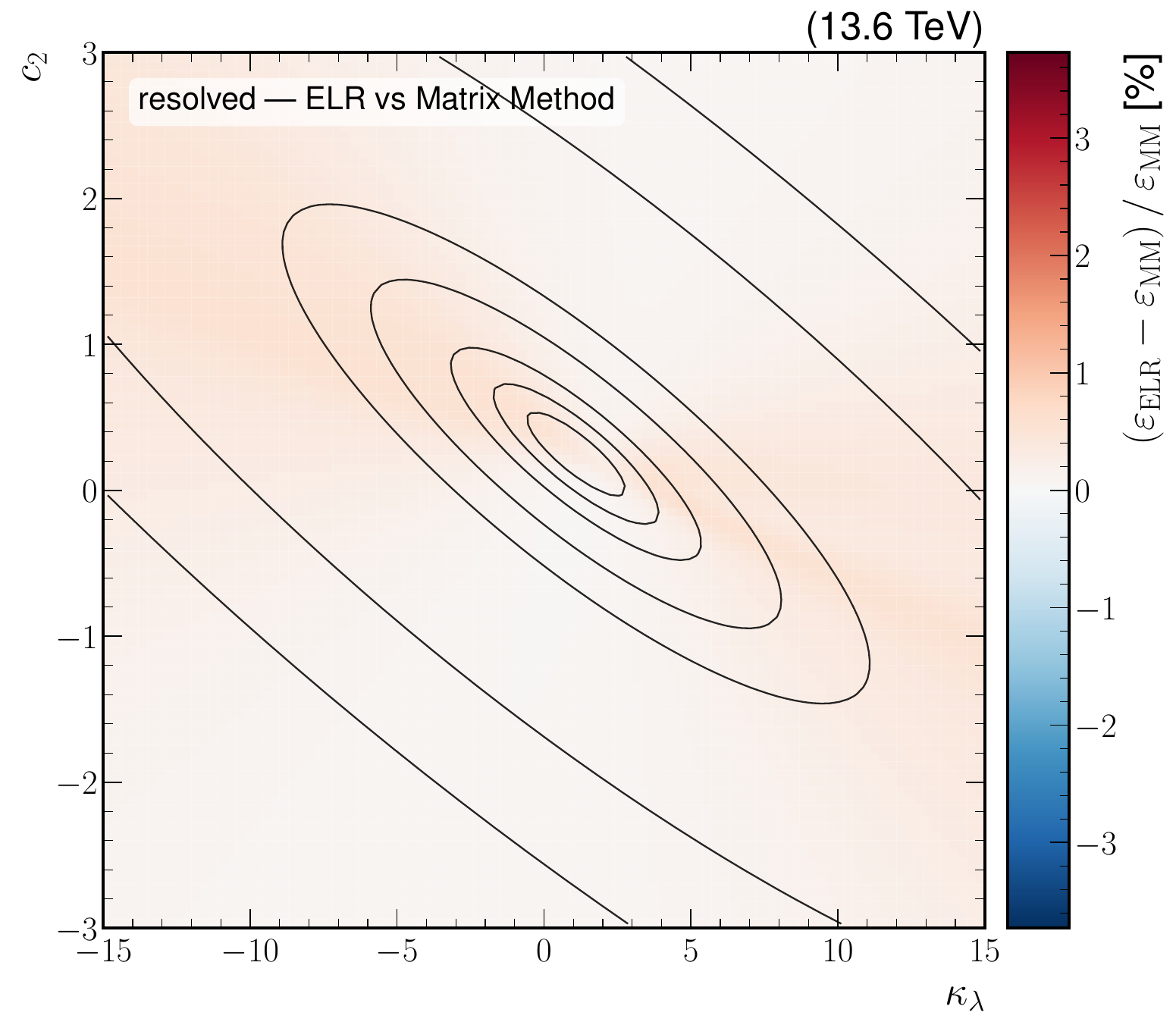}\hfill
    \includegraphics[width=0.33\linewidth]{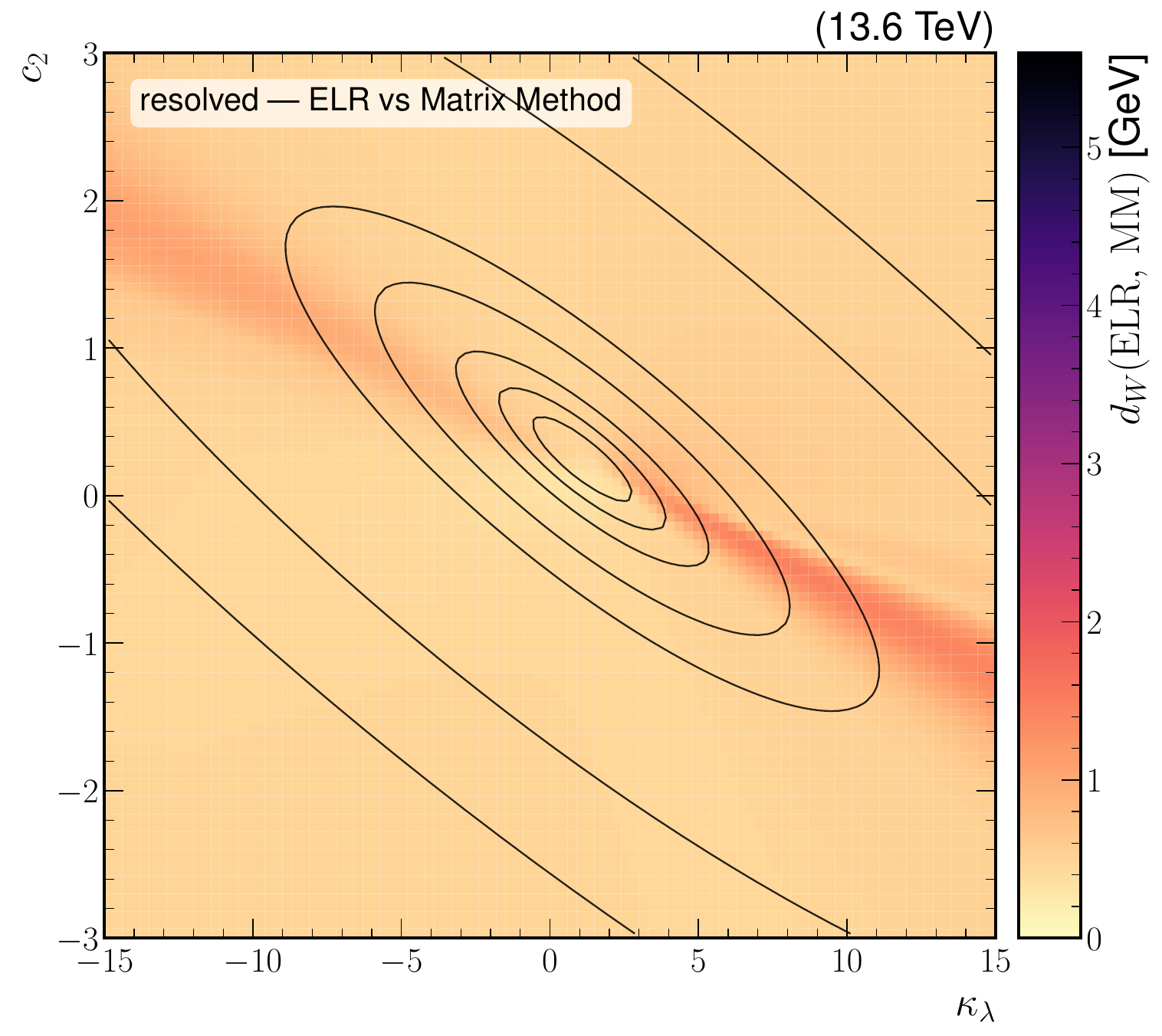}\\[2pt]
    \includegraphics[width=0.33\linewidth]{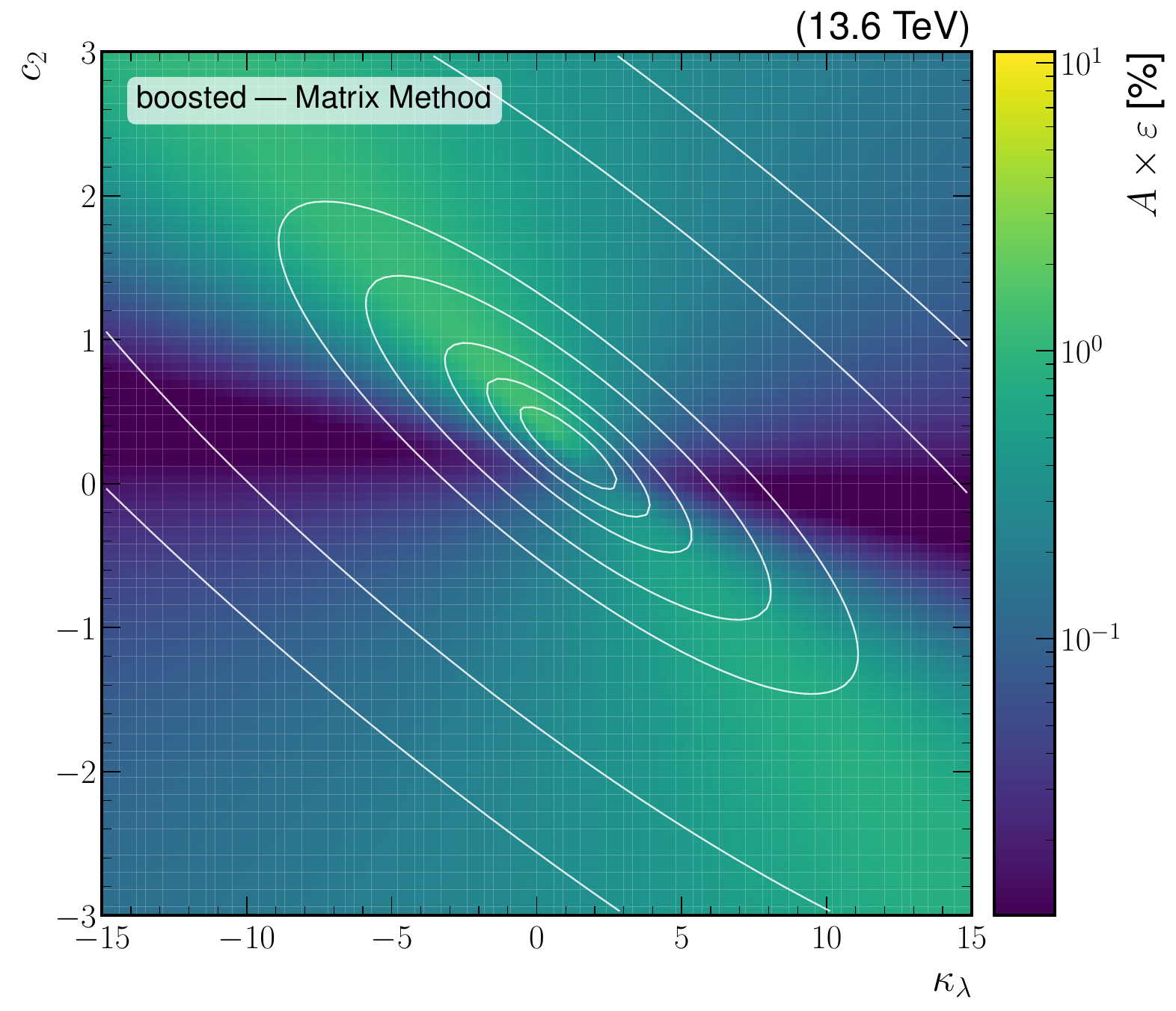}\hfill
    \includegraphics[width=0.33\linewidth]{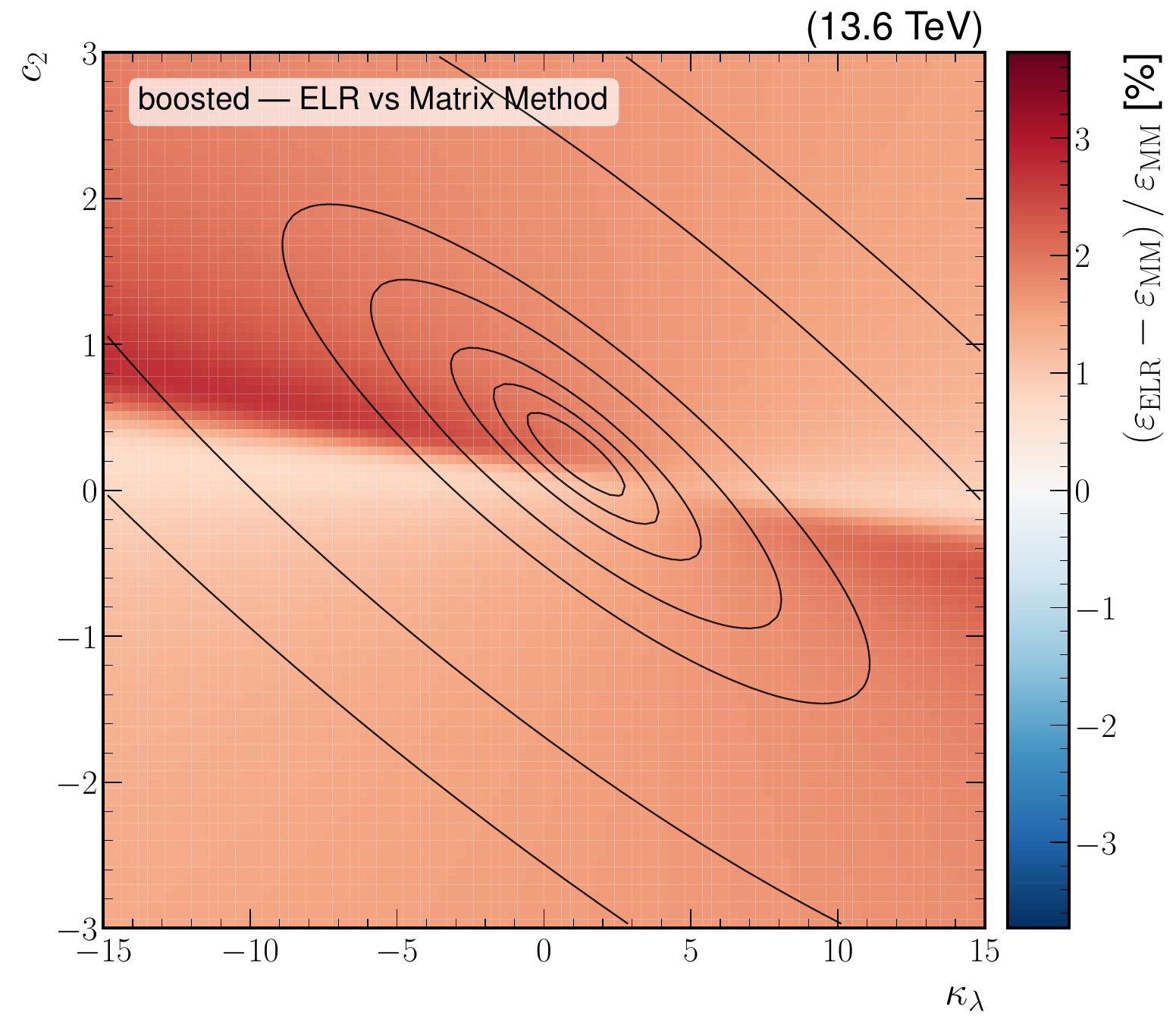}\hfill
    \includegraphics[width=0.33\linewidth]{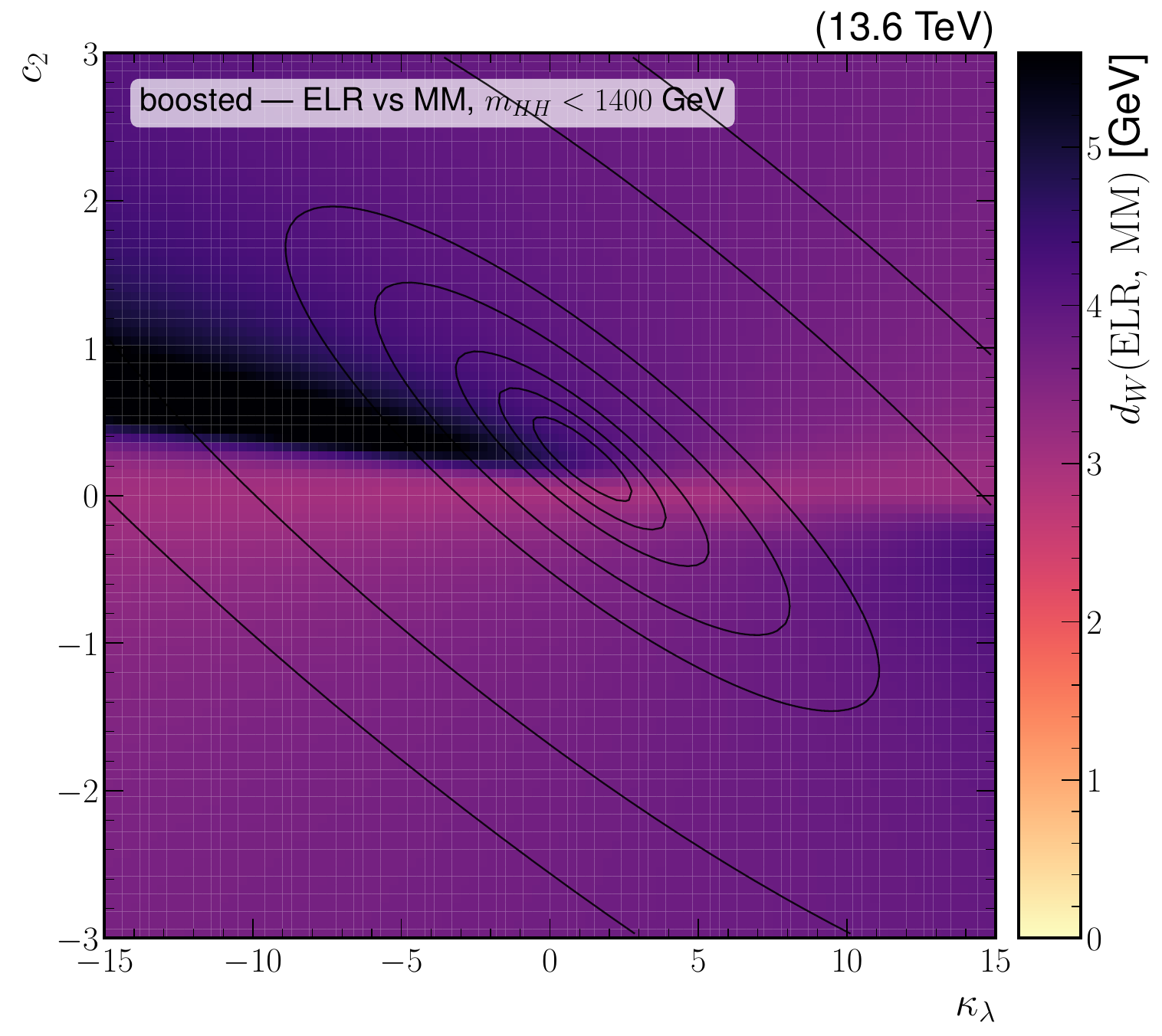}
    \caption{The $c_2$-\klambda plane of the CMS $\HH\to\HHbbbb$ analysis, for the resolved signal region (top row) and the boosted one (bottom row). Panels, isolines and colour scales as in Fig.~\ref{fig:scan2d_kl_kt}. } 
    \label{fig:yieldscan_c2klambda}
\end{figure}

The validation is further extended to two-dimensional coupling planes, with the \klambda-\ktop and \klambda-$c_{2}$ planes shown in Figures~\ref{fig:scan2d_kl_kt} and~\ref{fig:yieldscan_c2klambda}, respectively, representing an SM-like scenario and one involving an additional BSM interaction.
In both figures, the ELR prediction, evaluated at every point in the plane using the same four simulated samples, is used as the reference.
The resolved and boosted signal regions are shown in the top and bottom rows, respectively.
For each signal region, the $A\times\epsilon$ predicted by the matrix method, the relative difference $(\epsilon_\text{ELR}-\epsilon_\text{MM})/\epsilon_\text{MM}$ in percent, and the Wasserstein distance $d_W(\text{ELR},\text{MM})$ between the two \mHH distributions after selection are shown.
Contours of the \ggHH production cross section, $\sigma_{\ggHH}$, are overlaid on all distributions. \\

In the \klambda-\ktop plane shown in Figure~\ref{fig:scan2d_kl_kt}, good agreement is observed throughout the resolved signal region, with differences remaining at the few-percent level and well within the $d_W$-based systematic uncertainties described in Sec.~\ref{sec:uncertainties}.
In the boosted signal region, the performance is somewhat degraded in regions of low selection efficiency, where stronger interference effects result in reduced statistics.
Nevertheless, agreement between the two methods is maintained within the available statistical precision across the plane. \\

Similar behavior is observed in the \klambda-$c_{2}$ plane shown in Figure~\ref{fig:yieldscan_c2klambda}, despite the additional kinematic variations introduced by the two-Higgs contact interaction.
Structures similar to those observed for the non-optimized basis in Sec.~\ref{sec:optimization} reappear in regions of low selection efficiency, particularly in the boosted signal region and in regions characterized by strong interference.
The resolved signal region again exhibits agreement at the few-percent level, while larger differences are observed in the statistically limited boosted region and remain covered by the assigned uncertainties.
Similar performance is observed in the other two-dimensional coupling planes considered. \\

Overall, the level of agreement observed demonstrates the suitability of the method for realistic analysis applications.
The matrix method and the optimized basis perform well in this test environment, providing confidence in their application to future analyses beyond the LHC Run 2 dataset, with expanded coupling coverage and increasing complexity as larger datasets are collected. \\

\clearpage
\section{Adding more information - turning the MM into a fit}
\label{sec:stataware}
A step further can be taken in the MM by considering the statistical uncertainty of the template points. This can be achieved by introducing the covariance matrix ($X$) into Equation~\eqref{eq:Acoeffs}:


\begin{equation}
      \vec{a}=C^{-1}\cdot\vec{\sigma}_\ggHH\rightarrow  \vec{a}=\left( C^\top\cdot X^{-1} \cdot C \right)^{-1}\cdot C^\top \cdot X^{-1}\cdot\vec{\sigma}_\ggHH
\label{eq:paramstataware}
\end{equation}
with:\\
\begin{equation*}
\scalebox{0.9}{$\displaystyle
X=
    \begin{pmatrix}
     \Delta\sigma_\ggHH(\vec{c_i})^2& \rho_{ij}\cdot\Delta\sigma_\HH(\vec{c_i})\cdot\Delta\sigma_\HH(\vec{c_j}) & \cdots & \rho_{in}\cdot\Delta\sigma_\HH(\vec{c_i})\cdot\Delta\sigma_\HH(\vec{c_n}) \\
    \rho_{ij}\cdot\Delta\sigma_\HH(\vec{c_i})\cdot\Delta\sigma_\HH(\vec{c_j}) & \Delta\sigma_\ggHH(\vec{c_j})^2 & \cdots & \rho_{jn}\cdot\Delta\sigma_\HH(\vec{c_j})\cdot\Delta\sigma_\HH(\vec{c_n}) \\
    \vdots & \vdots & \ddots & \vdots \\
    \rho_{in}\cdot\Delta\sigma_\HH(\vec{c_i})\cdot\Delta\sigma_\HH(\vec{c_n}) & \rho_{jn}\cdot\Delta\sigma_\HH(\vec{c_j})\cdot\Delta\sigma_\HH(\vec{c_n}) & \cdots & \Delta\sigma_\ggHH(\vec{c_n})^2,
\end{pmatrix}
$}
\end{equation*}
where $\Delta\sigma_\HH(\vec{c_i})$ is the uncertainty of the (differential) cross section at $\vec{c_i}$, corresponding to the statistical uncertainty of the basis sample, and $\rho_{ij}$ is the correlation coefficient between the samples at $\vec{c_i}$ and $\vec{c_j}$. 

Equation~\ref{eq:paramstataware} is equivalent to a least-squares fit. The inclusion of the covariance matrix provides two main advantages. First, the statistical precision of the input points is taken into account, which is particularly relevant in the differential case, where it may vary significantly between bins. Second, additional basis points can naturally be incorporated in an overdetermined system. Instead of relying on a single well-optimized basis set, a larger set of basis points spanning a broader region of the theory parameter space can therefore be used effectively. \\

Although the statistics-aware method (\texttt{stataware}) can be applied to both correlated and uncorrelated basis points, this study focuses primarily on the uncorrelated case, using independently generated toys as described in Section~\ref{sec:optimization}.
A technical complication arises when the covariance matrix becomes singular or near-singular.
In the uncorrelated case, this occurs, for example, when a bin has zero variance, either because of limited statistics or because the underlying distribution does not populate that bin.
Additional sources of singularity or near-singularity can arise when correlations between the basis samples are included. \\

One possible approach to handling zero-variance bins is to assign them an effective non-zero variance.
The choice of this variance requires some care: a value that is too small gives excessive weight to the corresponding basis point in the fit, which can be particularly problematic for samples with limited statistics.
Conversely, a value that is too large effectively removes the basis point from the fit.
This is undesirable for high-statistics samples, for which an empty bin can itself provide meaningful information that the corresponding yield is close to zero. An effective variance is therefore assigned based on the variance of the lowest non-zero bin among the basis samples, rescaled according to the relative number of events in the corresponding samples:
\begin{equation}
    n_{\mathrm{eff}} = \sum_i \left(
    \frac{\text{bin yield}_i}{\text{bin error}_i}
    \right)^2 .
\end{equation}
This prescription is chosen to provide a small overestimate of the variance in otherwise empty bins, avoiding both an excessive weight from an artificially small variance and the loss of information associated with an excessively large one.
\begin{figure}[h!]
    \centering
    \includegraphics[width=0.47\linewidth]{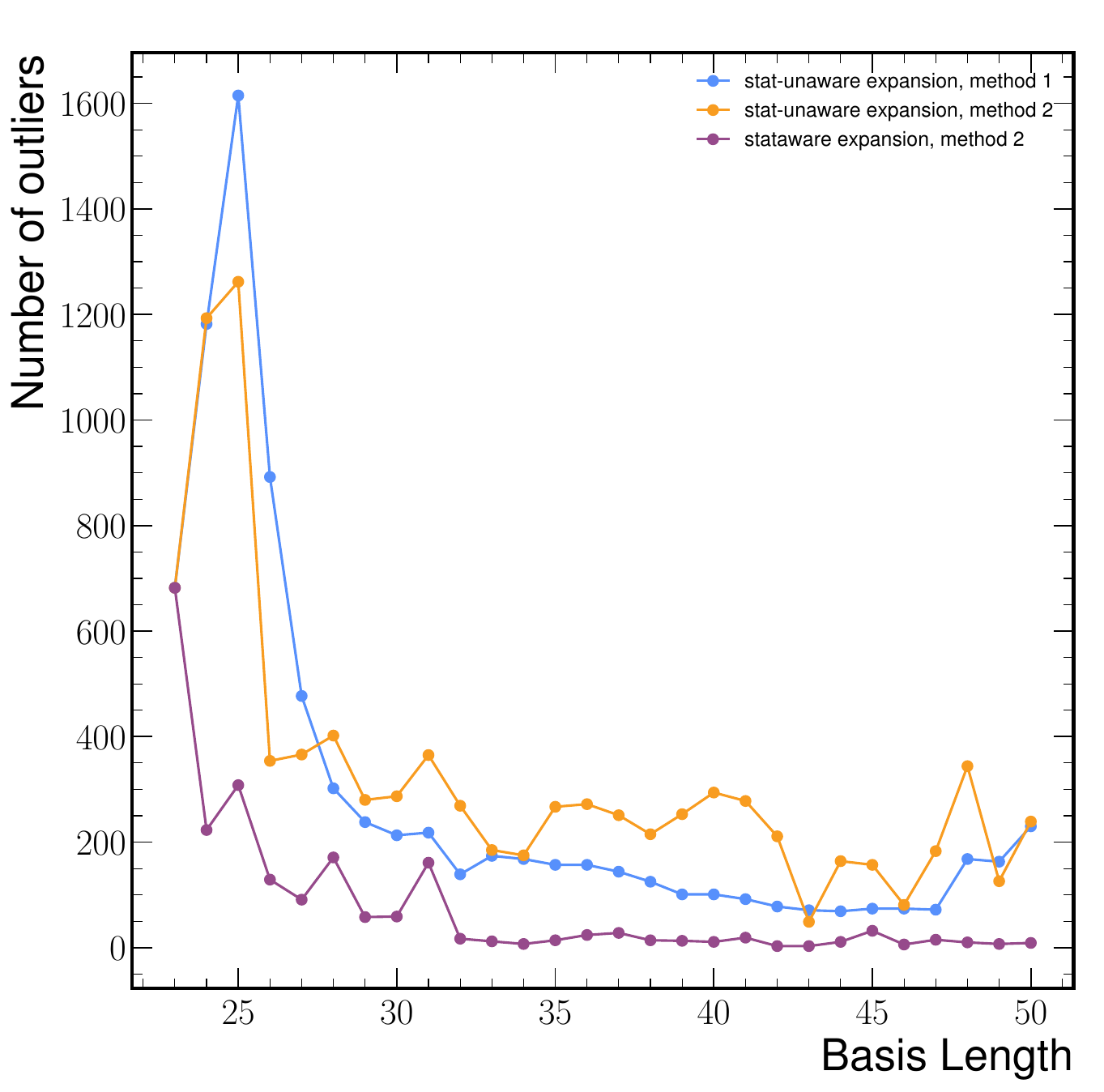}
    \includegraphics[width=0.48\linewidth]{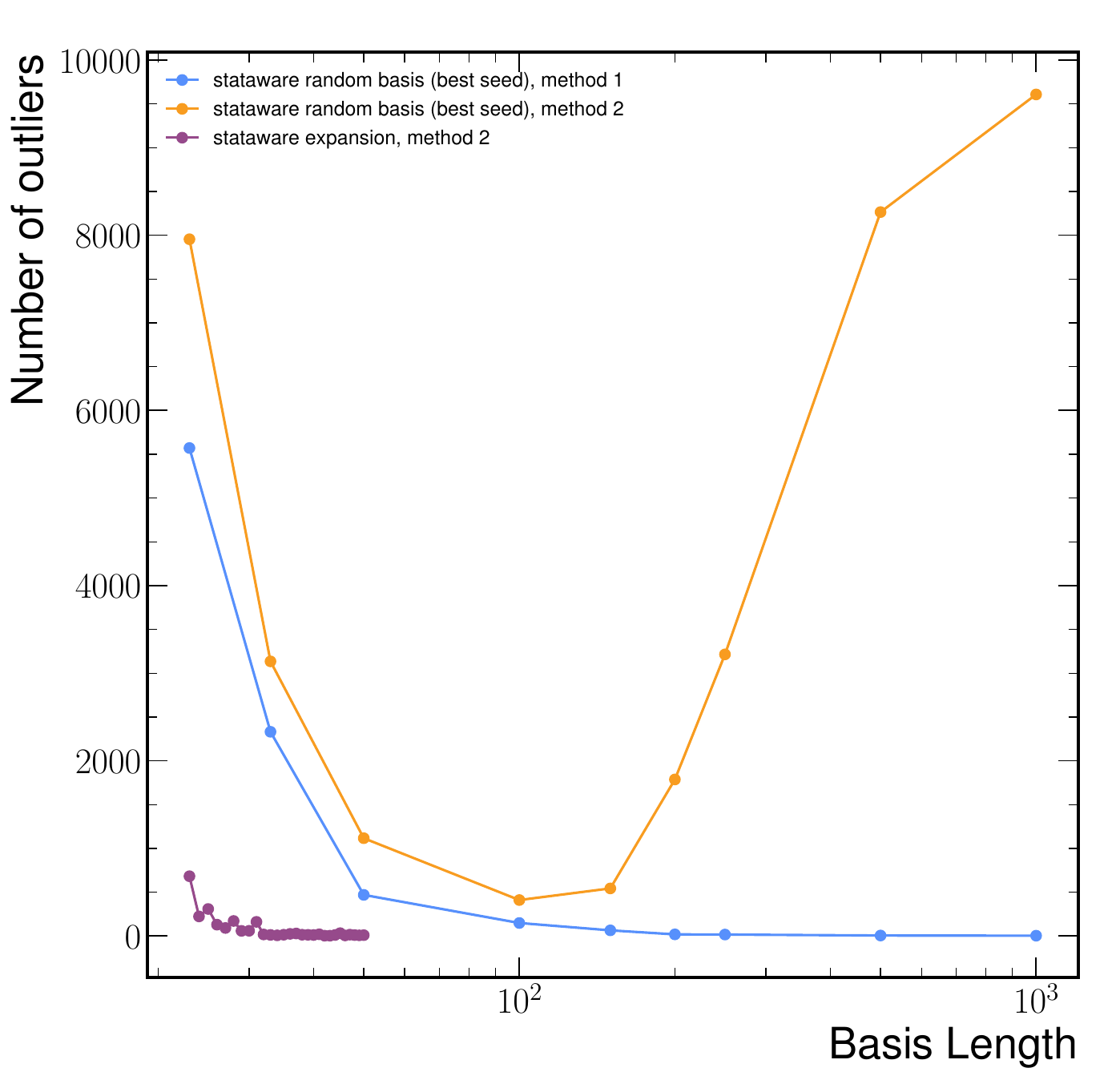}
\caption{Left: outliers in the $d_W(H_t,H_m)$ distributions for different test cases: basis found with the non-stat-aware basis expansion using method 1 (blue), basis found with the non-stat-aware basis expansion using method 2 (orange), basis found with the \texttt{stataware} basis expansion using method 2 (purple). Right: number of outliers in the $d_W(H_t,H_m)$ distribution for different basis configurations: random bases with a constant number of events per basis sample (method 1), resulting in an increasing total number of events with basis size (blue); random bases with a constant total number of events distributed across all basis samples (method 2), resulting in fewer events per sample as the basis size increases (orange); and the bases obtained using \texttt{stataware} basis-expansion with method 2 (purple), ranging from base lengths of 23 to 33.}

\label{fig:convergence_stat_aware}
\end{figure}

The \texttt{stataware} approach can therefore be used to both improve the performance of the PSO-found 23 templates by including additional points and assess whether similar accuracy can be found by using several random points in the parameter space. Both also provide an additional metric for how optimized the basis points are.

The basis extension can be made in two ways: increasing the total statistics as we increase the basis length (method 1); keeping the same overall statistics budget while increasing the number of basis points (method 2). Starting from the PSO-optimized basis, additional basis points are iteratively selected using toys. At each iteration, 5000 random points are scanned within the parameter space defined in Table~\ref{tab:ranges}.
The scanned point with the lowest aggregated score from Equation~\ref{eq:scorefunc} is added to the basis, after which a new set of random points is generated and the procedure is repeated until a basis size of 50 points is reached. For the tests with random bases, the \texttt{stataware} MM is applied to points sampled within the parameter space defined in Table~\ref{tab:ranges}, containing 23, 33, 50, 100, 150, 200, 250, 500, and 1000 random basis points. In order to quantify the performance, we count the number of outliers found with the Wasserstein metric (here quantified as $d_W (H_t,H_m)>10$) obtained with a set of 10000 reweighted distributions in the HEFT space. Additional tests looking at the median and 16th and 84th percentiles of the Wasserstein distance are shown in Appendix~\ref{stataware_additional}.

Figure~\ref{fig:convergence_stat_aware} condenses the results obtained with the \texttt{stataware} approach. The plot on the left shows the effect of expanding the initial PSO basis from 23 to 50 points with and without incorporating the statistical weights (stat-unaware expansion). It becomes clear that the basis length saturates around 33, meaning that no significant gains can be seen by expanding the initial basis by more than 10 new points. This conclusion can be drawn regardless of which method is used (1 or 2). It also shows that the \texttt{stataware} approach always reduces the number of outliers in contrast to the non-stat-aware MM approach for any basis extension, as shown by the purple curve. The test with several random points is shown in the plot on the right. The first conclusion that can be drawn from these distributions is that the initial 23-point PSO basis is indeed well optimized, as it shows similar performance to that obtained with $\sim$1000 random samples, even using considerably less statistics. For cases where an optimized basis is unfeasible or not available, applying the \texttt{stataware} approach to random points with a basis length at least 2--3 times the minimal basis length is recommended. The distributions are also consistent with a basis length of 33 as an optimal working point. The performance of the 33-point basis using \texttt{stataware} was validated using the same method using realistic events and showing the same level of agreement as in Sec.~\ref{sec:realisticval}.

Overall, the \texttt{stataware} MM provides more precise and robust predictions than the non-statistics-aware method in the toy-based studies, provided that sufficient statistics are available in each basis sample.
While good performance can also be achieved using a random basis, its best observed performance remains worse than that obtained through the \texttt{stataware} expansion of the PSO-optimized basis and depends strongly on the total simulation statistics.
Moreover, large random bases require the inversion of increasingly large covariance matrices, significantly increasing the computational cost---which, in general, is already very high in experimental analyses workflows. The full extended basis is presented in Table~\ref{tab:33_basis_heft}, as well as with additional studies exhibited in \ref{stataware_additional}

The basis points can be achieved by reweighting the available produced MC, as done in the realistic tests presented in Section~\ref{sec:realisticval}, where four $\kappa_\lambda$ scenarios were used to generate the 23-point PSO basis. In this case, the distributions are statistically correlated, as the same events are reweighted to different basis points. After comparing the \texttt{stataware} MM in such a correlated scenario with the result obtained by reweighting statistically independent events, the correlation was found to produce negligible effects on the final distributions. 

Although for the realistic validations here presented the minimal 23-point PSO basis was enough to show sufficient closure, the method investigated with the \texttt{stataware} extended basis seems also promising to be applied to more complicated theory configuration input, such as $\PH\PH\PH$ production and other processes with increased power counting on the coefficients.

\section{Conclusion}
\label{sec:conclusion}

This work presents a systematic study of the matrix method for the modeling of \ggHH production in the HEFT framework, including the simultaneous variation of all five leading HEFT couplings.
The method allows signal templates at arbitrary points in the considered parameter space to be constructed as linear combinations of a fixed set of simulated basis templates.
In this way, dense scans of the HEFT parameter space can be performed without requiring dedicated event simulation or the processing of reweighted samples through the full experimental analysis chain for every coupling point. \\

A central challenge of the matrix method is the choice of a suitable basis.
A poorly chosen basis can amplify statistical uncertainties and, in extreme cases, result in nonphysical predictions.
To address this, a basis-optimization procedure based on PSO was developed, using toy-based \mHH distributions to efficiently evaluate candidate bases throughout the parameter space.
A 23-point basis was obtained and shown to provide good modeling performance across the considered HEFT parameter space.
The basis spans a broad range of characteristic \mHH shapes and substantially improves the precision and robustness of the matrix-method predictions compared with non-optimized basis choices. \\

The performance of the optimized basis was validated using both LHE events and a realistic $\HH\to\bbbb$ analysis environment.
Good agreement between the matrix-method predictions and the corresponding reference distributions was observed across the vast majority of the parameter space, including after realistic event selections.
Regions in which larger modeling discrepancies can occur were identified using the Wasserstein distance $d_W(H_t,H_m)$ together with the statistical uncertainty metric $f_{\mathrm{stat}}(H_t,H_m)$.
Based on these studies, a bin-by-bin modeling uncertainty derived from $d_W(H_t,H_m)$ was proposed to account for residual differences between the matrix-method prediction and the directly modeled signal shapes. \\

The matrix method was further extended to explicitly incorporate the statistical uncertainties of the basis templates through a covariance matrix.
This statistics-aware formulation is particularly beneficial for overdetermined bases, for which additional basis points can be combined according to their statistical precision.
Starting from the PSO-optimized basis, an iterative statistics-aware expansion was studied and a 33-point basis was found to provide improved performance, particularly through a substantial reduction in poorly modeled outliers.
Comparisons with non-statistics-aware expansions and random bases demonstrate that this improvement cannot be reproduced as efficiently by simply increasing the number of basis points or the available simulation statistics.
The statistics-aware approach therefore provides both an extension of the matrix method for overdetermined systems and a benchmark for the performance achievable with an optimized basis. \\

An important feature of the optimized basis is that its definition does not depend on the centre-of-mass energy.
Since the matrix governing the inversion is determined only by the coupling coordinates of the basis points, the same basis can be used at $13$, $13.6$, and $14\TeV$, with only the cross sections and required simulation statistics changing between energies.
The basis can therefore be used consistently for Run~2, Run~3, and HL-LHC analyses without repeating the basis optimization.
This becomes increasingly useful as the precision and parameter-space coverage of \HH measurements increase, since large numbers of signal hypotheses can be evaluated from a limited set of fully simulated and processed samples. \\

Supporting material such as the  the basis of Table~\ref{tab:bestheft} as a machine-readable list, the generated LHE samples used here and in~\cite{ELR_R5} as well as the  Wasserstein-distance maps provided as JSON files to derive the modeling uncertainty of Sec.~\ref{sec:uncertainties} for the relevant coupling planes can be found as a citable source in~\cite{carvalho_2026_24941911}. The same source also contains the supporting material for~\cite{ELR_R5} i.e the $A_i$ coefficients of the cross-section parameterization and their covariance. Additional information on all of these and the \texttt{ELReweighter} tool is currently hosted at ~\cite{MultiH_doc}. 
Together, these resources provide the information required to determine which points should be simulated, construct signal predictions throughout the HEFT parameter space, and assign the associated modeling uncertainty, facilitating the application of the method in future \HH analyses. \\

\section*{Acknowledgments}
We want to thank Laurits Tani for allowing us to use his implementation of the PSO algorithm as a starting point for this paper. 
We would like to thank Raffaele Angelo Gerosa, Soumya Mukherjee, Stephane Brunet Cooperstein, Daniel Primosch, Javier Mauricio Duarte, Marina Kolosova and Cristina Ana Mantilla Suarez for making the inputs necessary for the realistic validation studies officially released as additional material of their CMS analysis.
We want to thank Michael McGinnis, Angela Taliercio, Chuxue Yang, Hai wang, Chen Zhou, Jessy Daniel, and Maxime Gouzevitch for testing all the tools and bases internally in their experimental analyses while the results of this paper were being developed.

\paragraph{Author contributions (CRediT)}
\textbf{A.C.A.d.O.:} Conceptualization, Methodology, Software, Resources, Writing, Supervision; 
\textbf{M.Ce.:} Supervision; 
\textbf{M.Co.:} Validation, Software, Resources, Writing
\textbf{F.d.A.D.:} Streamlining and final editing of the manuscript, cross-checking of the results;
\textbf{N.d.F.:} Resources; 
\textbf{T.L.:} Conceptualization, Methodology, Software, Validation, Writing, Supervision, Funding acquisition; 
\textbf{S.G.L.:} Supervision, Funding acquisition; 
\textbf{N.P.:} Methodology, Software, Writing, Visualization;
\textbf{M.R.} Methodology, Supervision, Software;
\textbf{E.M.V:} Methodology, Software, Validation, Writing, Visualization. 


\paragraph{Funding information}
The work of T. Lange was supported by the Estonian Research Agency (ETAG) grants PRG2502 "Study of Higgs boson pair production and the trilinear Higgs boson self-coupling with the LHC Run 3 and beyond", TK202 "Foundations of the Universe" and Taristu24-TK10 "Euroopa Tuumauuringute Keskus". The work of N.P. and M.R. was supported by the Deutsche Forschungsgemeinschaft (DFG), among others, under Germany’s Excellence Strategy – EXC 2121 "Quantum Universe" – 390833306, as well as by the Bundesministerium f\"ur 
Forschung, Technologie und Raumfahrt (BMFTR).
The work of F. de Almeida Dias was supported by the Dutch Research Council (NWO) under project number QAEEU.82832 "The potential of the Higgs Boson", within the ENW-XL funding scheme. The work of M. Co. is supported by the São Paulo Research Foundation (FAPESP) under Grant No. 2025/15599-2.
The work of M.C, S.G.L. and E.M.V. was supported by the Spanish Ministry of Science, Innovation and Universities and the Spanish Research Agency, through PID2023-147706NB-I00, funded by MICIU/AEI 10.13039/501100011033 and FEDER, UE. A.C work was supported in part by the National Natural Science Foundation of China under Grants No. 12522507. 

\clearpage

\begin{appendix}
\numberwithin{equation}{section}


\section{Cross section parameterization}
\label{xsecparameterization}

For HEFT at NLO QCD, the cross section is written as

\begin{equation}\label{eq:heftpara_matrix}
\renewcommand{\arraystretch}{1.4}
\begin{split}
\sigma_{\ggHH}(\mathbf{c}^{\text{HEFT}}_i) &=
\begin{pmatrix} A_1 \\ A_2 \\ A_3 \end{pmatrix}^{\!\!\top}
\begin{pmatrix} \kappa_\PQt^4 \\ \kappa_{\lambda}\kappa_\PQt^3 \\ \kappa_{\lambda}^2 \kappa_\PQt^2  \end{pmatrix}
+
\begin{pmatrix} A_4 \\ A_5 \\ A_6 \end{pmatrix}^{\!\!\top}
\begin{pmatrix} \kappa_\PQt^2 c_2 \\ \kappa_{\lambda}\kappa_\PQt c_2 \\ c_2^2 \end{pmatrix} \\[4pt]
&+
\underbrace{
\begin{pmatrix}
A_7 \\ A_8 \\ A_9 \\ A_{10} \\ A_{11} \\ A_{12} \\ A_{13}
\end{pmatrix}^{\!\!\top}
\begin{pmatrix}
c_{2g}^2 \\
\kappa_\PQt^2 c_{2g} \\
\kappa_{\lambda}c_g\, c_{2g} \\
\kappa_{\lambda}\kappa_\PQt\, c_{2g} \\
\kappa_{\lambda}\kappa_\PQt^2 c_g \\
\kappa_{\lambda}^2 c_g^2 \\
\kappa_{\lambda}^2\kappa_\PQt\, c_g 
\end{pmatrix}
+
\begin{pmatrix}
A_{14} \\ A_{15}
\end{pmatrix}^{\!\!\top}
\begin{pmatrix}
c_2\, c_{2g} \\
\kappa_{\lambda} c_2\, c_g 
\end{pmatrix}
}_{\text{LO}} \\[4pt]
&+
\underbrace{
\begin{pmatrix}
A_{16} \\ A_{17} \\ A_{18} \\ A_{19} \\ A_{20} \\ A_{21}
\end{pmatrix}^{\!\!\top}
\begin{pmatrix}
c_g^2 c_{2g} \\
\kappa_\PQt\, c_g\, c_{2g} \\
\kappa_\PQt^2 c_g^2 \\
\kappa_\PQt^3 c_g \\
\kappa_{\lambda} c_g^3 \\
\kappa_{\lambda} \kappa_\PQt\, c_g^2
\end{pmatrix}
+
\begin{pmatrix}
A_{22} \\ A_{23}
\end{pmatrix}^{\!\!\top}
\begin{pmatrix}
c_2\, c_g^2 \\
\kappa_\PQt\, c_2\, c_g
\end{pmatrix}
}_{\text{NLO}}\\
&= A_1 \kappa_\PQt^4
 + A_2 \kappa_\lambda \kappa_\PQt^3
 + A_3 \kappa_\lambda^2 \kappa_\PQt^2
 + A_4 \kappa_\PQt^2 c_2
 + A_5 \kappa_\lambda \kappa_\PQt c_2
 + A_6 c_2^2
\nonumber\\
&
 + A_7 c_{2g}^2
 + A_8 \kappa_\PQt^2 c_{2g}
 + A_9 \kappa_\lambda c_g c_{2g}
 + A_{10} \kappa_\lambda \kappa_\PQt c_{2g}
 + A_{11} \kappa_\lambda \kappa_\PQt^2 c_g
\nonumber\\
&
 + A_{12} \kappa_\lambda^2 c_g^2
 + A_{13} \kappa_\lambda^2 \kappa_\PQt c_g
 + A_{14} c_2 c_{2g}
 + A_{15} \kappa_\lambda c_2 c_g
\nonumber\\
&
 + A_{16} c_g^2 c_{2g}
 + A_{17} \kappa_\PQt c_g c_{2g}
 + A_{18} \kappa_\PQt^2 c_g^2
 + A_{19} \kappa_\PQt^3 c_g
\nonumber\\
&
 + A_{20} \kappa_\lambda c_g^3
 + A_{21} \kappa_\lambda \kappa_\PQt c_g^2
 + A_{22} c_2 c_g^2
 + A_{23} \kappa_\PQt c_2 c_g\\
 & = Poly(\mathbf{c}^{\text{HEFT}},\,\mathbf{A})\;.
\end{split}
\end{equation}

\clearpage
\providecommand{\tbf}{\textcolor{red}{\ldots}}
\providecommand{\tna}{---}

\clearpage
\section{Total cross section coefficients from the basis}
\label{sec:appendix_xsec_from_basis}


With the derived basis points, the matrix method has been used so far to build differential templates. This information allows us to write the corresponding $A$-coefficients from Equation \eqref{eq:Acoeffs}, obtained from the basis points template distributions. By summing the differential components, a closure test can be made between the MC-derived and the MM-derived total cross sections, where
\begin{equation}
  \label{eq:app:xsecpoly}
  \sigma(\mathbf{c}) = \sum_{i=1}^{23} a^{\text{MM}}_i \, m_i(\mathbf{c}) \,,
\end{equation}
with $a^{\text{MM}}_i$ obtained through Equation \eqref{eq:Acoeffs} by solving the exact system determined by the 23 basis points, and summing the bin-by-bin contributions. This is then done at three COM energies, $\sqrt{s}=13$, $13.6$, and $14$ TeV. At $13$ and $13.6$ TeV, the templates are built using the coefficients derived in the ELR companion report ~\cite{ELR_R5}, while at $14$ TeV the basis points are directly generated with POWHEG. Table \ref{tab:app:xsec_coeff} show the coefficients in each of these scenarios, where for the first two COM energies the values match exactly what is obtained by explicitly using the coefficients provided in Ref.~\cite{ELR_R5}---as expected, this serves only as a self-consistency check---, which tell us that the linear system formed by the 23 basis points is well conditioned and can be used in the $14$ TeV case. The generated basis points are shown in Table \ref{tab:app:basis_xsec}.

To validate the basis points at $\sqrt{s}=14$ TeV, five additional validation points were generated. The MC cross sections are compared to the prediction provided by Equation \eqref{eq:app:xsecpoly}, and the comparisons are presented in Table \eqref{tab:app:validation14}, with all points featuring a satisfactory closure.
\renewcommand{\arraystretch}{0.8}
\begin{table}[h!]
  \centering
  \small
  \begin{tabular}{lccc}
  \toprule
  Coefficient & $13$ \TeV & $13.6$ \TeV & $14$ \TeV \\
  \midrule
  $A_{1}$ & $61.707$ & $68.223$ & $71.898$ \\
  $A_{2}$ & $-42.962$ & $-47.348$ & $-50.055$ \\
  $A_{3}$ & $9.2793$ & $10.205$ & $10.832$ \\
  $A_{4}$ & $-256.34$ & $-283.97$ & $-300.87$ \\
  $A_{5}$ & $90.725$ & $100.2$ & $106.47$ \\
  $A_{6}$ & $313.75$ & $349.08$ & $372.51$ \\
  $A_{7}$ & $351.73$ & $396.09$ & $427.50$ \\
  $A_{8}$ & $-162.31$ & $-178.65$ & $-187.77$ \\
  $A_{9}$ & $88.467$ & $97.836$ & $104.38$ \\
  $A_{10}$ & $78.218$ & $86.24$ & $92.046$ \\
  $A_{11}$ & $-35.185$ & $-38.671$ & $-41.248$ \\
  $A_{12}$ & $9.8094$ & $10.782$ & $11.458$ \\
  $A_{13}$ & $18.033$ & $19.809$ & $21.073$ \\
  $A_{14}$ & $449.1$ & $497.6$ & $531.26$ \\
  $A_{15}$ & $78.208$ & $86.203$ & $91.801$ \\
  $A_{16}$ & $3.2124$ & $3.612$ & $3.8946$ \\
  $A_{17}$ & $0.72222$ & $0.83758$ & $0.91675$ \\
  $A_{18}$ & $-0.76185$ & $-0.83664$ & $-0.90454$ \\
  $A_{19}$ & $-0.19413$ & $-0.21277$ & $-0.12308$ \\
  $A_{20}$ & $0.41363$ & $0.45662$ & $0.48657$ \\
  $A_{21}$ & $0.46698$ & $0.51453$ & $0.5643$ \\
  $A_{22}$ & $2.0829$ & $2.3098$ & $2.4275$ \\
  $A_{23}$ & $0.52189$ & $0.57645$ & $0.43672$ \\
  \bottomrule
  \end{tabular}
  \caption{Coefficients $A_i$ of Eq.~\eqref{eq:app:xsecpoly}, in fb, obtained by
    inverting Eq.~\eqref{eq:Acoeffs} on the cross sections of the $23$ basis points obtained at $13$ and $13.6\TeV$, and those of
    Table~\ref{tab:app:basis_xsec} at $14\TeV$. Every coefficient grows monotonically with the collision energy except $A_{19}$ and $A_{23}$, the two least constrained by the basis, whose $14\TeV$ values carry uncertainties of $0.10$ and $0.20$~fb and therefore are still compatible with that trend within the uncertainties.}
  \label{tab:app:xsec_coeff}
\end{table}
\renewcommand{\arraystretch}{1.0}

\begin{table}[t]
  \centering
  \small
  \begin{tabular}{lc @{\hspace{2.5em}} lc @{\hspace{2.5em}} lc}
  \toprule
  Point & $\sigma$ [fb] & Point & $\sigma$ [fb] & Point & $\sigma$ [fb] \\
  \midrule
  BP1 & $2189.0$   & BP9  & $3420.3$ & BP17 & $1055.4$ \\
  BP2 & $714.55$   & BP10 & $1370.1$ & BP18 & $282.40$ \\
  BP3 & $383.61$   & BP11 & $29.493$ & BP19 & $33.542$ \\
  BP4 & $917.11$   & BP12 & $5178.8$ & BP20 & $64344$ \\
  BP5 & $302.65$   & BP13 & $688.29$ & BP21 & $119.31$ \\
  BP6 & $1824.8$   & BP14 & $1603.0$ & BP22 & $986.68$ \\
  BP7 & $2503.1$ & BP15 & $7237.7$ & BP23 & $375.41$ \\
  BP8 & $872.97$ & BP16 & $250.64$ &      &      \\
  \bottomrule
  \end{tabular}
  \caption{Total cross section at $14\TeV$, in fb, at each point of the HEFT basis of
    Table~\ref{tab:bestheft}, computed with \textsc{POWHEG}. The corresponding cross sections at $13$ and $13.6\TeV$ are not tabulated: they follow from the coefficients of
    Table~\ref{tab:app:xsec_coeff} through Eq.~\eqref{eq:app:xsecpoly}.
    }
  \label{tab:app:basis_xsec}
\end{table}
\begin{table}[h!]
  \centering
  \small
  \begin{tabular}{lcccccccc}
  \toprule
  Point & $\klambda$ & $\kt$ & $c_2$ & $c_g$ & $c_{2g}$ & $\sigma_{\text{MC}}$ [fb] & $\sigma_{\text{MM}}$ [fb] & Ratio \\
  \midrule
  VP1 & $1$ & $1$ & $0$ & $0$ & $0$ & $32.801 \pm 0.054$ & $32.675 \pm 0.080$ & $0.9962$ \\
  VP2 & $1$ & $1$ & $3$ & $0$ & $0$ & $2801.2 \pm 1.7$ & $2802.0 \pm 1.3$ & $1.0003$ \\
  VP3 & $1$ & $1$ & $0$ & $0$ & $1$ & $362.09 \pm 0.17$ & $364.45 \pm 3.3$ & $1.0065$ \\
  VP4 & $2.45$ & $1$ & $0$ & $0$ & $0$ & $14.165 \pm 0.028$ & $14.284 \pm 0.058$ & $1.0083$ \\
  VP5 & $5$ & $1$ & $0$ & $0$ & $0$ & $92.094 \pm 0.067$ & $92.429 \pm 0.053$ & $1.0036$ \\
  \bottomrule
  \end{tabular}
  \caption{Validation of the total cross section parametrization at $14\TeV$, at the additional points for validation. We show the cross section returned directly by \textsc{POWHEG}, the one evaluated from the coefficients of Table~\ref{tab:app:xsec_coeff}, and their ratio. The uncertainty on $\sigma_{\text{MC}}$ is the statistical uncertainty of the validation sample, while for $\sigma_{\text{MM}}$ we have also the full covariance of the coefficients.}
  \label{tab:app:validation14}
\end{table}

\clearpage
\section{Simplified basis parametrization}
\label{sec:basispara}

The simplified basis parametrization inspired by the $A_i$ coefficients for HEFT:
\begin{multline}\Bigl[ \begin{bmatrix} 0, & \kappa^{(1)}_{t}, & 0, & 0, & 0 \end{bmatrix},\,\\ 
 \begin{bmatrix} \kappa^{(2)}_{\lambda}, & \kappa^{(2)}_{t}, & 0, & 0, & 0 \end{bmatrix},\,\\ 
 \begin{bmatrix} \kappa^{(3)}_{\lambda}, & \kappa^{(3)}_{t}, & 0, & 0, & 0 \end{bmatrix},\,\\ 
 \begin{bmatrix} 0, & \kappa^{(4)}_{t}, & c^{(4)}_{2}, & 0, & 0 \end{bmatrix},\,\\ 
 \begin{bmatrix} \kappa^{(5)}_{\lambda}, & \kappa^{(5)}_{t}, & c^{(5)}_{2}, & 0, & 0 \end{bmatrix},\,\\ 
 \begin{bmatrix} 0, & 0, & c^{(6)}_{2}, & 0, & 0 \end{bmatrix},\,\\ 
 \begin{bmatrix} 0, & 0, & 0, & 0, & c^{(7)}_{2g} \end{bmatrix},\,\\ 
 \begin{bmatrix} 0, & \kappa^{(8)}_{t}, & 0, & 0, & c^{(8)}_{2g} \end{bmatrix},\,\\ 
 \begin{bmatrix} \kappa^{(9)}_{\lambda}, & 0, & 0, & c^{(9)}_{g}, & c^{(9)}_{2g} \end{bmatrix},\,\\ 
 \begin{bmatrix} \kappa^{(10)}_{\lambda}, & \kappa^{(10)}_{t}, & 0, & 0, & c^{(10)}_{2g} \end{bmatrix},\,\\ 
 \begin{bmatrix} \kappa^{(11)}_{\lambda}, & \kappa^{(11)}_{t}, & 0, & c^{(11)}_{g}, & 0 \end{bmatrix},\,\\ 
 \begin{bmatrix} \kappa^{(12)}_{\lambda}, & 0, & 0, & c^{(12)}_{g}, & 0 \end{bmatrix},\,\\ 
 \begin{bmatrix} \kappa^{(13)}_{\lambda}, & \kappa^{(13)}_{t}, & 0, & c^{(13)}_{g}, & 0 \end{bmatrix},\,\\ 
 \begin{bmatrix} 0, & 0, & c^{(14)}_{2}, & 0, & c^{(14)}_{2g} \end{bmatrix},\,\\ 
 \begin{bmatrix} \kappa^{(15)}_{\lambda}, & 0, & c^{(15)}_{2}, & c^{(15)}_{g}, & 0 \end{bmatrix},\,\\ 
 \begin{bmatrix} 0, & 0, & 0, & c^{(16)}_{g}, & c^{(16)}_{2g} \end{bmatrix},\,\\ 
 \begin{bmatrix} 0, & \kappa^{(17)}_{t}, & 0, & c^{(17)}_{g}, & c^{(17)}_{2g} \end{bmatrix},\,\\ 
 \begin{bmatrix} 0, & \kappa^{(18)}_{t}, & 0, & c^{(18)}_{g}, & 0 \end{bmatrix},\,\\ 
 \begin{bmatrix} 0, & \kappa^{(19)}_{t}, & 0, & c^{(19)}_{g}, & 0 \end{bmatrix},\,\\ 
 \begin{bmatrix} \kappa^{(20)}_{\lambda}, & 0, & 0, & c^{(20)}_{g}, & 0 \end{bmatrix},\,\\ 
 \begin{bmatrix} \kappa^{(21)}_{\lambda}, & \kappa^{(21)}_{t}, & 0, & c^{(21)}_{g}, 0, & 0 \end{bmatrix},\,\\ 
 \begin{bmatrix} 0, & 0, & c^{(22)}_{2}, & c^{(22)}_{g}, & 0 \end{bmatrix},\,\\ 
 \begin{bmatrix} 0, & \kappa^{(23)}_{t}, & c^{(23)}_{2}, & c^{(23)}_{g}, & 0 \end{bmatrix} \Bigl] 
\end{multline}
with each basis point in the form of $\begin{bmatrix} \klambda, & \kt, & c_2, & c_g, & c_{2g} \end{bmatrix}$.

\clearpage

\section{\texorpdfstring{\mHH}{mHH} shapes of the individual basis points}
\label{sec:basisshapes}

Fig.~\ref{fig:basisoverview} shows the envelope of the \mHH shapes spanned by the basis found for HEFT (Table~\ref{tab:bestheft}), together with a few representative basis points.
Here instead the shape of each of the 23 basis points is shown explicitely.
To keep the figure readable the basis points are split into two panels, grouped by the character of their spectrum: the eleven basis points whose distribution peaks at the \mHH threshold on the left, and the remaining twelve, which peak between 300 and 600\GeV, on the right.
Both panels show the full \mHH range covered by the basis points.
The four types of \mHH behaviour that these shapes fall into, and the origin of the boosted ones, are discussed in Sec.~\ref{sec:optimization}. 

\begin{figure}[H]
    \centering
    \includegraphics[width=0.48\linewidth]{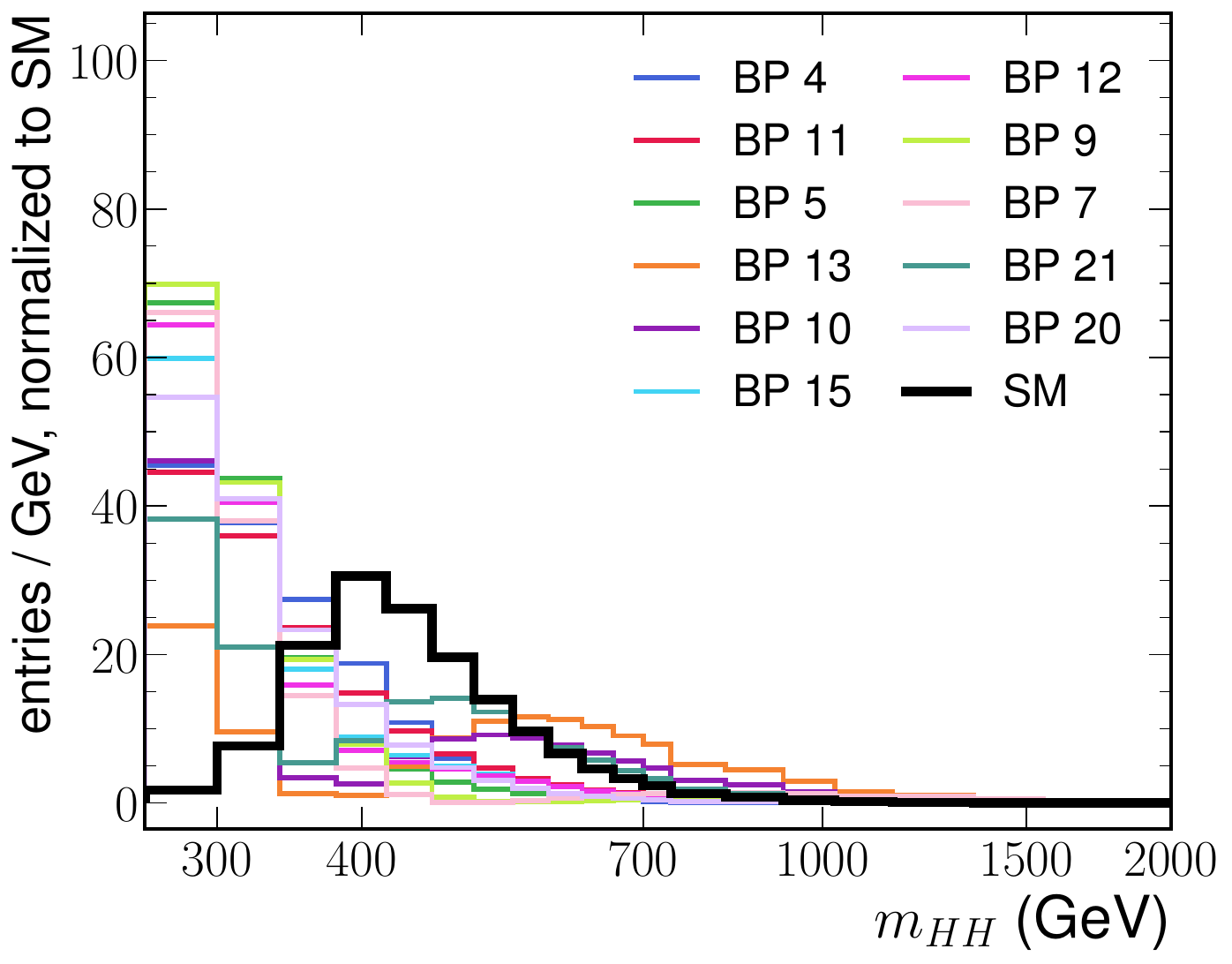}\hfill
    \includegraphics[width=0.48\linewidth]{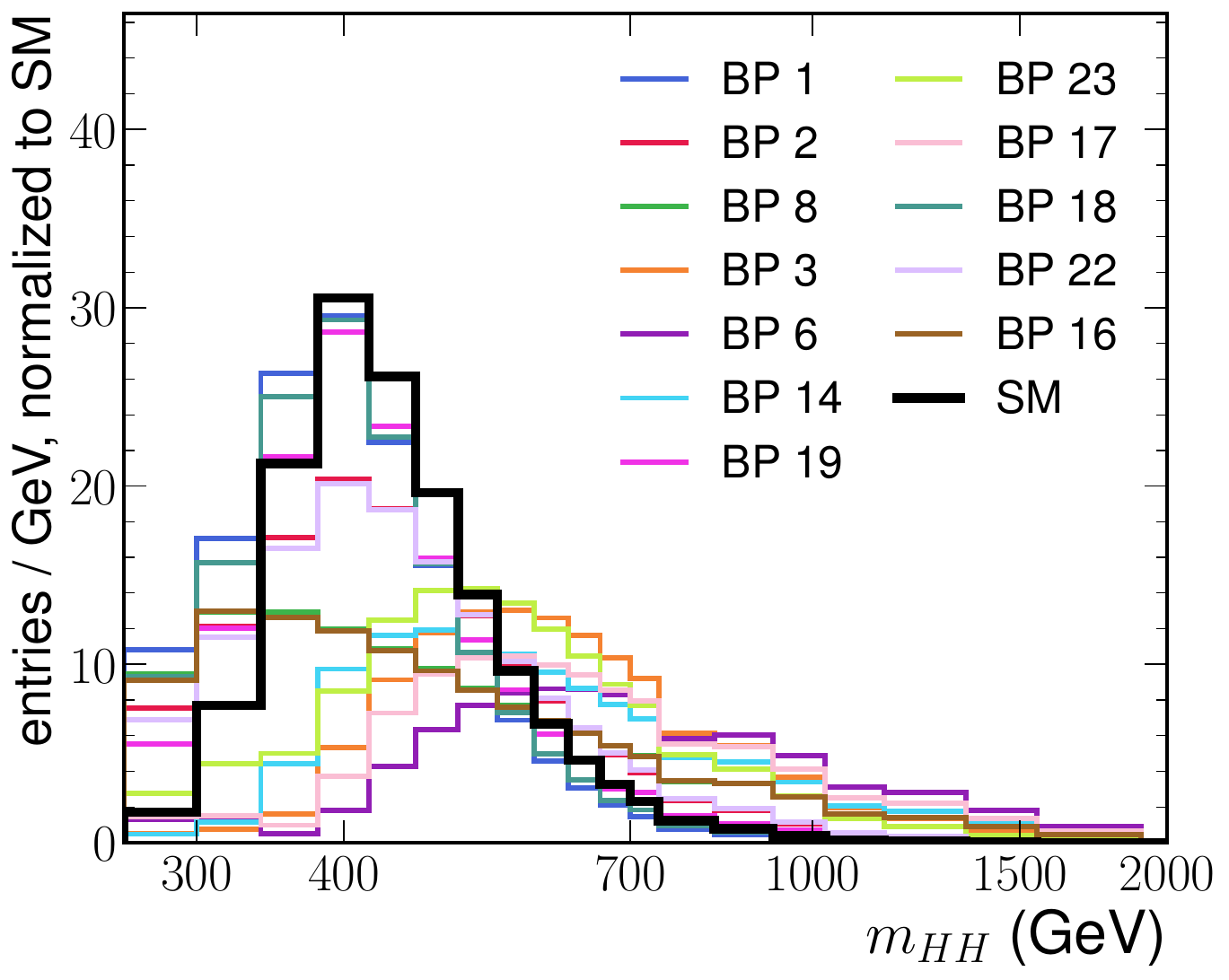}
    \caption{The \mHH shapes of the individual basis points of the basis found for HEFT (Table~\ref{tab:bestheft}). Each coloured line corresponds to one basis point, labelled by the couplings switched on at it; the thick black line is the SM. The left panel holds the basis points whose spectrum peaks at threshold, the right panel the remaining ones. Both are shown per unit of \mHH, on a logarithmic mass scale, over the range where the basis points have support. 
    }
    \label{fig:basisshapes1}
\end{figure}

\clearpage
\section{Additional tests for the stat-aware case}\label{stataware_additional}

\subsection{Case of increased statistics}

\begin{figure}
    \centering
    \includegraphics[width=0.44\linewidth]{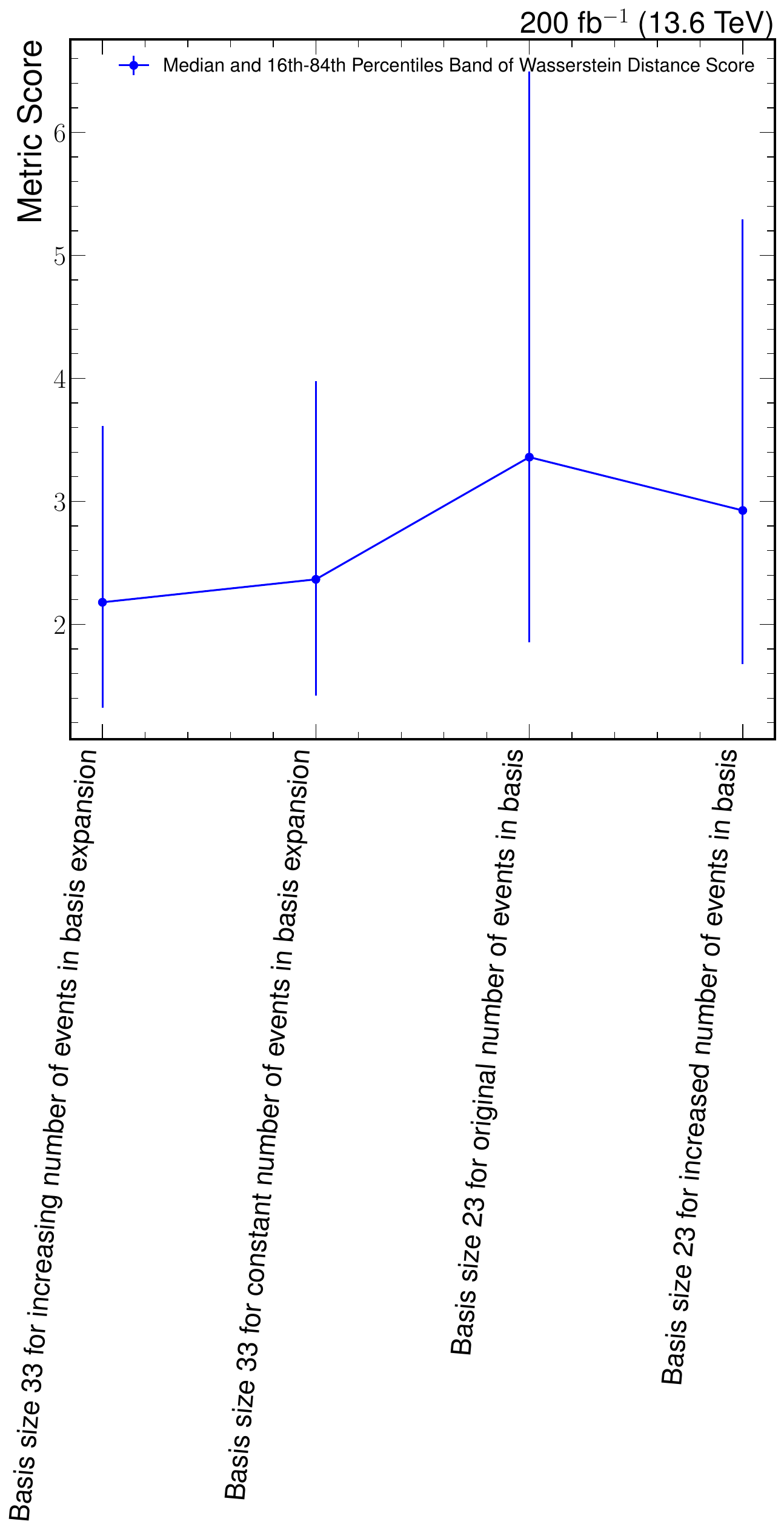}
    \includegraphics[width=0.45\linewidth]{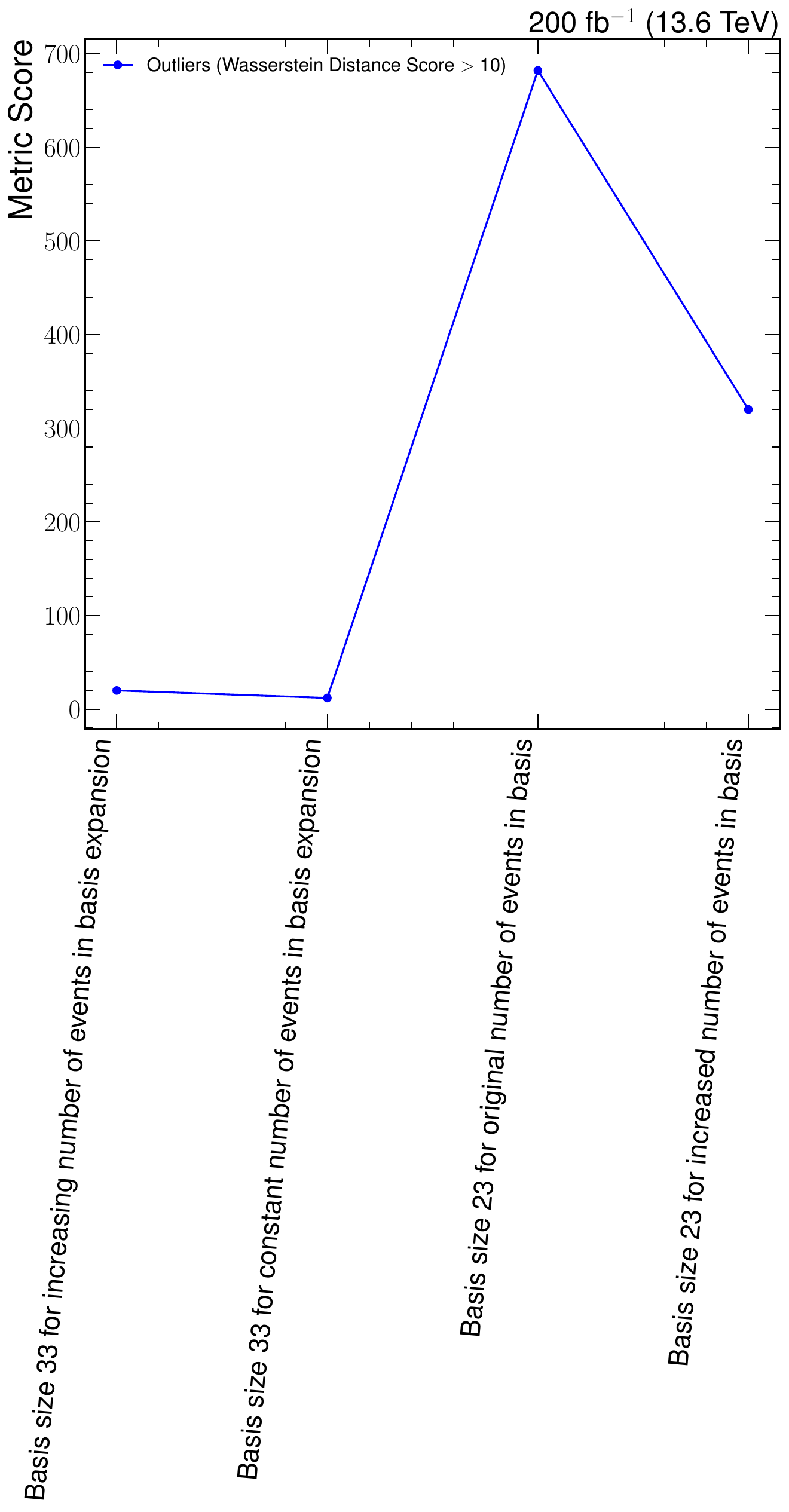}
    \caption{Comparison of the median and 16th/84th percentiles of the Wasserstein distance (left) and the number of outliers in the Wasserstein distance distribution (right) for four basis configurations: the 33-point basis obtained using expansion strategy 1, with an increased total number of events; the 33-point basis obtained using expansion strategy 2, with the original total number of events kept constant; the original 23-point PSO-optimized basis with the nominal number of events per basis sample; and the same PSO-optimized basis with increased statistics such that its total number of events matches that of the 33-point basis obtained using expansion strategy 1.}    \label{fig:stat_compare_stat_aware_pso_increased_stats}
\end{figure}

Additionally to the tests presented in Section~\ref{sec:stataware}, a comparison of the results of the stat-aware expansion from the PSO-found basis with 33 basis points with the results for the PSO-found basis (with 23 basis points) with increased statistics was done. 
In Figure~\ref{fig:stat_compare_stat_aware_pso_increased_stats}, the median and 16/84 percentiles of the Wasserstein distance distribution as well as the number of outliers on the same test set as in Section~\ref{sec:stataware} are presented for four cases:
\begin{enumerate}
    \item The extended basis with 33 basis points for a basis extension where the number of events per sample is kept constant for the whole procedure, so the overall number of events in the basis increases with the number of sample
    \item The extended basis with 33 basis points for a basis extension where the overall number of events in the basis is kept constant at each step, so the number of events per sample is reduced when the number of samples is increased
    \item The PSO-found basis with the same number of events in the basis as in the case 2)
    \item The PSO-found basis with the same number of events in the basis as in the case 1), so more events than in cases 2) and 3)
\end{enumerate}

\begin{figure}
    \centering
    \includegraphics[width=0.47\linewidth]{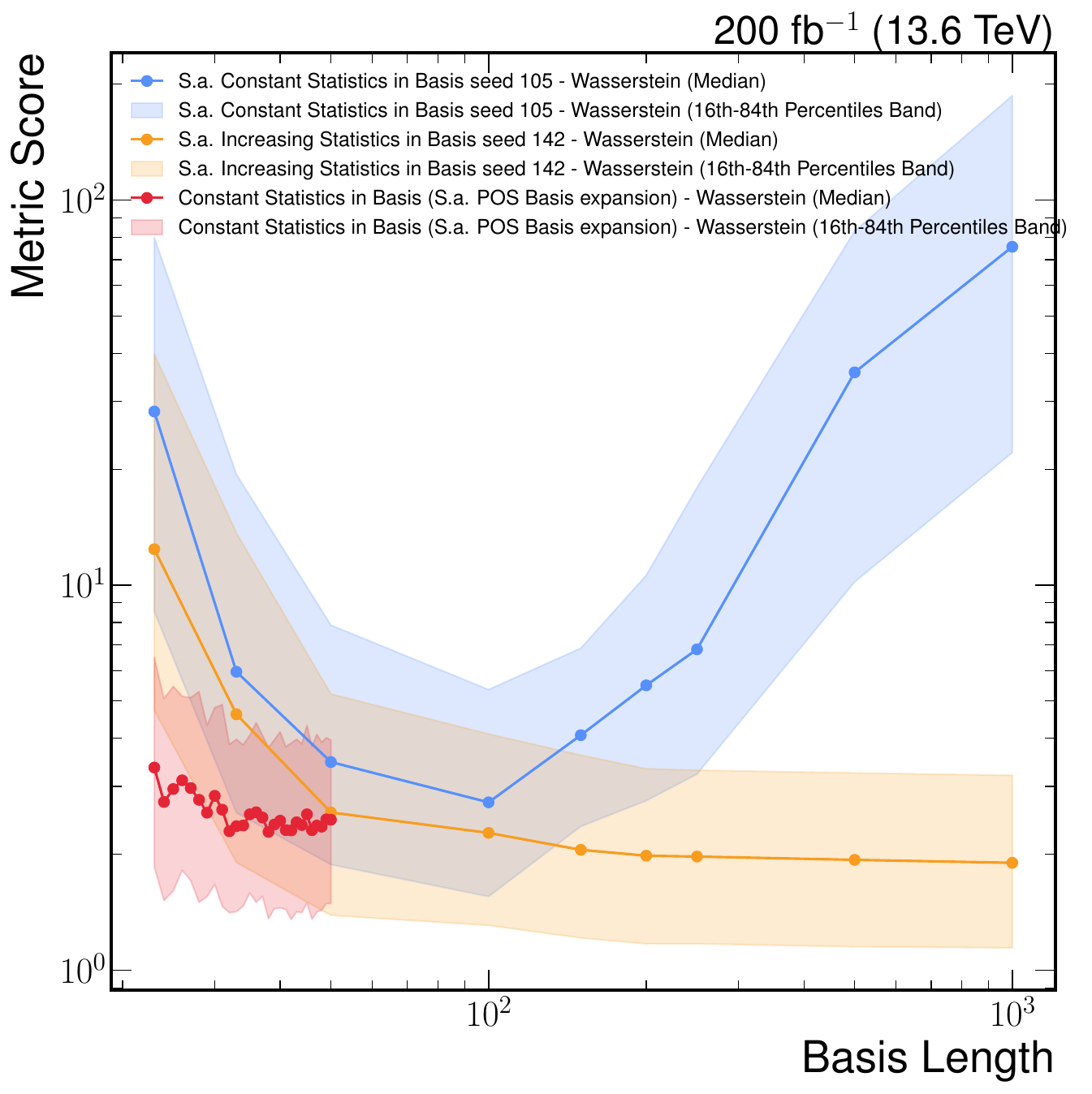}
    \caption{Comparison of the median and 16th/84th percentiles of the Wasserstein distance for different basis configurations: random bases with a constant total number of events distributed across all basis samples, resulting in fewer events per sample as the basis size increases (blue); random bases with a constant number of events per basis sample, resulting in an increasing total number of events with basis size (orange); and the bases obtained using statistics-aware basis-expansion strategy 2 (red).}
    \label{fig:stat_compare_stat_aware_random}
\end{figure}

Figure~\ref{fig:stat_compare_stat_aware_pso_increased_stats} shows that for the same basis samples but with a higher number of events in the basis, all three presented metrics improve, but even with a moderately increased number of events in the PSO-found basis (case 4, with 1.43 times the number of events from cases 2 and 3), the three metrics give worse results than with the extended basis. Therefore, the extended basis is more stable and more precise results even with a moderately lower event budget.

\subsection{Test of random seeds}

\begin{figure}
    \centering
    \includegraphics[width=0.475\linewidth]{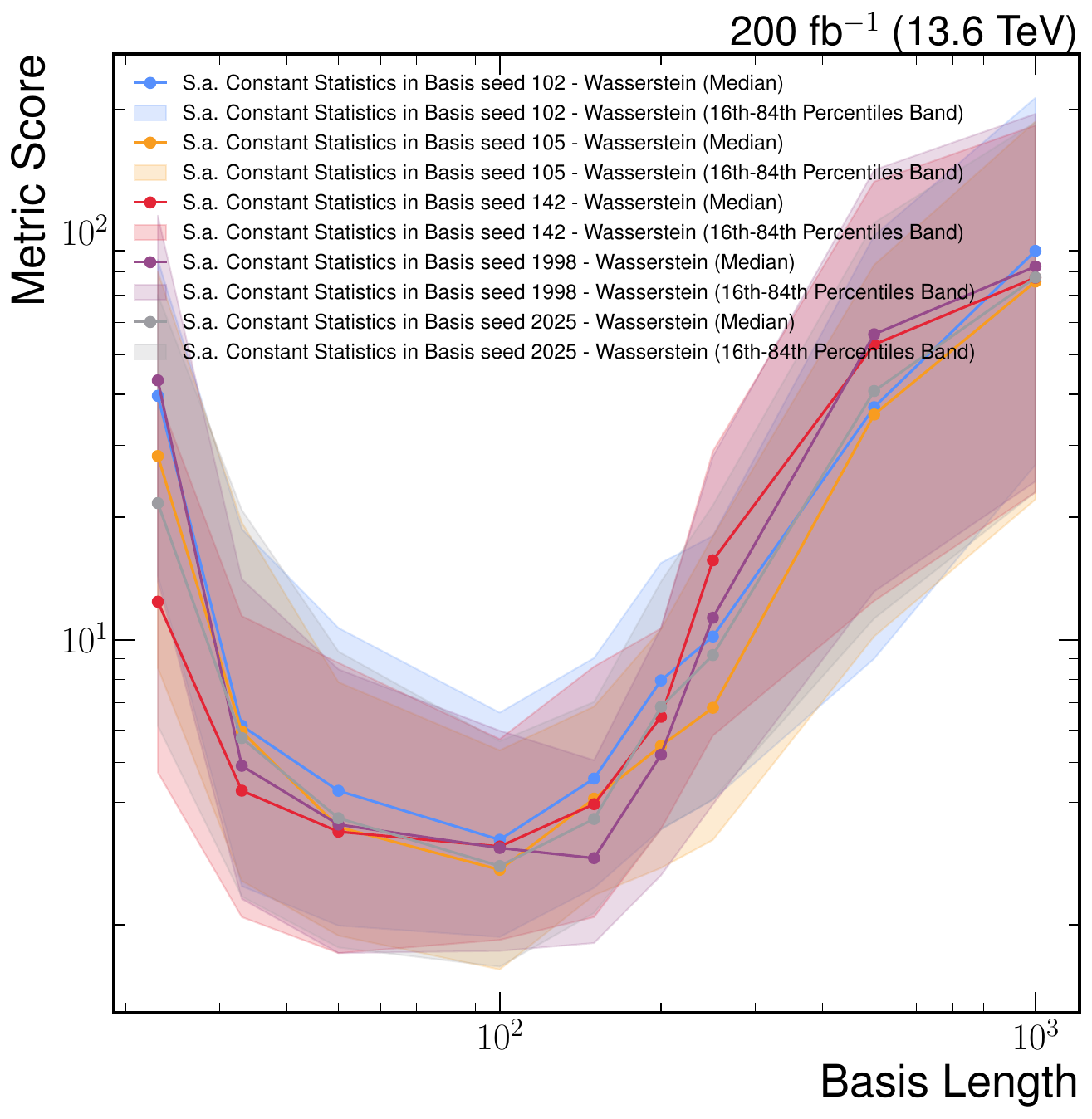}
    \includegraphics[width=0.49\linewidth]{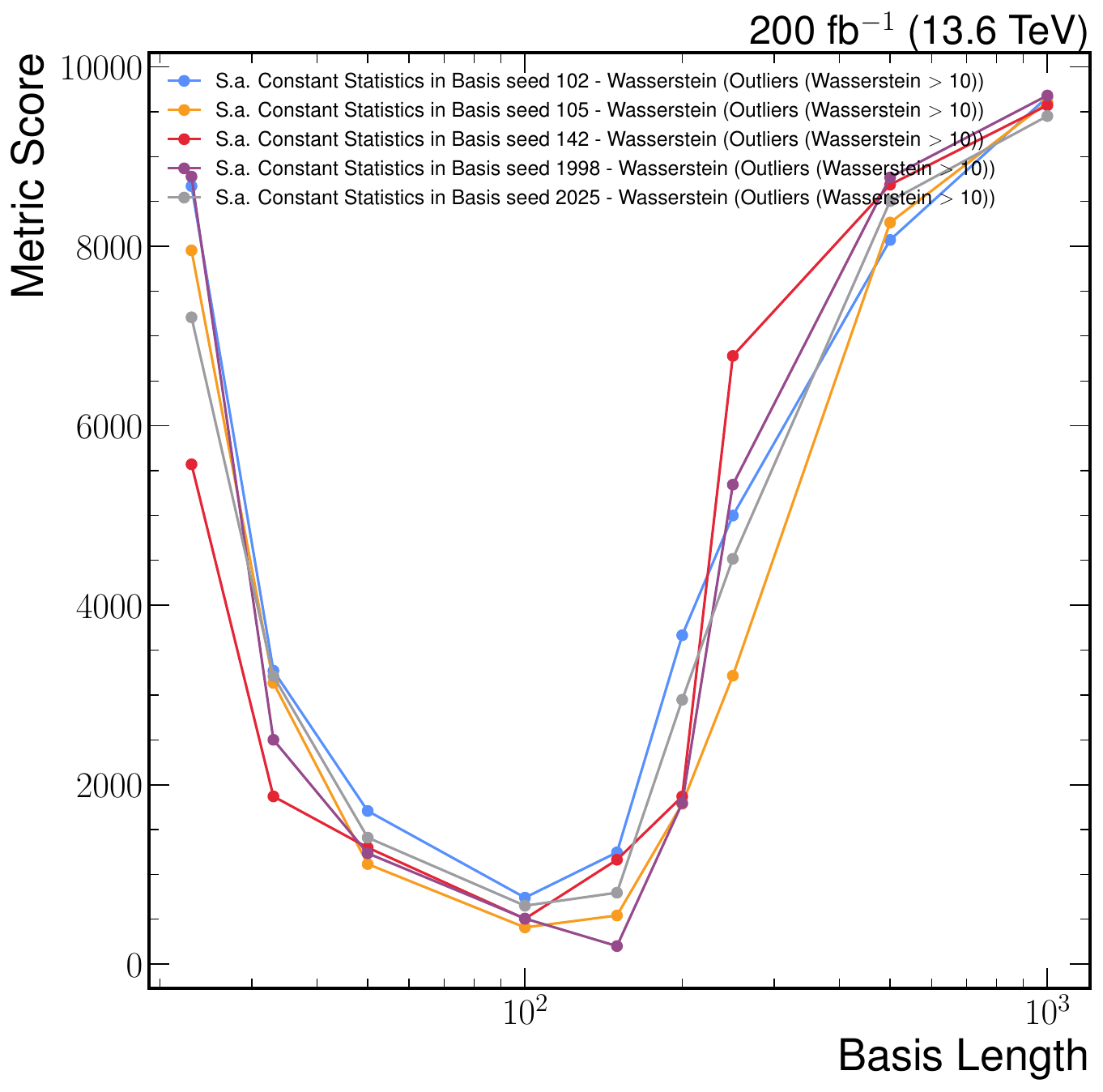}
    \caption{Evolution of the median and 16th/84th percentiles of the Wasserstein distance (left) and the number of outliers in the Wasserstein distance distribution (right) as a function of the random basis size, shown for the different random seeds used to generate the basis points.}    \label{fig:random_seeds_test_stataware}
\end{figure}

When testing random bases, there is the risk of an outlier basis being especially good or bad. In order to reduce this risk in the tests from Section~\ref{sec:stataware}, several sets of random bases using different random seeds were tested. The plots showing the median, 16/84 percentiles and outliers in the Wasserstein distance distributions on the test set defined in Section~\ref{sec:stataware} for the different seeds can be found in Figure~\ref{fig:random_seeds_test_stataware}.
For these tests, the overall number of events used in each basis is kept constant. A consistent behavior is observed between the different seeds. Therefore, the best of these seeds, defined as the seed for which the median curve reaches the minimum point among all the curves, is used in Section~\ref{sec:stataware} to show which kind of results can be achieved for a fairly successful random basis.

\subsection{Basis obtained with basis expansion method}

The full basis with 33 points obtained using the basis expansion method with stat-aware morphing is shown in Table~\ref{tab:33_basis_heft}.
\begin{table}[h!]
\begin{center}
\begin{tabular}{|c|c|c|c|c|}
\hline
\klambda & \kt & \ctwo & \cg & \cgg \\
\hline
0 & 2.349 & 0 & 0 & 0\\
\hline
0 & 0 & 1.385 & 0 & 0\\
\hline
13.670 & 0.772 & 0 & 0 & 0\\
\hline
0.249 & 0 & 0 & 4.782 & 0\\
\hline
0 & 0 & 0 & 0 & 1.429\\
\hline
0 & 2.206 & 2.532 & 0 & 0\\
\hline
6.579 & 1.469 & 0 & 0 & 0\\
\hline
-14.192 & 0.834 & 2.654 & 0 & 0\\
\hline
8.953 & 0 & 2.325 & -1.662 & 0\\
\hline
0 & 0 & -2.345 & 0 & 2.722\\
\hline
-11.201 & 1.058 & 0 & -3.321 & 0\\
\hline
0 & 2.234 & 0 & 0 & 1.969\\
\hline
-4.324 & -2.353 & 0 & -4.699 & 0\\
\hline
14.530 & 2.469 & 0 & 0 & -1.468\\
\hline
8.548 & 0 & 0 & 2.561 & -2.314\\
\hline
0 & 0.929 & 0 & 5.0 & 0\\
\hline
0 & 1.640 & 1.919 & -4.236 & 0\\
\hline
13.347 & 0.856 & 0 & -0.849 & 0\\
\hline
0 & 1.713 & 0 & -5.0 & 1.748\\
\hline
0 & 1.461 & 0 & 4.739 & 0\\
\hline
0 & 0 & -1.711 & -5.0 & 0\\
\hline
-14.882 & 0 & 0 & -5.0 & 0\\
\hline
0 & 0 & 0 & -5.0 & -0.888\\
\hline
-9.273 & 1.550 & 2.352 & -1.336 & -1.130\\
\hline
0.940 & 1.603 & 1.119 & 4.762 & -1.203\\
\hline
8.975 & 2.013 & 0.186 & -1.199 & 0.571\\
\hline
8.593 & 1.494 & 0.011 & -0.843 & -0.089\\
\hline
0.123 & 1.468 & 0.721 & 4.373 & 0.058\\
\hline
11.995 & 2.181 & -1.177 & -1.283 & 1.007\\
\hline
-2.085 & 1.900 & 0.986 & -4.430 & -0.470\\
\hline
7.540 & 2.302 & 1.050 & -1.688 & 0.186\\
\hline
-3.844 & 1.940 & 1.433 & -4.336 & -2.443\\
\hline
-9.846 & 1.424 & 2.213 & -2.661 & -2.897\\
\hline
\end{tabular}
\caption{Table of the 33 basis points found with the stat-aware HEFT expansion method with overall constant number of events in the basis, rounded to 3 digits behind the comma}
\label{tab:33_basis_heft}
\end{center}
\end{table}

\clearpage

\end{appendix}







\bibliography{SciPost_Example_BiBTeX_File.bib}


\end{document}